\documentclass[reprint,superscriptaddress]{revtex4-2}
\usepackage{siunitx}
\usepackage{graphicx}
\usepackage[colorlinks=true, allcolors=blue, ]{hyperref}
\usepackage{amssymb}
\usepackage{amsthm}
\usepackage{mhchem}
\usepackage{braket}
\usepackage{here}
\usepackage{mathtools}
\usepackage{color}
\usepackage{algorithm}
\usepackage{algpseudocode}
\usepackage{multirow}
\usepackage{tikz}
\usepackage{braket}
\usepackage[normalem]{ulem}
\usetikzlibrary{quantikz2}
\theoremstyle{plain}
\newtheorem{thm}{Theorem}
\newtheorem*{thm*}{Theorem}
\theoremstyle{definition}
\newtheorem{dfn}{Definition}
\newtheorem{prop}{Proposition}
\newtheorem{lemma}{Lemma}
\newtheorem{cor}{Corollary}
\newtheorem{procedure}{Procedure}
\newtheorem{remark}{Remark}
\usepackage[normalem]{ulem}
\graphicspath{{figures/}}
\def\>{\rangle}
\def\<{\langle}
\def\Tr{\text{Tr}}

\let\Re\relax
\DeclareMathOperator{\Re}{Re}
\usepackage{dsfont}

\newcommand{\norm}[1]{\left\lVert#1\right\rVert}

\usepackage{dcolumn}% Align table columns on decimal point
\usepackage{amsmath}
\usepackage{amsfonts} 
\usepackage{bm}% bold math
\usepackage[mathlines]{lineno}% Enable numbering of text and display math
\usepackage{url}

\definecolor{rvpurple}{RGB}{128,0,128}

\renewcommand{\sout}[1]{}

\begin{document}

\title{Theory of Randomized Block Encoding}
\author{Shintaro Ae}
\email{shintaro.ae.quantum@gmail.com}
\affiliation{Physical and Theoretical Chemistry Laboratory, Department of Chemistry, University of Oxford, South Parks Road, Oxford OX1 3QZ, United Kingdom}

\author{Yuki Koizumi}
% \email{koizumiyuki903@gmail.com}
\affiliation{Department of Physics, The University of \mbox{Tokyo, 7-3-1 Hongo, Bunkyo-ku, Tokyo 113-0033, Japan}}

\author{Kento Tsubouchi}
\affiliation{Department of Applied Physics, The University of \mbox{Tokyo, 7-3-1 Hongo, Bunkyo-ku, Tokyo 113-8656, Japan}}

\author{Nobuyuki Yoshioka}
\email{ny.nobuyoshioka@gmail.com}
\affiliation{\mbox{International Center for Elementary Particle Physics, The University of Tokyo, 7-3-1 Hongo, Bunkyo-ku, Tokyo 113-0033, Japan}}

\begin{abstract}
    We develop a theory and explore the application of randomized block-encoding (RBE), a scheme that incorporates classical randomness into block-encoding based on a linear combination of unitaries (LCU) to reduce its cost. In contrast to standard block-encoding, whose gate complexity scales at least linearly with the number of LCU terms, RBE samples a fixed number of terms $N$ according to their magnitudes and block-encodes the operator constructed from sampled terms. We prove that its bias relative to the exact block-encoding channel, measured in the diamond norm, is at most $\sqrt{2}/N$, whereas the single-shot error is bounded by $1/\sqrt{N}$. We demonstrate the benefit of RBE in two tasks: observable estimation, where a block-encoding is applied to a quantum state before an observable is estimated, and spectral estimation of a block-encoded Hermitian operator. In both applications, we analytically find that the cost advantage of RBE over naive deterministic truncation grows as the coefficients become heavy-tailed. Numerical simulations support these findings and reveal task-specific features. For observable estimation, RBE outperforms deterministic methods in all cases studied and, for example, reduces the number of loaded LCU terms to $2.5\%$ of that of the exact block-encoding at a relative estimation bias of 0.1\% for a random 4-local Hamiltonian. For spectral estimation, RBE outperforms both methods for slowly decaying coefficients when the LCU terms mutually commute, whereas deterministic truncation becomes favorable once non-commuting terms are introduced. By establishing RBE as a general primitive and clarifying when randomization outperforms deterministic methods, our results provide a guideline for reducing the cost of block-encoding for operators with many LCU terms.
\end{abstract}

\date{\today}

\maketitle

\section{Introduction}
Classical randomization is a powerful approach to reduce the cost of quantum algorithms. With classical randomization, one can implement quantum channels whose averaged behavior improves on that of a fixed deterministic construction in tasks such as noise suppression via twirling \cite{wallmanNoiseTailoringScalable2016} and quantum measurements \cite{huangPredictingManyProperties2020}. In the context of quantum algorithms, the idea has been applied to Hamiltonian simulation \cite{campbellRandomCompilerFast2019a,nakajiHighOrderRandomizedCompiler2024,pengQuantumTrajectoryInspiredLindbladianSimulation2025,zlokapaOptimalLowerBounds2026,guntherPhaseEstimationPartially2025,childsFasterQuantumSimulation2019,ouyangCompilationStochasticHamiltonian2020,chakrabortyImplementingAnyLinear2024}, quantum singular value transformation (QSVT) \cite{wangRandomizedQuantumSingular2025}, and quantum state preparation \cite{wangEfficientPreparationQuantum2025,chakrabortyImplementingAnyLinear2024}. The recurring mechanism behind the gain of randomization is that unbiased sampling cancels the first-order error upon averaging. Classical probabilistic sampling eliminates the need for the quantum operations related to the classical correlations.

Block-encoding is a fundamental primitive of quantum algorithms, but its cost grows with the number of terms in the encoded operator. 
This technique underlies eigenspectral estimation
\cite{babbushEncodingElectronicSpectra2018,kirbyExactEfficientLanczos2023,yoshioka2024hunting},
Hamiltonian simulation
\cite{lowHamiltonianSimulationQubitization2019},
linear-system solvers
\cite{gilyenQuantumSingularValue2019,chakrabortyPowerBlockEncodedMatrix2019,martynGrandUnificationQuantum2021},
and observable measurement routines
\cite{rall2020quantum, wada2025heisenberg, koizumi2026faster,koizumi2026heisenberg}.
However, when the linear combination of unitaries (LCU) decomposition contains $L$ terms, the gate cost of block-encoding is at least linear in the number of terms $L$ with $\lceil\log_2 L\rceil$ ancillas~\cite{babbushEncodingElectronicSpectra2018}. This is unfavorable for a system that involves many LCU terms, such as the quantum chemistry Hamiltonian, where the number of terms scales quartically with the number of basis functions. 
Several techniques reduce this cost for the electronic-structure Hamiltonian, for example the plane-wave dual basis and sparsity or low-rank factorizations of the two-electron integrals~\cite{babbushLowDepthQuantumSimulation2018,berryQubitizationArbitraryBasis2019,mottaLowRankRepresentations2021,vonburgQuantumComputingEnhanced2021,leeEvenMoreEfficient2021}.
However, these techniques rely on structure specific to the Hamiltonian, which leaves open a structure-agnostic way to reduce the cost of block-encoding that acts directly on the LCU decomposition and can complement them (Sec.~\ref{sec: standard block-encoding definition}).

Randomly sampling a fixed number of LCU terms could make the gate cost depend on the number of samples rather than on $L$ \cite{campbellRandomCompilerFast2019a,nakajiHighOrderRandomizedCompiler2024,pengQuantumTrajectoryInspiredLindbladianSimulation2025,guntherPhaseEstimationPartially2025,childsFasterQuantumSimulation2019,ouyangCompilationStochasticHamiltonian2020,wangRandomizedQuantumSingular2025}, at the expense of an approximation error, which makes block-encoding a natural candidate for randomization. However, randomization has so far been incorporated only within larger protocols, such as QSVT \cite{paganelliWhenRandomizationAdvantageous2026,wangRandomizedQuantumSingular2025} and specific measurement schemes \cite{chakrabortyImplementingAnyLinear2024}, where its advantage is established for the protocol as a whole rather than for randomized block-encoding as a stand-alone channel. It thus remains an open question whether randomization on block-encoding offers a genuine advantage, first as a primitive in its own right, that is, whether the error cancellation carries over to block-encoding at the level of channels, and second in the tasks built on top of it, that is, how many distinct LCU terms must be loaded in concrete tasks.

In this work, we answer both questions by providing both analytical proof and numerical evidence of the advantage of randomized block-encoding (RBE), in which a fixed number of terms is sampled from the LCU decomposition with probabilities proportional to the magnitudes of the LCU coefficients. Regarding the performance as a primitive, we show that RBE suppresses the error quadratically at the channel level compared with the single-shot level (Theorems~\ref{thm: averaged error bound} and~\ref{thm: RBE single-shot error}). Regarding the performance in applications, we apply RBE to two practical tasks: observable estimation and spectral estimation. We analytically bound the cost of RBE, measured by the number of distinct LCU terms, and find that it is smaller than that of exact block-encoding. To assess the role of randomness, we further compare RBE with deterministic truncation of the smallest LCU terms and find that RBE becomes favorable as the LCU coefficients become heavy-tailed (Table~\ref{tab: cost comparison applications}). Numerical simulations support these analytical findings and reveal task-specific features. For observable estimation of a random 4-local operator with exponentially decaying coefficients ($L=1000$), RBE requires only $2.5\%$ of the number of terms of exact block-encoding at a relative estimation bias of 0.1\%. For spectral estimation, the advantage of RBE over deterministic truncation appears only when the LCU terms mutually commute, and deterministic truncation outperforms RBE once non-commuting terms are introduced.

This work has four key distinctions from previous works that use randomization on block-encoding \cite{martynHalvingCostQuantum2025,chakrabortyImplementingAnyLinear2024,wangRandomizedQuantumSingular2025,paganelliWhenRandomizationAdvantageous2026}. First, we analyze randomization on block-encoding itself, as a primitive, and not only inside a single fixed circuit. Prior works employ randomization inside a larger protocol and analyze only the error of the complete circuit block; they do not characterize the randomization on block-encoding as an object in its own right. We bound both the channel bias and the single-shot deviation, which together also bound the error of the output state that can be used in subsequent quantum computations. Second, we apply RBE to spectral estimation, a central task for fault-tolerant quantum computers that uses the block-encoding coherently. Since independently resampling the block-encoding at each use can spoil the coherent structure of the circuit, we instead fix a single sample throughout the phase estimation circuit and bound the resulting spectral error. This strategy of fixing the sample suggests a route to applying RBE in other algorithms that use block-encodings coherently, such as QSVT and quantum signal processing (QSP), which we leave for future work. Third, we derive and numerically verify bounds for practically relevant coefficient distributions, namely exponentially and polynomially decaying coefficients. As discussed in Sec.~\ref{sec: Analysis of the cost of RBE}, these distributions are physically ubiquitous and relevant in practice. Lastly, we compare the cost of RBE with deterministic truncation. Deterministically truncating terms with small coefficients is naive, but its performance has not been compared, at least analytically, with that of randomized algorithms in previous works. Indeed, we find that RBE performs better than deterministic truncation when the coefficients become more uniform and when the convergence of the tail becomes slower. This dependence is not evident a priori, and distinguishes this work from others. 

The remainder of the paper is organized as follows. In Sec.~\ref{sec: randomized block-encoding theory}, we define RBE, bound its channel error and single-shot error, and introduce a proxy for its implementation cost, which we evaluate for exponentially and polynomially decaying coefficients. In Sec.~\ref{sec: RBE applications}, we apply RBE to observable estimation and spectral estimation, and compare its cost with those of the exact block-encoding and deterministic truncation. In Sec.~\ref{sec: RBE numerical simulation}, we numerically test these comparisons. Section~\ref{sec: discussion} concludes the paper with future directions.

\section{RBE theory\label{sec: randomized block-encoding theory}}
In this section, we introduce RBE and analyze it as a primitive. We first review the standard block-encoding approach, and define RBE as a channel. We then bound its error in Theorems~\ref{thm: averaged error bound} and \ref{thm: RBE single-shot error}. Finally, we introduce a proxy for the implementation cost of RBE and evaluate it for exponentially and polynomially decaying coefficients.

\subsection{Standard block-encoding approach\label{sec: standard block-encoding definition}}
We begin by expressing the $n$-qubit operator of interest, $H$, as a linear combination of unitaries (LCU):
    \begin{equation}
       H = \sum_{l\in[L]} h_l V_l = \lambda\sum_{l\in[L]}p_lV_l
       \label{eq: LCU Hamiltonian}
    \end{equation}
Here, $[L]:=\{0,\ldots,L-1\}$ for a positive integer $L$, and each $V_l$ is a unitary operator. The complex phase of the coefficients $h_l$ can be absorbed into the unitary operators, so without loss of generality we assume $h_l>0$. In the second equality, we normalize $H$ by
$\lambda:=\sum_{l\in[L]}h_l$ and define $p_l:=h_l/\lambda$. Note that such a representation exists for every operator on an $n$-qubit Hilbert space, for example, by choosing $V_l$ to be Pauli strings and $h_l$ to be the Hilbert--Schmidt inner products between the Pauli strings and $H$.

We next consider an exact embedding of $H$ as a block of a unitary.
Block-encoding of $H/\lambda$ is possible because its spectral norm satisfies $\norm{H/\lambda}_\infty \leq 1$, where $\norm{\cdot}_\infty$ denotes the spectral norm (Schatten $\infty$-norm) \cite{lowHamiltonianSimulationQubitization2019,chakrabortyPowerBlockEncodedMatrix2019,dalzellQuantumAlgorithmsSurvey2023}.
We assume that the operator $H/\lambda$ is always encoded in the ancilla $|0\>^A\<0|$ space, namely $H/\lambda = {}^A\<0|U|0\>^A$ with the block-encoding unitary $U$. Thus, for a system state $\rho^S$ the following equation holds:
\begin{equation}
    ^A \<0|U\left( |0\>^A\<0|\otimes\rho^S \right)U^\dag|0\>^A = \frac{1}{\lambda^2}H\rho^SH^\dagger.
\end{equation}
This $U$ can be constructed using the two oracles,
\begin{equation}
    \text{PREP}|0\>^A = \sum_l\sqrt{\frac{h_l}{\lambda}}|l\>^A
    \label{eq: standard PREP oracle}
\end{equation}
and
\begin{equation}
    \text{SELECT} = \sum_l |l\>^A\<l|\otimes V_l,
    \label{eq: standard SELECT oracle}
\end{equation}
so that $(\text{PREP}^\dag\otimes 1)(\text{SELECT})(\text{PREP}\otimes 1)$ becomes the block-encoding unitary of $H/\lambda$ \cite{berrySimulatingHamiltonianDynamics2015,lowOptimalHamiltonianSimulation2017}. Superscripts $A$ and $S$ are omitted in the following unless necessary. With the block-encoding unitary $U$, the quantum channel acting on the system and auxiliary spaces is defined as: 
\begin{equation}
    \mathcal{U}_H(\rho^{AS}) := U \rho^{AS} U^\dag.
    \label{eq: exact block-encoding channel}
\end{equation}

The gate cost of block-encoding is linear in the number of terms $L$ in the LCU decomposition~\cite{babbushEncodingElectronicSpectra2018}. With $\lceil \log_2 L \rceil$ ancillas, this linear dependence comes from looking up the coefficient data $\{p_l\}_{l\in[L]}$ in the PREP oracle \cite{lowHamiltonianSimulationQubitization2019,georgesPauliDecompositionFast2025a}. Since the block-encoding is called repeatedly in algorithms such as qubitization-based phase estimation~\cite{babbushEncodingElectronicSpectra2018} and Krylov subspace methods built from powers of the Hamiltonian~\cite{kirbyExactEfficientLanczos2023}, even a linear dependence on $L$ can be costly. For example, the number of terms in a conventional second-quantized electronic-structure Hamiltonian grows quartically with the number of basis functions. For the electronic-structure Hamiltonian, there exist several techniques to reduce $L$, such as using the plane-wave dual basis, double factorization, and tensor hypercontraction \cite{babbushLowDepthQuantumSimulation2018,berryQubitizationArbitraryBasis2019,vonburgQuantumComputingEnhanced2021,mottaLowRankRepresentations2021,leeEvenMoreEfficient2021}, but they rely on specific structures of the two-electron integrals, such as their diagonal form in the dual basis or their low rank. Such structures are not always available; in nuclear many-body calculations, for instance, the interaction coefficients tend to be dense and high-rank \cite{benstead_fault-tolerant_2026}. This motivates a structure-agnostic approach that acts directly on the LCU decomposition and can, in principle, also be applied on top of structure-specific representations.

\subsection{RBE definition\label{sec: RBE definition}}
To solve the above problem, we propose RBE, which block-encodes an operator constructed from a small number of terms randomly sampled from the LCU decomposition of $H$, thereby reducing the cost of implementing block-encoding. We interpret $\{p_l\}_{l\in[L]}$ as a probability distribution and sample $N$ times independently, so that the sampled operator retains the terms with large coefficients, and minor terms are more likely to be dropped. The RBE algorithm is defined as follows:
\begin{dfn}[Randomized Block-Encoding (RBE)]
    \label{def: rbe}
    Given the LCU decomposition as in Eq.~\eqref{eq: LCU Hamiltonian}, we independently sample $N\in\mathbb{N}$ indices from $[L]$ according to the probability distribution $\{p_l\}_{l\in[L]}$. For a set of sampled indices 
    %the resulting sampling denoted by 
    $\sigma= \{\sigma_i\}_{i\in[N]}$ with 
    %$^\forall i\ \
    $\sigma_i\in[L]$, 
    referred to as {\it sampling}, 
    a randomly truncated operator is defined as
    \begin{equation}
      H_\sigma = \frac{\lambda}{N}\sum_{i\in[N]}V_{\sigma_i}.
      \label{eq: sampled Hamitonian}
    \end{equation}
    Furthermore, let a block-encoding unitary $U_\sigma$ for the operator $H_\sigma$ be a unitary that satisfies
    \begin{equation}
        {}^A\<0|U_\sigma|0\>^A = \frac{H_\sigma}{\lambda}.
        \label{eq: block-encoding of H_sigma}
    \end{equation}
    Then, the RBE channel under $N$ samples is defined by
    \begin{equation}
      \Phi(\rho^{AS}) := \sum_{\sigma} p_\sigma U_\sigma \rho^{AS} U_\sigma^\dagger,
      \label{eq: RBE channel}
    \end{equation}
    where $p_{\sigma} := p_{\sigma_0}p_{\sigma_1}\times\cdots\times p_{\sigma_{N-1}} $ denotes the probability of obtaining the sampling $\sigma$. We define each block-encoding unitary channel as $\mathcal{U}_\sigma(\rho^{AS}) := U_\sigma \rho^{AS} U_\sigma^\dagger$, so the RBE channel is also expressed as $\Phi= \sum_\sigma p_\sigma\mathcal{U}_\sigma$.
\end{dfn}

The RBE unitary, Eq.~\eqref{eq: block-encoding of H_sigma}, can be explicitly constructed with two oracles in analogy with the PREP and SELECT oracles. With the sampling $\sigma$, the two oracles are modified so that they only contain minimal independent unitary terms for encoding the sampled Hamiltonian $H_\sigma$. To account for terms sampled multiple times, we introduce the multiplicity of $\sigma$ for the term $l\in [L]$ as
\begin{equation}
    n_\sigma(l) := |\{i\in[N] \mid \sigma_i = l\}|.
    \label{eq: n_sigma definition}
\end{equation}
Here, $|\cdot|$ denotes the number of elements in the set. Moreover, the number of distinct terms of the sampling is defined as
\begin{eqnarray}
    M_\sigma := \left| \left\{ l\in[L]\mid n_\sigma(l)\ne 0 \right\} \right|.
    \label{eq: M_sigma definition}
\end{eqnarray}
$M_\sigma$ removes all the multiplicity in $\sigma$ and quantifies how many terms are selected by the sampling. Just as $L$ quantifies the gate cost of the standard block-encoding, $M_\sigma$ quantifies that of RBE for the sampling $\sigma$. An example of the multiplicity and the number of distinct terms is shown in Table~\ref{tab: multinomial sampling distinct terms example} in the Supplemental Material. The randomized version of the PREP oracle can be defined as $\text{PREP}_\sigma|0\> := \sum_l \sqrt{n_\sigma(l)/N}|l\>$, and the SELECT oracle in turn is defined as $\text{SELECT}_\sigma := \sum_{l: n_\sigma(l)> 0} |l\>\<l|\otimes V_l + \sum_{l: n_\sigma(l) = 0} |l\>\<l|\otimes 1.$ It is easy to see that $\left(\mathrm{PREP}_\sigma^\dag\otimes1\right)\left(\mathrm{SELECT}_\sigma\right)\left(\mathrm{PREP}_\sigma\otimes1\right)$ provides the block-encoding of $H_\sigma/\lambda$. 

Three remarks are in order. First, RBE yields an unbiased estimator of $H/\lambda$:
\begin{equation}
    \mathbb{E}\left[ ^{A}\<0|U_\sigma|0\>^{A} \right] =
    \frac{1}{\lambda} \mathbb{E}\left[ H_\sigma \right] = \frac{H}{\lambda}.
    \label{eq: unbiasedness}
\end{equation}
$\mathbb{E}$ denotes the expectation over all possible samples $\sigma$. Second, the randomized sampling of $\sigma$ involves classical sampling, but the classical sampling cost is negligible compared to the quantum circuit operations. In particular, using alias sampling, the sampling cost becomes constant with respect to $L$. Finally, the block-encoding of $H_\sigma/\lambda$ (Eq.~\eqref{eq: block-encoding of H_sigma}) is always possible since the spectral norm of $H_\sigma/\lambda$ is always less than or equal to $1$ as shown below:
\begin{equation}
 \left\lVert \frac{H_\sigma}{\lambda} \right\rVert_\infty = \left\lVert \frac{1}{N}\sum_{i\in[N]} V_{\sigma_i} \right\rVert_\infty\leq\frac{1}{N}\sum_{i\in[N]} \left\lVert V_{\sigma_i} \right\rVert_\infty=1.
    \label{eq: abs_H_sigma leq 1}
\end{equation}

\subsection{Error analysis\label{sec: error analysis}}
In this part, we analyze two types of deviations of the RBE channel $\Phi$ from the exact block-encoding $\mathcal{U}_H$: the channel error and the single-shot error. The channel error evaluates the difference between the exact block-encoding and RBE as channels. In contrast, the single-shot error estimates the spread of each trial. At each sampling of $\sigma$, the RBE circuit constructs different block-encoding circuits, and the single-shot error evaluates the mean deviation of those samples. 

We first analyze the channel error of RBE. To estimate the channel error, we restrict the input and output of the ancilla state to $|0\>^A$. This defines the linear map $\left(\mathcal{U}_H-\Phi\right)_{|0\rangle^A\rightarrow|0\rangle^A}$ as follows:
\begin{equation}
    \begin{aligned}
        &\left( \mathcal{U}_H - \Phi \right)_{|0\>^A \to |0\>^A}:\ \mathcal{L}\left( \mathcal{H}^S \right) \rightarrow \mathcal{L}\left( \mathcal{H}^S \right), \\
        &X \mapsto {}^A\langle 0 \rvert \left( \mathcal{U}_H - \Phi \right)
        \left( |0\>^A\<0| \otimes X \right)|0\>^A \\
        &\quad\ \ = \frac{1}{\lambda^2}\left(H X H^\dagger - \sum_\sigma p_\sigma H_\sigma X H_\sigma^\dagger\right),
    \end{aligned}
    \label{eq: projected channel difference}
\end{equation}
where $\mathcal{L}(\mathcal{H}^S)$ denotes the set of linear operators on the system Hilbert space $\mathcal{H}^S$. The distance between $\mathcal{U}_H$ and $\Phi$ is evaluated using the diamond norm \cite{watrousTheoryQuantumInformation2018a}
\begin{equation}
    \begin{split}
        &\left\lVert \left( \mathcal{U}_H-\Phi \right)_{|0\>^A\rightarrow|0\>^A} \right\rVert_\diamond \\
        =& \max_{X^{SR}\in\mathcal{L}(\mathcal{H}^{SR})\backslash\{0\}} \frac{\left\lVert \left[ \left( \mathcal{U}_H-\Phi \right)_{|0\>^A\rightarrow|0\>^A}\otimes1^R \right] \left( X^{SR} \right)\right\rVert_1}{\left\lVert X^{SR} \right\rVert_1},
    \end{split}
    \label{eq: averaged error definition}
\end{equation}
where $R$ is an auxiliary space that has the same dimension as the system, which is sufficient for evaluating the diamond norms, and $\norm{\cdot}_1$ denotes the trace norm (Schatten 1-norm). We find that the error of the RBE channel can be bounded in terms of diamond norm as follows, with its proof deferred to Supplemental Material Sec.~\ref{sec: RBE theory supplemental}.
\begin{thm}[RBE channel error]
   \label{thm: averaged error bound}
   Let $\mathcal{U}_H$ be the exact block-encoding channel defined in Eq.~\eqref{eq: exact block-encoding channel} and $\Phi$ be the RBE channel of $N$ samples given by Definition~\ref{def: rbe}. Then, the following inequality holds for the channel error:
   \begin{equation}
      \left\lVert \left( \mathcal{U}_H-\Phi \right)_{|0\>^A\rightarrow|0\>^A} \right\rVert_\diamond \leq \frac{\sqrt{2}}{N}.
      \label{eq: averaged error bound}
   \end{equation}
\end{thm}

In a similar manner, we obtain the single-shot error of RBE. To quantify the deviation between $\mathcal{U}_H(|0\>^A\<0|\otimes \rho^S)$ and $\mathcal{U}_\sigma(|0\>^A\<0|\otimes\rho^S)$, the single-shot distance in terms of mean absolute error is defined as follows:
\begin{equation}
   \epsilon_{\textnormal{single-shot}} := \max_{\rho^S\in \mathcal{D}(\mathcal{H}^S)} \sum_\sigma p_\sigma \left\lVert \left( \mathcal{U}_H - \mathcal{U}_\sigma \right)_{|0\>^A\rightarrow|0\>^A}  \left( \rho^S \right)\right\rVert_1,
   \label{eq: single-shot error}
\end{equation}
where $\mathcal{D}(\mathcal{H}^S)\subseteq\mathcal{L}(\mathcal{H}^S)$ is the set of density operators on the system space and $\left( \mathcal{U}_H - \mathcal{U}_\sigma \right)_{|0\>^A\rightarrow|0\>^A}$ is defined by replacing $\Phi$ with $\mathcal{U}_\sigma$ in Eq.~\eqref{eq: projected channel difference}
\begin{equation}
    \left( \mathcal{U}_H - \mathcal{U}_\sigma \right)_{|0\>^A \to |0\>^A}(X)= \frac{1}{\lambda^2}\left(H X H^\dagger - H_\sigma X H_\sigma^\dagger\right).
\end{equation}
The single-shot error characterizes the error for each sampling $\sigma$, and is evaluated in the following theorem. The proof is given in the Supplemental Material Sec.~\ref{sec: RBE theory supplemental}.

\begin{thm}[RBE single-shot error]
   \label{thm: RBE single-shot error}
   The single-shot error for the RBE defined in Eq.~\eqref{eq: single-shot error} with $N$ samples is bounded as:
   \begin{equation}
      \epsilon_{\textnormal{single-shot}} \leq \frac{1}{\sqrt{N}}+\mathcal{O}\left( \frac{1}{N^{3/2}} \right).
    \end{equation}
\end{thm}
The quadratic suppression of the averaged RBE error reflects a general benefit of classical randomization: unbiased fluctuations cancel first-order interference terms upon averaging, leaving a residual governed by their second moments. Such a mechanism underlies a broad range of error suppression techniques, such as randomized dynamical decoupling \cite{viola_random_2005} and mixed-unitary gate synthesis \cite{hastings_turning_2016,campbell_shorter_2017}. For RBE, the deviation of each sample is 
\begin{equation}
    H_\sigma\rho H_\sigma^\dagger - H\rho H^\dagger = \Delta_\sigma\rho H^\dagger + H\rho\Delta_\sigma^\dag + \Delta_\sigma\rho\Delta_\sigma^\dagger,
\end{equation}
where $\Delta_\sigma := H_\sigma - H$ and $\mathbb{E}[\Delta_\sigma] = 0$. The first and second terms are linear in $\Delta_\sigma$ and vanish in the averaged map, although they remain in individual realizations. This cancellation reduces the sampling fluctuation of $\mathcal{O}(1/\sqrt{N})$ to a residual bias of $\mathcal{O}(1/N)$, creating the quadratic difference in the error scaling.

\subsection{Cost analysis\label{sec: Analysis of the cost of RBE}}
In this part, we develop a faithful proxy for the implementation cost of RBE. While the cost of standard block-encoding scales with the number of terms $L$, that of RBE scales with the number of distinct terms $M_\sigma$ for a sampling $\sigma$. Since $M_\sigma$ is a random variable, we adopt its expectation $\mathbb{E}[M_\sigma]$ as the cost metric. We first express $\mathbb{E}[M_\sigma]$ in terms of $N$ and the coefficients $\{h_l\}$, and show that its relative fluctuation vanishes as $\mathbb{E}[M_\sigma]$ grows. We then evaluate $\mathbb{E}[M_\sigma]$ for exponentially and polynomially decaying coefficients and summarize the results in Table~\ref{tab: decay model comparison}.

For an arbitrary normalized coefficient distribution $\{p_l\}_{l\in[L]}$ and any number of samples $N\in\mathbb{N}$, the RBE cost $\mathbb{E}[M_\sigma]$ and its fluctuation $\mathrm{Var}[M_\sigma]$ are given by
\begin{align}
    \label{eq: expectated number of distinct terms}
    &\mathbb{E}[M_\sigma] = \sum_{l \in[L]}\left[ 1 - \left( 1 - p_l \right)^N \right], \\
    \begin{split}
        &\mathrm{Var}[M_\sigma] = \sum_{l\in[L]}(1 - p_l)^N\left[ 1 - \left( 1 - p_l \right)^N \right] \\
        &+ \sum_{\substack{l,l'\in[L]\\ l\ne l'}}\left[ \left( 1 - p_l - p_{l'} \right)^N - (1 - p_l)^N(1 - p_{l'})^N \right],
        \label{eq: general equation for var M_sigma}
    \end{split}
\end{align}
and satisfy
\begin{equation}
    \mathrm{Var}[M_\sigma]\leq \mathbb{E}[M_\sigma]\quad\text{and}\quad \mathrm{Var}[M_\sigma]\leq L - \mathbb{E}[M_\sigma].
    \label{eq: upper bounds of var M_sigma}
\end{equation}
These relations are proved as Proposition~\ref{prop: general scaling laws of M_sigma} in the Supplemental Material. The inequality $\mathrm{Var}[M_\sigma]\leq \mathbb{E}[M_\sigma]$ indicates that $\mathbb{E}[M_\sigma]$ is a measure of cost with converging relative fluctuation in the limit $\mathbb{E}[M_\sigma]\to\infty$. Its relative fluctuation $\sqrt{\mathrm{Var}[M_\sigma]}/\mathbb{E}[M_\sigma]$ never exceeds $1/\sqrt{\mathbb{E}[M_\sigma]}$, which indicates that the relative fluctuation of $M_\sigma$ becomes smaller as the number of distinct terms increases. Therefore, the relative fluctuation of the cost becomes smaller for larger systems and $\mathbb{E}[M_\sigma]$ becomes a faithful proxy of the cost as we increase $N$.

To further discuss the benefit of RBE under practical setups, we consider two physically motivated families of LCU coefficients: exponentially decaying coefficients, which arise from short-range interactions and localized orbitals in quantum chemistry Hamiltonians \cite{brouderExponentialLocalizationWannier2007,douglas_quantum_2015,biddle_predicted_2010}, and polynomially decaying coefficients, which arise from long-range power-law interactions such as Coulomb, dipolar, and van der Waals interactions \cite{defenuLongrangeInteractingQuantum2023,bernienProbingManybodyDynamics2017,browaeysManybodyPhysicsIndividually2020}. The physical origin of these distributions is further detailed in Sec.~\ref{sec: coef distribution supplemental} of the Supplemental Material. 
Concretely, the exponentially decaying probability distribution is defined by
\begin{equation}
    p_l = ce^{-lr},
    \qquad
    c := \frac{1-e^{-r}}{1-e^{-rL}},
    \label{eq: exponential decay coefficients}
\end{equation}
where $r>0$ denotes the decay rate and $c$ denotes the normalization factor, and the polynomially decaying distribution by
\begin{equation}
    p_m = \frac{b}{m^s}\quad\text{with}\quad b := \frac{1}{\sum_{m=1}^{L} m^{-s}},\quad s > 0,
    \label{eq: polynomial decay coefficients}
\end{equation}
where we conveniently relabel the terms by $m:=l+1\in\{1, \cdots, L\}$. Here, $s$ denotes the exponent and $b\leq 1$ is the normalization factor. Note that as $r\to0$ and $s\to1$ from above, the decay speed of the coefficients becomes slower and the tail becomes heavier. 

\begin{table}[htb]
    \centering
    \caption{Summary of the RBE cost under the two coefficient-decay models. We assume $L, N\gg1/r\geq1$ for the exponential decay, and $(bN)^{1/s}<L$ with fixed $s>1$ for the polynomial decay.}
    \label{tab: decay model comparison}
    \begin{ruledtabular}
        \begin{tabular}{lccc}
            & \shortstack{exponential\\$h_l\propto e^{-rl}$} & \shortstack{polynomial\\$h_m\propto m^{-s}$, $s>1$} & \shortstack{polynomial\\$s\leq 1$} \\
            \hline
            $\mathbb{E}[M_\sigma]$ & $\displaystyle\mathcal{O}\left(\frac{1}{r}\log(Nr)\right)$ & $\Theta\left( N^{1/s}\right)$ & $\mathcal{O}(N)$ \\
            $\mathrm{Var}[M_\sigma]$ & $\displaystyle\mathcal{O}\left(\frac{1}{r}\right)$ & $\mathcal{O}\left( N^{1/s} \right)$ & --- \\
        \end{tabular}
    \end{ruledtabular}
\end{table}
For the two distributions, we estimate the expected cost $\mathbb{E}[M_\sigma]$ in Propositions~\ref{prop: exp decay distinct number M expected number} and \ref{prop: poly decay distinct number M expected number} in the Supplemental Material, whose results are summarized in Table~\ref{tab: decay model comparison}. The bound $\mathbb{E}[M_\sigma] \leq N$ for $s\leq 1$ in the table follows by definition. In Propositions~\ref{prop: exp decay distinct number M variance} and \ref{prop: poly decay distinct number M variance} in the Supplemental Material, we also derive the variance of $M_\sigma$ and tighten the upper bound of $\mathrm{Var}[M_\sigma]$ compared to Eq.~\eqref{eq: upper bounds of var M_sigma}. The results displayed in the table show the advantage of RBE over the exact block-encoding. We can interpret the usefulness of RBE from these asymptotic behaviors. The fact that $L$ does not appear in the asymptotic scalings indicates that even if $L$, the total number of LCU terms, increases, the cost of RBE stays the same. Put differently, $\mathbb{E}[M_\sigma]/L\rightarrow0$ as $L$ goes to infinity for fixed values of $r$, $s$, and $N$. In this limit, we can make the relative encoding cost arbitrarily small by RBE. 

\section{RBE applications\label{sec: RBE applications}}
\begin{table*}[htb]
   \centering
   \caption{Summary of the cost of the observable estimation and the spectral estimation, measured by the number of distinct terms in a single use of the block-encoding: $L$ for the exact block-encoding, $\mathbb{E}[M_\sigma]$ for RBE, and $M$ for the deterministic truncation. $\epsilon_\mathrm{obs}$ is the bias of observable estimation introduced in Eq.~\eqref{eq: epsilon measure definition}. $\epsilon_\mathrm{spec}$ and $\delta_\mathrm{spec}$ are the error and the failure probability in spectral estimation introduced in Eq.~\eqref{eq: RBE spectrum error and success probability}. The costs of RBE are given in Corollaries~\ref{cor: observable exponential}--\ref{cor: spectral polynomial}, and those of the deterministic truncation in Propositions~\ref{prop: observable exponential deterministic}--\ref{prop: spectral polynomial deterministic}, Sec.~\ref{sec: deterministic truncation supplemental} in the Supplemental Material. The $\mathcal{O}$ notation hides constants depending on $s$ but keeps the dependence on $r$; all entries further assume that $L$ exceeds the corresponding cost and that the target precision is sufficiently high, as specified in the corresponding corollaries and propositions.}
   \label{tab: cost comparison applications}
   \begin{ruledtabular}
      \begin{tabular}{llcc}
         & & exponential, $h_l\propto e^{-rl}$ & polynomial, $h_m\propto m^{-s}$, $s>1$ fixed \\
         \hline
         \rule{0pt}{3ex}
         \multirow{3}{*}[-2pt]{Observable estimation} & Exact block-encoding & $L$ & $L$ \\
         & RBE (ours) & $\displaystyle \mathcal{O}\left(r^{-1}\log\left( r\lambda^2\norm{O}_\infty/\epsilon_\mathrm{obs} \right)\right) $ & $ \displaystyle \mathcal{O}\left(\left( \lambda^2\norm{O}_\infty/\epsilon_\mathrm{obs} \right)^{1/s} \right)$ \\
         & Deterministic truncation (ours) & $\displaystyle \mathcal{O}\left(r^{-1}\log\left( \lambda^2\norm{O}_\infty/\epsilon_\mathrm{obs} \right)\right)$ & $ \displaystyle \mathcal{O}\left(\left( \lambda^2\norm{O}_\infty/\epsilon_\mathrm{obs} \right)^{1/(s-1)} \right)$ \\
         \hline
         \rule{0pt}{3ex}
         \multirow{3}{*}[-6pt]{Spectral estimation} & Exact block-encoding & $L$ & $L$ \\
         & RBE (ours) & $\displaystyle\mathcal{O}\left(r^{-1}\log\left[ r \lambda^2/(\delta_\mathrm{spec}\epsilon_\mathrm{spec}^2)\right] \right)$ & $\displaystyle\mathcal{O}\left( \left[ \lambda^2/(\delta_\mathrm{spec} \epsilon_\mathrm{spec}^2) \right]^{1/s}\right)$ \\
         & Deterministic truncation (ours) & $\displaystyle \mathcal{O}\left( r^{-1}\log\left[ \lambda/\left(\sqrt{\delta_\mathrm{spec}}\epsilon_\mathrm{spec}\right) \right]\right)$ & $ \displaystyle \mathcal{O}\left(\left[ \lambda/\left(\sqrt{\delta_\mathrm{spec}}\epsilon_\mathrm{spec}\right) \right]^{1/(s-1)} \right)$ \\
      \end{tabular}
   \end{ruledtabular}
\end{table*}

In this section, we apply RBE to two tasks, namely, observable estimation and spectral estimation, and compare its cost with those of deterministic methods. To assess the benefits of randomization, we additionally evaluate another protocol to remove the cost $L$, namely, deterministic truncation, which retains the largest $M$ terms and discards the remaining $L-M$ terms. Specifically, for sorted coefficients in descending order, $h_0\geq \cdots\geq h_{L-1}$, we define the deterministically truncated operator as $H^\mathrm{det}_M := \sum_{j\in[M]}h_jV_j$. The truncation order $M$ serves as the cost measure and is compared with the expected number of distinct terms in RBE, $\mathbb{E}[M_\sigma]$.

% The costs for exact block-encoding, RBE, and deterministic truncation for the two tasks are summarized in Table~\ref{tab: cost comparison applications}.
% and two messages can be read from the table. 

Before diving into the details, we overview the obtained results as summarized in Table~\ref{tab: cost comparison applications}. Here, two main observations emerge from the comparisons between the exact block-encoding, RBE, and deterministic truncation. First, the RBE cost does not depend on $L$, which gives RBE a practical advantage over the exact block-encoding when the number of terms $L$ is large. In particular, the advantage persists in larger systems as long as $\log(\lambda)/r$ or $\lambda^{2/s}$ grows more slowly than $L$ for the exponentially or polynomially decaying coefficients, respectively. Second, RBE has an advantage over the deterministic truncation when the tail of the coefficients becomes heavier. The table shows that, for the exponential decay, the RBE scaling is worse than that of the deterministic truncation for both tasks. In contrast, RBE observable estimation for the polynomial decay is always better than the deterministic truncation, and the advantage becomes greater as the exponent $s$ approaches $1$. For the spectral estimation, RBE always underperforms when $s>2$, but outperforms when $1<s<2$. Given that a smaller $s$ gives a heavier tail and that exponential decay has the lightest tail among the distributions considered, these results suggest that the advantage of RBE over deterministic truncation grows as the tail of the coefficients becomes heavier.

The deterministic truncation costs in Table~\ref{tab: cost comparison applications} are derived in Sec.~\ref{sec: deterministic truncation supplemental} of the Supplemental Material. For spectral estimation, these upper bounds are tight in terms of $\lambda$ and $\epsilon_\mathrm{spec}$. As shown in Sec.~\ref{sec: worst case deterministic truncation supplemental} of the Supplemental Material, the worst case arises when the LCU unitaries mutually commute, which occurs, for example, in frustration-free Hamiltonians. In the limit of $L\to\infty$, the truncation order then scales as $M = \Theta\left( \log(\lambda/\epsilon_\mathrm{spec}) \right)$ for the exponential decay and $M = \Theta\left( (\lambda/\epsilon_\mathrm{spec})^{1/(s-1)} \right)$ for the polynomial decay. Since the RBE cost scales as $\mathcal{O}\left( (\lambda/\epsilon_\mathrm{spec})^{2/s} \right)$ at fixed $\delta_\mathrm{spec}$, RBE has an unequivocal advantage over deterministic truncation in this worst case for $1 < s < 2$.

\subsection{RBE for observable estimation\label{sec: RBE application observable estimation}}
The first application of RBE is the estimation of
\begin{equation}
    \Tr\left[ OH\rho H^\dag \right]
    \label{eq: estimation of O for H rho H^dag}
\end{equation}
for an observable $O$, a quantum state $\rho$, and an operator $H$ given in the LCU form of Eq.~\eqref{eq: LCU Hamiltonian}. This quantity appears, for example, in the quantum Lanczos method for ground-state energy estimation, where the Hamiltonian and overlap matrix elements between the Krylov states $H^k|\psi_0\rangle$ take the form of Eq.~\eqref{eq: estimation of O for H rho H^dag} \cite{kirbyExactEfficientLanczos2023,lanczosIterationMethodSolution1950}; see Sec.~\ref{sec: observable estimation supplemental} of the Supplemental Material.

To estimate the quantity in Eq.~\eqref{eq: estimation of O for H rho H^dag} with RBE, we use a Hadamard test that requires one query to the RBE of $H$ and a block-encoding of $O$ (see Procedure~\ref{proc: RBE Hadamard test} in the Supplemental Material). The resulting estimator corresponds to $\Tr\!\left[O\sum_\sigma p_\sigma H_\sigma\rho H_\sigma^\dag\right]$, so we define the observable estimation bias as follows,
\begin{equation}
    \epsilon_\mathrm{obs} := \max_{\rho\in \mathcal{D}(\mathcal{H})}\left| \Tr\left[ O\left( H\rho H^\dag - \sum_\sigma p_\sigma H_\sigma\rho H_\sigma^\dag \right) \right] \right|.
    \label{eq: epsilon measure definition}
\end{equation}
We remark that the total estimation error with RBE consists of a bias bounded by $\epsilon_\mathrm{obs}$ and the statistical error due to the finite number of measurement shots. As in the exact block-encoding case, the statistical error can be suppressed by increasing the number of shots. We therefore focus on $\epsilon_\mathrm{obs}$.

Combining the channel error bound, Theorem~\ref{thm: averaged error bound}, with the definition of $\epsilon_\mathrm{obs}$, one can show that $\epsilon_\mathrm{obs}\leq \epsilon$ whenever the sample number satisfies
\begin{equation}
   N\geq\frac{\sqrt{2}\lambda^2\norm{O}_\infty}{\epsilon}.
   \label{eq: sufficient sample number observable}
\end{equation}
This statement is proved as Theorem~\ref{thm: cost of measurement with RBE} in the Supplemental Material. Notably, it is independent of $L$ and of the coefficient distribution, which enters only when $N$ is converted into the RBE cost $\mathbb{E}[M_\sigma]$ through Eq.~\eqref{eq: expectated number of distinct terms}. Performing this conversion, we obtain upper bounds on the RBE cost of observable estimation for exponentially and polynomially decaying coefficients in Corollaries~\ref{cor: observable exponential} and \ref{cor: observable polynomial} in the Supplemental Material. The resulting asymptotic scalings are summarized in Table~\ref{tab: cost comparison applications}.

\subsection{Spectral estimation through phase estimation\label{sec: RBE application spectral estimation}}
The second application is spectral estimation of $H$ using the Szegedy walk operator \cite{szegedyQuantumSpeedUpMarkov2004}. References~\cite{babbushEncodingElectronicSpectra2018, yoshioka2024hunting} suggest the use of the walk operator for the estimation of the eigenvalues of the Hamiltonian $H$ with its block-encoding. Throughout this section, we assume that each LCU operator $V_l\ (^\forall l\in[L])$ is self-inverse, i.e., $V_l = V_l^\dag$, which is sufficient to construct the walk operator \cite{babbushEncodingElectronicSpectra2018,szegedyQuantumSpeedUpMarkov2004}. Such an LCU decomposition can be achieved by choosing, for example, Pauli strings as the decomposition basis \cite{georgesPauliDecompositionFast2025a}. Let the eigenvectors and eigenvalues of $H$ and $H_\sigma$ be
\begin{equation}
    H|k\> = E_k|k\>,\quad H_\sigma|k_\sigma\> = E_k^{(\sigma)}|k_\sigma\>.
    \label{eq: eigenvalue equations for H and H_sigma}
\end{equation}

To estimate the original spectrum $\{E_k\}$ with RBE, we perform repeated trials of spectral estimation~\cite{nielsenQuantumComputationQuantum2010} using a randomized walk operator. With the two primitives $\mathrm{PREP}_\sigma$ and $\mathrm{SELECT}_\sigma$ introduced in Sec.~\ref{sec: RBE definition}, the randomized walk operator is defined as
\begin{equation}
    \mathcal{W}_\sigma = \left( 2\text{PREP}_\sigma|0\>\<0|\text{PREP}_\sigma^\dag - 1 \right)\text{SELECT}_\sigma.
    \label{eq: randomized walk operator}
\end{equation}
The spectrum of this operator is $\mathrm{spec}(\mathcal{W}_\sigma) = \left\{e^{\pm i\arccos(E/\lambda)}\,\middle|\, E \in \text{spec}(H_\sigma)\right\}$ \cite{babbushEncodingElectronicSpectra2018}. For the phase estimation, we assume that the input state is the original eigenvector $|k\>$. In each trial, we draw $\sigma$ only once and use the same $\mathcal{W}_\sigma$ throughout the whole circuit.

In each trial, the input $|k\>$ is projected onto an eigenstate $|k'_\sigma\>$ of $H_\sigma$ with probability $|\<k|k'_\sigma\>|^2$. The output then deviates from $E_k$ by the RBE spectral deviation $|E_k - E_{k'}^{(\sigma)}|$, in addition to the phase-estimation error, which is controlled by the number of ancilla qubits in the standard way. We therefore define the spectral error $\epsilon_\mathrm{spec}$ and the single-trial failure probability $\delta_\mathrm{spec}$ of RBE by
\begin{equation}
    \begin{split}
        &\text{Prob}\left[ \left| E_k - E_{k'}^{(\sigma)} \right| \geq \epsilon_\mathrm{spec} \right] \\
        &= \sum_\sigma p_\sigma\sum_{k':\left|E_k - E_{k'}^{(\sigma)}\right| \geq \epsilon_\mathrm{spec}} |\<k|k'_\sigma\>|^2 \leq \delta_\mathrm{spec}.
    \end{split}
    \label{eq: RBE spectrum error and success probability}
\end{equation}
The phase estimation procedure with RBE and the definition of $\epsilon_\mathrm{spec}$ and $\delta_\mathrm{spec}$ are discussed in more detail in Sec.~\ref{sec: spectral estimation with RBE supplemental} of the Supplemental Material.

Since $\sigma$ is sampled independently in each trial, we can apply the standard median trick: as long as the failure probability of a single trial is below $1/2$, taking the median of the eigenvalue estimates from $\mathcal{O}(\log(1/\delta))$ trials reduces the overall failure probability to at most $\delta$. Hence $\delta_\mathrm{spec}$ can be fixed to a constant, e.g., $\delta_\mathrm{spec}=1/8$ (Remark~\ref{rem: phase estimation error} in the Supplemental Material).

We show in Theorem~\ref{thm: query complexity for RBE phase estimation} of the Supplemental Material that Eq.~\eqref{eq: RBE spectrum error and success probability} is satisfied whenever
\begin{equation}
    N \geq\frac{\lambda^2 - E_k^2}{\delta_\mathrm{spec}\epsilon_\mathrm{spec}^2}
    \label{eq: sample number for RBE phase estimation}
\end{equation}
holds for the sample number. As in the observable estimation, this sufficient condition is independent of $L$, and converting $N$ into $\mathbb{E}[M_\sigma]$ yields upper bounds on the RBE cost for exponentially and polynomially decaying coefficients in Corollaries~\ref{cor: spectral exponential} and \ref{cor: spectral polynomial} in the Supplemental Material. The resulting asymptotic scalings are summarized in Table~\ref{tab: cost comparison applications}.

Because Table~\ref{tab: cost comparison applications} compares upper bounds, the comparison is conclusive only where the bounds are tight. The upper bounds may overestimate the actual cost, and the actual scaling may differ. We therefore also perform numerical tests in the next section.

\section{RBE numerical simulation\label{sec: RBE numerical simulation}}
In this section, we numerically evaluate the costs of RBE and deterministic truncation and show that RBE indeed has an advantage over other methods. In all the numerically obtained results, RBE reduces the cost of exact block-encoding by allowing errors $\epsilon_\mathrm{obs}$ and $\epsilon_\mathrm{spec}$. As predicted in Sec.~\ref{sec: RBE applications}, the advantage of RBE over deterministic truncation grows as the tail of the coefficients becomes heavier, and we observe this trend in both observable estimation and spectral estimation. Moreover, the advantage of RBE over exact block-encoding grows with the number of terms $L$ in both tasks. For observable estimation, this holds at fixed one-norm $\lambda$ since the cost also depends on $\lambda$. For spectral estimation of the long-range Ising model, it holds even though $\lambda$ increases with the number of sites.

\subsection{Observable estimation numerical test\label{sec: numerics observable}}
\begin{figure*}
    \hspace*{-1cm}\raisebox{-\height}{\includegraphics[width = 6cm]{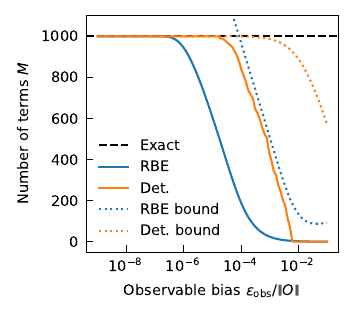}}
    \hspace*{-5.8cm}\rlap{\raisebox{-\height}{{\fontencoding{T1}\fontfamily{DejaVuSans-TLF}\selectfont (a)}}}\hspace*{5.4cm}
    \raisebox{-\height}{\includegraphics[width=4.5cm]{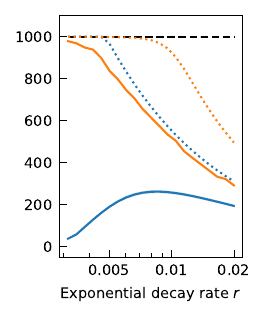}}\hspace*{-4.3cm}\rlap{\raisebox{-\height}{\fontencoding{T1}\fontfamily{DejaVuSans-TLF}\selectfont (b)}}\hspace*{4cm}%
    \raisebox{-\height}{\includegraphics[width=4.5cm]{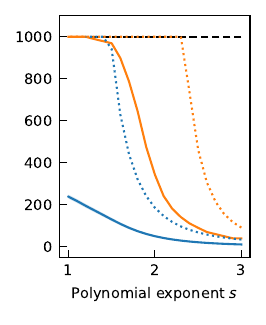}}\hspace*{-4.3cm}\rlap{\raisebox{-\height}{\fontencoding{T1}\fontfamily{DejaVuSans-TLF}\selectfont (c)}}\hspace*{4cm}
    \raisebox{-\height}{\includegraphics[width=4.5cm]{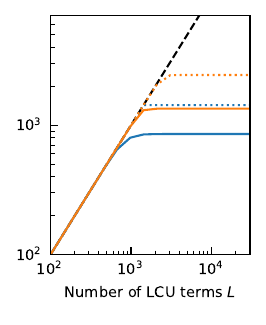}}\hspace*{-4.3cm}\rlap{\raisebox{-\height}{\fontencoding{T1}\fontfamily{DejaVuSans-TLF}\selectfont (d)}}\hspace*{4cm}
    \caption{\label{fig: obs est main fig}\textbf{Costs of RBE ($\mathbb{E}[M_\sigma]$) and the deterministic truncation ($M$) for observable estimation.} Blue and orange solid lines show the numerical results for RBE and the deterministic truncation, respectively, dotted lines of the same colors show their theoretical upper bounds, and the black dashed line shows the number of terms $L$ required for the exact block-encoding.
    \textbf{(a)} The observable estimation bias $\epsilon_\mathrm{obs}$ versus the cost $M$ for the random 4-local Hamiltonian with exponentially decaying coefficients ($r = 0.005$). The upper bounds are given by Corollary~\ref{cor: observable exponential} and Proposition~\ref{prop: observable exponential deterministic} of the Supplemental Material.
    \textbf{(b)} The decay rate $r$ versus $M$ for the exponentially decaying coefficients, Eq.~\eqref{eq: exponential decay coefficients}, with the same upper bounds as in (a).
    \textbf{(c)} The exponent $s$ versus $M$ for the polynomially decaying coefficients, Eq.~\eqref{eq: polynomial decay coefficients}, with the upper bounds given by Corollary~\ref{cor: observable polynomial} and Proposition~\ref{prop: observable polynomial deterministic} of the Supplemental Material.
    In (b) and (c), the bias is fixed at $\epsilon_\mathrm{obs}/\norm{O}_\infty = 10^{-4}$.
    \textbf{(d)} The number of terms $L$ versus $M$ for the exponentially decaying 6-local Hamiltonian ($r = 0.005$), with the same upper bounds as in (a). The bias is $\epsilon_\mathrm{obs}/\norm{O}_\infty = 10^{-5}$.
    }
\end{figure*}
We first numerically compare the cost of the exact block-encoding, RBE, and the deterministic truncation for the task of estimating $\Tr\left[OH\rho H^\dag\right]$. The cost is measured by the number of distinct terms in a single use of the block-encoding: $L$ for the exact block-encoding, $\mathbb{E}[M_\sigma]$ for RBE, and $M$ for the deterministic truncation. We compare the behavior of those numbers when sweeping $\epsilon_\mathrm{obs}$, $r$, $s$, and $L$.

For the block-encoded operator $H$, we consider quantum chemistry Hamiltonians and random $k$-local Hamiltonians for the observable estimation. For quantum chemical Hamiltonians, we choose hydrogen chains \ce{H2}, \ce{H4}, and \ce{H6} with adjacent atoms separated by 0.74\AA, and diatomic molecules \ce{HF} and \ce{LiH}. %, which is the equilibrium distance between two hydrogen atoms for \ce{H2}.
The LCU form is obtained by performing a restricted Hartree-Fock calculation \cite{alma990121818970107026} to obtain the molecular orbitals, constructing the electronic Hamiltonian, and applying the Jordan-Wigner transformation \cite{jordanUberPaulischeAquivalenzverbot1928,sunRecentDevelopmentsSCF2020,mccleanOpenFermionElectronicStructure2020}. The STO-3G basis set is used. For the random $k$-local random Hamiltonian $H = \sum_{l\in[L]}h_lV_l$, the unitaries are obtained by $V_l = \mathrm{sign}_l \, P_l$, where $h_l$ follows either the exponential decay, Eq.~\eqref{eq: exponential decay coefficients}, or the polynomial decay, Eq.~\eqref{eq: polynomial decay coefficients}, and the coefficients are normalized to $\lambda = 1$. $P_l$ is a random $k$-local Pauli operator dressed with a random sign $\mathrm{sign}_l \in \{-1,+1\}$. The observable $O$ is also a random Pauli string. Details of the cost calculation are given in Sec.~\ref{sec: numerical observable estimation supplemental} of the Supplemental Material.

\begin{table}
    \caption{\label{tab: rbe_efficiency}
    Comparison of the costs to estimate $\Tr\!\left[ O H \rho H^\dagger \right]$ for $\lVert O \rVert_\infty = 1$ and $\epsilon_{\mathrm{obs}} = 0.1\ \text{Hartree}^2$. The decay rate $r$ is obtained from a least-squares linear fit of $\log|h_l|$ against the term index $l$ with the absolute value of the Pearson correlation coefficient exceeding 0.9 for all molecules.}
    \begin{ruledtabular}
        \begin{tabular}{lcccccc}
            Mol. & \multicolumn{1}{c}{$L$} & \multicolumn{1}{c}{$\lambda$} & \multicolumn{1}{c}{\shortstack{Decay rate\\$r$}} &
            \multicolumn{1}{c}{\shortstack{RBE\\$\mathbb{E}[M_\sigma]$}} & \multicolumn{1}{c}{\shortstack{Term count ratio \\ $r_\mathrm{RBE} := \mathbb{E}[M_\sigma]/L$}} & \shortstack{Det. tr.\\$M$} \\
            \hline
            \ce{H2} & 15 & 1.98 & 0.127 & 9.75 & 0.650 & 13\\
            \ce{H4}  & 185 & 9.40 & 0.0204 & 31.6 & 0.171 & 166\\
            \ce{H6} & 919 & 22.9 & 0.00484 & 207 & 0.226 & 835\\
            \ce{HF} & 631 & 139 & 0.00946 & 581 & 0.922 & 631 \\
            \ce{LiH} & 631 & 16.5 & 0.00903 & 91.9 & 0.146 & 529\\
        \end{tabular}
    \end{ruledtabular}
\end{table}

The results for the quantum chemistry Hamiltonian are summarized in Table~\ref{tab: rbe_efficiency}, which reveals the advantage of RBE over the deterministic methods. The table shows that RBE is effective and reduces the costs if we allow the bias $\epsilon_\mathrm{obs} = 0.1\ \text{Hartree}^2$. Specifically, the ratio of the expected number of terms between RBE and exact block-encoding $r_\mathrm{RBE}:= \mathbb{E}[M_\sigma] / L$, referred to in the following as the term count ratio, is 65\% in \ce{H2}, 17\% in \ce{H4}, 23\% in \ce{H6}, 92\% in \ce{HF}, and 15\% in \ce{LiH}. 

The table shows that the term count ratio $r_\mathrm{RBE}$ does not decrease monotonically with the system size; along the hydrogen chain, it increases from \ce{H4} to \ce{H6}. For exponentially decaying coefficients, Table~\ref{tab: cost comparison applications} gives $r_\mathrm{RBE} \sim (rL)^{-1} \log(r\lambda^2/\epsilon_\mathrm{obs})$. Since $\lambda$ enters only logarithmically, the advantage of RBE over the exact block-encoding grows with the system size as long as $1/r$ grows more slowly than $L$. The table also shows the advantage of RBE over the deterministic truncation. In all systems, we find that the RBE cost $\mathbb{E}[M_\sigma]$ is smaller than the deterministic truncation cost $M$ for any $\epsilon_\mathrm{obs} \leq 0.1\, \text{Hartree}^2$.

The advantage of RBE is also shown for random $k$-local Hamiltonians. Figure~\ref{fig: obs est main fig} compares the costs of exact block-encoding, RBE, and deterministic truncation. In panels (a), (b), and (c), we fix $n=6$ qubits, $k=4$-local terms, and $L=1000$, and for panel (d) we use $n = 9$, $k = 6$. In panel (a), the numerically obtained costs $\mathbb{E}[M_\sigma]$ and their analytical bounds agree in terms of the scaling. The advantage of RBE over the exact encoding is also apparent. At the bias $\epsilon_\mathrm{obs} = 0.001$, the term count ratio $r_\mathrm{RBE}$ is $2.5\%$. Moreover, the graph also suggests that RBE is consistently better than the deterministic truncation. Panel (d) shows that the advantage of RBE over the exact block-encoding increases when $L$ becomes larger. While the exact block-encoding cost scales with $L$, the RBE cost saturates and becomes constant. The RBE cost is also smaller than the deterministic truncation cost.
        
Panels (b) and (c) of Fig.~\ref{fig: obs est main fig} confirm that the advantage of RBE over the deterministic truncation increases as the tail becomes heavier, i.e., when the coefficients become more uniform. We sweep the exponential decay rate $r$ and polynomial decay exponent $s$ at a fixed bias, $\epsilon_\mathrm{obs} = 10^{-4}$. In panel (b), as $r$ becomes smaller, the gap between the deterministic truncation cost and RBE cost widens, which supports the analytical result that RBE becomes advantageous when the tail of the coefficients becomes heavier, as a smaller $r$ represents a more uniform coefficient distribution. Panel (c) shows the same trend for the polynomially decaying coefficients: as the exponent $s$ approaches 1 and the tail becomes heavier, the gap between the costs of RBE and the deterministic truncation widens.

The advantages of RBE over the exact block-encoding and the deterministic truncation are also observed for other decay rates and for polynomially decaying coefficients, as shown in Fig.~\ref{fig: obs est artificial Hamiltonians} of the Supplemental Material.

\begin{figure*}
    \hspace*{-1cm}\raisebox{-\height}{\includegraphics[width = 6cm]{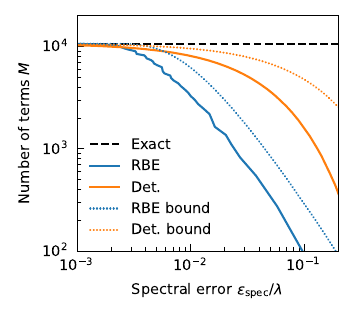}}
    \hspace*{-5.8cm}\rlap{\raisebox{-\height}{{\fontencoding{T1}\fontfamily{DejaVuSans-TLF}\selectfont (a)}}}\hspace*{5.4cm}
    \raisebox{-\height}{\includegraphics[width=4.5cm]{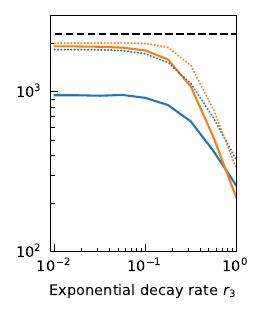}}\hspace*{-4.3cm}\rlap{\raisebox{-\height}{\fontencoding{T1}\fontfamily{DejaVuSans-TLF}\selectfont (b)}}\hspace*{3.9cm}%
    \raisebox{-\height}{\includegraphics[width=4.5cm]{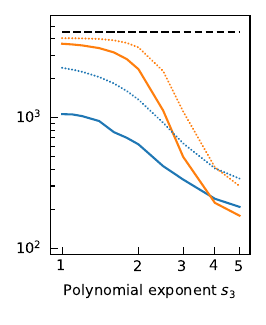}}\hspace*{-4.3cm}\rlap{\raisebox{-\height}{\fontencoding{T1}\fontfamily{DejaVuSans-TLF}\selectfont (c)}}\hspace*{4cm}
    \raisebox{-\height}{\includegraphics[width=4.5cm]{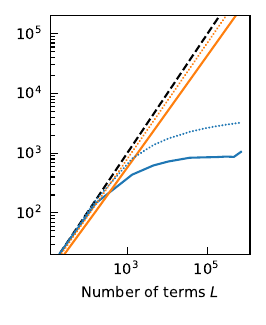}}\hspace*{-4.3cm}\rlap{\raisebox{-\height}{\fontencoding{T1}\fontfamily{DejaVuSans-TLF}\selectfont (d)}}\hspace*{3.9cm}
    
    \caption{
    \label{fig: spec est main fig}\textbf{Costs of RBE ($\mathbb{E}[M_\sigma]$) and the deterministic truncation ($M$) for spectral estimation.} 
    % The ground-state energy of
    We take the target Hamiltonian to be the long-range Ising model, Eq.~\eqref{eq: def long-range Ising Hamiltonian}, without the transverse field ($g = 0$). The notation follows that of Fig.~\ref{fig: obs est main fig}.
    \textbf{(a)} The spectral error $\epsilon_\mathrm{spec}$, normalized by $\lambda$, versus the cost $M$ for the polynomially decaying couplings ($n = 40$, $s_2 = s_3 = 2$). \textbf{(b)} The decay rate $r_3$ of the three-body couplings versus $M$ for the exponentially decaying couplings ($n = 24$, $r_2 = 0.5$). \textbf{(c)} The exponent $s_3$ of the three-body couplings versus $M$ for the polynomially decaying couplings ($n = 30$, $s_2 = 2$). \textbf{(d)} The number of terms $L$ versus $M$ for the polynomially decaying couplings ($s_2 = s_3 = 2$). In (b)--(d), the spectral error is fixed to $\epsilon_\mathrm{spec} = 0.03\lambda$ for every data point.}
\end{figure*}

\subsection{Spectral estimation numerical test}
We next compare the costs of RBE and the deterministic truncation for the spectral estimation of the ground-state energy $E_0$. As the block-encoded operator, we use the long-range transverse-field Ising model Hamiltonian with three-body interactions on $n$ sites,
\begin{equation}
    H = \sum_{i<j}J_{ij}\frac{1 - Z_iZ_j}{2} + \sum_{i<j<k}K_{ijk}\frac{1 - Z_iZ_jZ_k}{2} - g\sum_{i\in[n]}X_i,
    \label{eq: def long-range Ising Hamiltonian}
\end{equation}
where the couplings decay with the distance between the sites either exponentially, $J_{ij} = e^{-r_2|i - j|}$ and $K_{ijk} = e^{-r_3|k - i|}$, or polynomially, $J_{ij} = |i - j|^{-s_2}$ and $K_{ijk} = |k - i|^{-s_3}$, and $g$ is the strength of the transverse field. At $g = 0$, all terms commute, which is the worst case for the deterministic truncation (Sec.~\ref{sec: worst case deterministic truncation supplemental} of the Supplemental Material). After the numerical test with $g=0$, we introduce the transverse field $g$ and evaluate how the costs of RBE and deterministic methods change.

The constant term $\frac{1}{2}\left(\sum_{i<j}J_{ij} + \sum_{i<j<k}K_{ijk}\right)$ is also block-encoded as a term proportional to the identity operator, for two reasons. First, without the constant term, the ground state at $g = 0$ is a common eigenstate of all the terms, so that the RBE cost is always $M_\sigma = 1$, trivially outperforming deterministic methods. Second, the constant term sets the ground-state energy to $E_0 = 0$ at $g = 0$, which maximizes $\lambda^2 - E_0^2$ in Eq.~\eqref{eq: sample number for RBE phase estimation}; that is, it corresponds to the condition under which the RBE cost is the largest. If RBE outperforms the deterministic truncation even under this least favorable condition, this provides strong evidence for the advantage of RBE. Throughout this subsection, we fix the single-trial failure probability at $\delta_\mathrm{spec} = 1/8$ and compare $\mathbb{E}[M_\sigma]$ and $M$ at the smallest $\epsilon_\mathrm{spec}$ compatible with $\delta_\mathrm{spec}$. The details of the model and of the numerical procedure are given in Sec.~\ref{sec: spectral estimation numerics supplemental} of the Supplemental Material.

Figure~\ref{fig: spec est main fig} shows that, with some error $\epsilon_\mathrm{spec}$, RBE reduces the number of terms by an order of magnitude compared to deterministic methods. Panel (a) is the direct comparison of the three methods. For example, at the error of $\epsilon_\mathrm{spec} = 0.01$, the cost of RBE ($\mathbb{E}[M_\sigma]$) is 3280, which is 31\% of exact block-encoding ($L=10661$) and 41\% of deterministic truncation ($M = 8090$). Moreover, the panel shows that the advantage of RBE grows further as we allow larger errors. The same advantage of RBE is seen for other parameters, and is summarized in Sec.~\ref{sec: spec Hamiltonian with commuting terms supplemental} of the Supplemental Material. Moreover, panel (d) shows that the advantage of RBE over both the exact block-encoding and the deterministic truncation grows with the number of terms $L$, which we vary through the number of sites $n$. Combined with the discussion on the observable estimation (Table~\ref{tab: rbe_efficiency}), these results indicate that the advantage of RBE over the exact block-encoding grows with the system size as long as the other factors that affect the cost in Table~\ref{tab: cost comparison applications}, such as $\lambda$ and $1/r$, grow sufficiently slowly compared with $L$; in the present model, $\lambda = \mathcal{O}(L^{1/3}\log L)$.

Panels (b) and (c) of Fig.~\ref{fig: spec est main fig} show that the advantage of RBE over the deterministic truncation grows as the tail of the coefficients becomes heavier. For both exponentially and polynomially decaying coefficients, deterministic truncation costs less when the tail is light. However, as $r_3$ and $s_3$ become smaller, RBE outperforms the deterministic truncation.

\begin{figure}
    \hspace*{-1cm}\raisebox{-\height}{\includegraphics[width = 4.8cm]{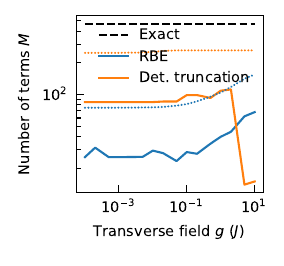}}
    \hspace*{-4.8cm}\rlap{\raisebox{-\height}{{\fontencoding{T1}\fontfamily{DejaVuSans-TLF}\selectfont (a)}}}\hspace*{4.5cm}
    \raisebox{-\height}{\includegraphics[width=4cm]{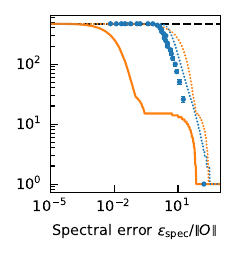}}\hspace*{-4cm}\rlap{\raisebox{-\height}{\fontencoding{T1}\fontfamily{DejaVuSans-TLF}\selectfont (b)}}\hspace*{3.6cm}%
    \caption{\label{fig: spec est transverse field} \textbf{Effect of the transverse field $g$ on the spectral estimation costs for the long-range Ising model, Eq.~\eqref{eq: def long-range Ising Hamiltonian} ($n = 14$, $s_2 = s_3 = 1.5$).} The notation follows that of Fig.~\ref{fig: obs est main fig}, except that in panel (b) the RBE results are plotted as dots with error bars, which are too small to be seen. \textbf{(a)} The transverse field $g$ versus the cost $M$ at $\epsilon_\mathrm{spec} = 10$. \textbf{(b)} The spectral error $\epsilon_\mathrm{spec}$ versus $M$ at $g = 5$.}
\end{figure}

Finally, we introduce the transverse field $g$ to investigate how the comparison changes when the terms no longer commute. Figure~\ref{fig: spec est transverse field}(a) shows the costs at fixed $\epsilon_\mathrm{spec} = 10$ as a function of $g$. At $g = 5$, the cost of the deterministic truncation suddenly plunges and a substantial deviation from the analytical upper bound occurs. Panel (b) shows that the deterministic truncation outperforms RBE at $g = 5$. Deterministic truncation retains the transverse terms ($X_i$, $i\in[n=14]$), whose eigenstates have a large overlap with those of the original Hamiltonian. The same tendency is observed for the random $k$-local Hamiltonian used in Sec.~\ref{sec: numerics observable}, whose Pauli strings do not commute in general: as shown in Sec.~\ref{sec: spec Hamiltonian with non-commuting supplemental} of the Supplemental Material, the deterministic truncation is consistently better than RBE and there exists a large gap between the theoretical worst-case upper bounds and the numerical results. These results suggest that, for spectral estimation, the advantage of RBE is most pronounced for Hamiltonians with mutually commuting terms, but the advantage over the deterministic truncation diminishes when the terms no longer commute.

\section{Discussion\label{sec: discussion}}
Our work has studied the randomized version of block-encoding to reduce its cost when the number of terms is large, and explored its applications. In the standard block-encoding of the operator $H = \sum_{l\in[L]}h_lV_l$, the cost of block-encoding is at least linear in the number of terms $L$. RBE enables us to block-encode an operator approximating $H$ at a lower cost by randomly sampling the terms independently $N$ times based on the probability distribution, $\{p_l = h_l/\lambda\}_{l\in[L]}$ with $\lambda = \sum_lh_l$. We have derived the error of RBE in terms of the sample number $N$ in Theorems~\ref{thm: averaged error bound} and \ref{thm: RBE single-shot error}. Moreover, we have analytically and numerically shown its advantage over deterministic methods, namely, exact block-encoding and deterministic truncation of terms, in two applications: observable estimation and spectral estimation. Numerical studies have revealed that RBE is especially advantageous when the coefficient distribution is close to uniform. Moreover, for spectral estimation, the advantage of RBE is pronounced when the terms in the Hamiltonian are all commuting, and that advantage fades away as we introduce non-commuting terms.

Several directions for future research remain open. First, systematically exploring further applications of RBE is an important next step toward establishing its broader utility as a quantum-algorithmic primitive. QSVT and QSP are natural first candidates. However, independent resampling of $\sigma$ at each block-encoding query may severely degrade the output, since QSVT and QSP rely on coherent queries of the block-encoding $U$. Write $U|0\>^A|\psi\>^S = |0\>^AH/\lambda|\psi\>^S + |{\perp_\psi}\>^{AS}$, where $|{\perp_\psi}\>^{AS}$ lies outside the block-encoding subspace. QSVT and QSP circuits are exact only if the same $|{\perp_\psi}\>^{AS}$ appears in every application of $U$ and $U^\dagger$, so that it is projected out at the end. If $U$ is resampled independently at each use, $|{\perp_\psi}\>^{AS}$ changes between applications of the block-encoding unitary, and each resampling leaks a finite amplitude out of the two-dimensional invariant subspace. These leakages accumulate over the polynomial degree. Nevertheless, this does not exclude the possibility of applying RBE. For example, as we have done in the spectral estimation, we can fix $\sigma$ throughout the circuit, and in that case the leakage through the orthogonal vectors does not happen. In any case, further applications of RBE remain an open problem.

Secondly, we can combine other randomization protocols with block-encoding. The probability distribution $\{p_l = h_l/\lambda\}_{l\in[L]}$ of RBE is inspired by that of qDRIFT \cite{campbellRandomCompilerFast2019a}, but this probability distribution and the protocol of RBE are not the only way to define a randomized version of block-encoding. We list some ideas that we have not yet examined. First, one can keep the multinomial sampling but change the sample space from $\{V_l\}$ to $\{h_lV_l\}$. Since the magnitude of the coefficient $h_l$ is also reflected in the multiplicity $n_\sigma(l)$, we take the square root in the end. In the limit of an infinite sample number, this also becomes unbiased. More specifically, the sampled operator becomes
\begin{equation}
    H_\sigma = \frac{\lambda}{\sum_l\sqrt{h_ln_\sigma(l)}}\sum_{l\in[L]}\sqrt{h_ln_\sigma(l)}V_l\xrightarrow[N \to \infty]{}H.
\end{equation}
Second, one can sample combinations of terms instead of performing multinomial sampling. In this combinatorial sampling, a subset of $M$ distinct terms is drawn from the $_LC_M$ possible subsets, and the sampled operator is $H_\sigma = (\lambda/\sum_{i\in[M]}h_{\sigma_i}) \sum_{i\in[M]} h_{\sigma_i}V_{\sigma_i}$. In this case, $M$ is a fixed number and not a random variable. In the combinatorial sampling, the distribution over subsets is not unique either. For example, one may take $p_\sigma\propto\prod_{i\in[M]}h_{\sigma_i}$ and $p_\sigma\propto\sum_{i\in[M]}h_{\sigma_i}$. Which scheme is preferable may depend on the performance of each randomization scheme, and we leave a systematic comparison for future work.

Lastly, our numerical studies have identified the conditions under which RBE offers an advantage in the two applications considered here, but whether similar conditions characterize the advantage of other randomized quantum algorithms remains an open question. Specifically, the cost comparison summarized in Table~\ref{tab: cost comparison applications} reveals that RBE is more advantageous when the distribution of coefficients is more uniform, which is also numerically verified. Moreover, the worst-case analysis and the numerical study represented by Fig.~\ref{fig: spec est transverse field} have revealed that for the spectral estimation task, RBE is advantageous over the deterministic truncation when the terms in the operator commute with each other, but is outperformed by the deterministic truncation as the LCU decomposition becomes non-commuting. Whether such conditions for the RBE advantage hold in other settings, for example in Hamiltonian simulation, where randomized product formulas such as qDRIFT~\cite{campbellRandomCompilerFast2019a} could likewise be compared against simulating a deterministically truncated Hamiltonian, is left for future work. Such comparisons would help establish, for a given task and coefficient distribution, which of the two methods should be used to reduce the cost of the exact block-encoding.

\begin{acknowledgments}
   We thank Jinzhao Sun and Poramas Komonvasee for helpful discussions and comments. S.A. acknowledges financial support from the Toyota Riken Overseas Fellowship.
   Y.K. and K.T. are supported by the Program for Leading Graduate Schools (MERIT-WINGS) and JST BOOST Grant Number JPMJBS2418.
   N.Y. is supported by JST Grant Number JPMJPF2221, JST CREST Grant Number JPMJCR23I4, IBM Quantum, Google AI Quantum, JST ASPIRE Grant Number JPMJAP2316, JST ERATO Grant Number JPMJER2302, and JST Moonshot R\&D Grant Number JPMJMS256J.
   Research was funded in part by Google.org.
\end{acknowledgments}

\textit{Note added.}---After the completion of this work, we became aware of a related work by Bierman, Poudel, and Liu~\cite{bierman_double-randomized_2026}, which block-encodes an operator constructed from its dominant LCU terms together with randomly sampled terms from the remaining tail, and uses the resulting randomized block-encoding within QSVT. This extends the fixed-sample strategy that we employ for phase estimation in Sec.~\ref{sec: RBE application spectral estimation} to general QSVT circuits. We additionally analyze RBE as a stand-alone channel, apply it to observable estimation and spectral estimation, and compare it with deterministic truncation to identify when randomization is advantageous.

\bibliography{0214_RBE_main, references}

%%%%%%%%%%%%%%%%%%%%%%%%% Supplemental Material %%%%%%%%%%%%%%%%%%%%%%%%%
\clearpage
\onecolumngrid
\begin{center}
\textbf{\large Supplemental Material for ``Theory of Randomized Block Encoding''}
\end{center}
\setcounter{section}{0}
\setcounter{equation}{0}
\setcounter{figure}{0}
\setcounter{table}{0}
\renewcommand{\thesection}{S\arabic{section}}
\renewcommand{\theequation}{S\arabic{equation}}
\renewcommand{\thefigure}{S\arabic{figure}}
\renewcommand{\thetable}{S\arabic{table}}
\renewcommand{\thelemma}{S\arabic{lemma}}
\setcounter{prop}{0}
\renewcommand{\theprop}{S\arabic{prop}}
\setcounter{remark}{0}
\renewcommand{\theremark}{S\arabic{remark}}
% keep hyperref link targets unique after the counters are reset
\renewcommand{\theHsection}{S\arabic{section}}
\renewcommand{\theHequation}{S\arabic{equation}}
\renewcommand{\theHfigure}{S\arabic{figure}}
\renewcommand{\theHtable}{S\arabic{table}}
\renewcommand{\theHremark}{S\arabic{remark}}
\renewcommand{\theHprop}{S\arabic{prop}}

This Supplemental Material provides the proofs and details omitted from the main text, and each of its sections corresponds to a part of the main text. Section~\ref{sec: RBE theory supplemental} proves the error bounds of RBE presented in Sec.~\ref{sec: error analysis} in the main text, i.e., Theorems~\ref{thm: averaged error bound} and \ref{thm: RBE single-shot error}, together with the lemmas they use. Section~\ref{sec: analysis of the cost of RBE supplemental} supports the cost analysis in Sec.~\ref{sec: Analysis of the cost of RBE}: it proves the mean and variance of the RBE cost and derives their scalings for exponentially and polynomially decaying coefficients summarized in Table~\ref{tab: decay model comparison}. Section~\ref{sec: RBE applications supplemental} gives the details of the two applications in Sec.~\ref{sec: RBE applications}, including the derivation of the costs of RBE and the deterministic truncation summarized in Table~\ref{tab: cost comparison applications}. Section~\ref{sec: numerical simulation supplemental} describes the numerical methods used in Sec.~\ref{sec: RBE numerical simulation} and presents additional results.

\section{RBE theory\label{sec: RBE theory supplemental}}
In this section, we prove the error bounds of RBE presented in Sec.~\ref{sec: error analysis} of the main text: the channel error bound, Theorem~\ref{thm: averaged error bound}, and the single-shot error bound, Theorem~\ref{thm: RBE single-shot error}. Both proofs rely on the lemmas proved in Sec.~\ref{sec: proof of lemmas}.

\begin{proof}[Proof of Theorem~\ref{thm: averaged error bound}]
 % The evaluation of the average error, Eq.~\eqref{eq: averaged error definition}, involves a diamond norm, which require the maximization over all the linear operators. However, in the case when 
 Since $\left( \mathcal{U}_H-\Phi \right)_{|0\>^A\rightarrow|0\>^A}$ is a Hermiticity-preserving linear map, the evaluation of the diamond norm is simplified by using a normalized pure state $|\psi\>^{SR}\in\mathcal{H}^{SR}$ 
 % using the following formula 
 \cite{watrousTheoryQuantumInformation2018a}
      \begin{equation}
         \left\lVert \left( \mathcal{U}_H-\Phi \right)_{|0\>^A\rightarrow|0\>^A} \right\rVert_\diamond = \max_{|\psi\>^{SR}}\norm{ \left[\left( \mathcal{U}_H-\Phi \right)_{|0\>^A\rightarrow|0\>^A}\otimes1^R\right]\left( |\psi\>^{SR}\<\psi| \right)}_1.
      \end{equation}
This is further transformed as:
    \begin{align}
        &\left\lVert \left( \mathcal{U}_H-\Phi \right)_{|0\>^A\rightarrow|0\>^A} \right\rVert_\diamond\\
        =& \frac{1}{\lambda^2}\max_{|\psi\>^{SR}}\left\lVert H|\psi\>\<\psi|H^\dag - \sum_\sigma p_\sigma H_\sigma|\psi\>\<\psi|H_\sigma^\dag \right\rVert_1 \label{eq: averaged error diamond norm same}\\
        =& \frac{1}{\lambda^2}\max_{|\psi\>^{SR}}\left\lVert H|\psi\>\<\psi|H^\dag - \left[ \left( 1-\frac{1}{N} \right)H|\psi\>\<\psi|H^\dag + \frac{\lambda}{N}\sum_{l\in[L]}h_lV_l|\psi\>\<\psi|V_l^\dag \right] \right\rVert_1
        \label{eq: proof of theorem 1 supplementary}
    \end{align}
 In the transformation from the second line to the third line, the following equation is used:
    \begin{equation}
        \sum_\sigma p_\sigma f\left( H_\sigma, H_\sigma \right) = \left( 1-\frac{1}{N} \right)f\left( H, H \right) + \frac{\lambda}{N}\sum_{l\in[L]}h_l f\left( V_l, V_l \right),
    \end{equation}
 where $f$ is an arbitrary bilinear function. This equation is proved as Lemma~\ref{lem: double H_sigma} in Sec.~\ref{sec: proof of lemmas}. Using the triangle inequality, Eq.~\eqref{eq: proof of theorem 1 supplementary} is further rewritten as follows:
    \begin{align}
        \left\lVert \left( \mathcal{U}_H-\Phi \right)_{|0\>^A\rightarrow|0\>^A} \right\rVert_\diamond &= \frac{1}{N\lambda^2}\max_{|\psi\>^{SR}}\left\lVert \sum_{l, l'\in[L]}h_lh_{l'}V_l|\psi\>\<\psi|\left( V_{l'}^\dag - V_l^\dag \right) \right\rVert_1\\
        & \leq \frac{1}{N\lambda^2}\max_{|\psi\>^{SR}}\sum_{l, l'\in[L]}h_lh_{l'}\left\lVert \left( V_{l'} - V_l \right)|\psi\> \right\rVert\\
        & = \frac{1}{N}\max_{|\psi\>^{SR}}\sum_{l, l'\in[L]}p_lp_{l'}\sqrt{2-\<\psi|V_l^\dag V_{l'}|\psi\>-\<\psi|V_{l'}^\dag V_l|\psi\>}.
    \end{align}
 Because the summation of $p_lp_{l'}$ over all indices $l$ and $l'$ is unity, $\{p_lp_{l'}\}_{l, l'\in[L]}$ can be interpreted as a probability distribution. The square root is a concave function on the domain $\mathbb{R}_{\geq0}$ and
    \begin{equation}
        \left\{2-\<\psi|V_l^\dag V_{l'}\,\middle|\,\psi\>-\<\psi|V_{l'}^\dag V_l|\psi\>\ \Big|\ |\psi\>^{SR}\in\mathcal{H}^{SR}\ \text{with} \left\lVert |\psi\>^{SR} \right\rVert = 1,\ l, l'\in [L]\right\}\subseteq \mathbb{R}_{\geq0}.
    \end{equation}
 Thus, Jensen's inequality is applicable, and we obtain the proof:
   \begin{align}
      \left\lVert \left( \mathcal{U}_H-\Phi \right)_{|0\>^A\rightarrow|0\>^A} \right\rVert_\diamond &\leq \frac{1}{N}\max_{|\psi\>^{SR}}\sqrt{\sum_{l, l'\in[L]}p_lp_{l'}\left( 2-\<\psi|V_l^\dag V_{l'}|\psi\>-\<\psi|V_{l'}^\dag V_l|\psi\> \right)}\\
      & = \frac{1}{N}\max_{|\psi\>^{SR}}\sqrt{2 - \frac{2}{\lambda^2}\<\psi|H^\dag H|\psi\>} \\
      & \leq \frac{\sqrt{2}}{N}.
    \end{align}
 The last inequality is derived from 
    \begin{equation}
        ^\forall|\psi\>^{SR}\quad 0\leq\<\psi|H^\dag H|\psi\>\leq\lambda^2,
        \label{eq: abs_H evaluation}
    \end{equation}
 which holds true since the eigenvalues of $H^\dag H$ are the squares of the singular values of $H$, and
    \begin{equation}
 \max_{|\psi\>^{SR}} \<\psi|H^\dag H|\psi\> = \left\lVert H \right\rVert_\infty^2  \leq\lambda^2.
    \end{equation}
\end{proof}

\begin{proof}[Proof of Theorem~\ref{thm: RBE single-shot error}]
    \begin{equation}
        \left( \mathcal{U}_H - \mathcal{U}_\sigma \right)_{|0\>^A\rightarrow|0\>^A}  \left( \rho^S \right) = \frac{1}{\lambda^2}\left( H \rho^S H^\dagger - H_\sigma \rho^S H_\sigma^\dagger \right)
    \end{equation}
 is a linear function of $\rho^S$. Thus, the convexity of the norm limits the domain of the maximization to the unit sphere of the system Hilbert space $\mathcal{H}^S$ as follows:
    \begin{equation}
        \max_{\rho^S\in \mathcal{D}(\mathcal{H}^S)} \sum_\sigma p_\sigma \left\lVert \left( \mathcal{U}_H - \mathcal{U}_\sigma \right)_{|0\>^A\rightarrow|0\>^A}  \left( \rho^S \right)\right\rVert_1 = \frac{1}{\lambda^2}\max_{|\psi\>^S}\sum_\sigma p_\sigma\left\lVert H|\psi\>\<\psi|H^\dag - H_\sigma|\psi\>\<\psi|H_\sigma^\dag \right\rVert_1.
        \label{eq: single-shot error definition}
    \end{equation}
 Because the operator inside the one-norm has rank at most 2, the one-norm can be explicitly calculated from its singular values. Specifically, for a given Hilbert space $\mathcal{H}^S$ and arbitrary states $|u\>, |v\>\in\mathcal{H}^S$ that are not necessarily unit vectors we have:
    \begin{equation}
       \left\lVert |u\>\<u| - |v\>\<v| \right\rVert_1 = \sqrt{\left( \left\lVert |u\> \right\rVert^2 + \left\lVert |v\> \right\rVert^2 \right)^2 - 4\left| \<u|v\> \right|^2}.
       \label{eq: one-norm uu-vv}
    \end{equation}
 This formula is proved in Lemma~\ref{lem: one-norm uu-vv} in Sec.~\ref{sec: proof of lemmas}. This formula leads to
    \begin{equation}
       \left\lVert H|\psi\>\<\psi|H^\dag - H_\sigma|\psi\>\<\psi|H_\sigma^\dag \right\rVert_1 = \sqrt{\left( \<\psi|H^\dag H|\psi\> + \<\psi|H_\sigma^\dag H_\sigma|\psi\> \right)^2 - 4\<\psi|H^\dag H_\sigma|\psi\>\<\psi|H_\sigma^\dag H|\psi\>}.
    \end{equation}
 The square root is a concave function, so applying Jensen's inequality transforms Eq.~\eqref{eq: single-shot error definition} as follows:
    \begin{align}
        &\max_{\rho^S\in \mathcal{D}(\mathcal{H}^S)} \sum_\sigma p_\sigma \left\lVert \left( \mathcal{U}_H - \mathcal{U}_\sigma \right)_{|0\>^A\rightarrow|0\>^A}  \left( \rho^S \right)\right\rVert_1 \\
        \leq &\frac{1}{\lambda^2}\max_{|\psi\>^S}\sqrt{\sum_\sigma p_\sigma\left[ \left( \<\psi|H^\dag H|\psi\> + \<\psi|H_\sigma^\dag H_\sigma|\psi\> \right)^2 - 4\<\psi|H^\dag H_\sigma|\psi\>\<\psi|H_\sigma^\dag H|\psi\> \right]}\\
        = &\frac{1}{\lambda^2}\max_{|\psi\>^S}\sqrt{\<H^\dag H\>^2 + 2\<H^\dag H\>\sum_\sigma p_\sigma \<H_\sigma^\dag H_\sigma\> + \sum_\sigma p_\sigma\<H_\sigma^\dag H_\sigma\>^2 - 4\sum_\sigma p_\sigma\<H^\dag H_\sigma\>\<H_\sigma^\dag H\>}.
        \label{eq: single-shot error Jensen}
    \end{align}
 For simplicity, a shortened form of the expectation over the state $|\psi\>$ is taken in line \eqref{eq: single-shot error Jensen} and where necessary: $\<\cdot\> := \<\psi|\cdot|\psi\>$. The map
    \begin{equation}
        \begin{array}{cccc}
            \<\cdot^\dag\cdot\>: & \mathcal{L}\left( \mathcal{H}^S \right) \times \mathcal{L}\left( \mathcal{H}^S \right) & \rightarrow & \mathbb{C} \\
            & \rotatebox[origin=c]{90}{$\in$} & & \rotatebox[origin=c]{90}{$\in$} \\
            & (X, Y) & \mapsto & \<\psi|X^\dag Y|\psi\>
        \end{array}
    \end{equation}
 is bilinear. Thus, Lemmas~\ref{lem: double H_sigma} and \ref{lem: quadruple H_sigma} in Sec.~\ref{sec: proof of lemmas} can be applied to Eq.~\eqref{eq: single-shot error Jensen} and it is transformed into the following form:
    \begin{equation}
        \frac{1}{\lambda^2}\max_{|\psi\>^S} \sqrt{\frac{1}{N}\left[ 4\lambda^2\<H^\dag H\> - 4\< H^\dag H\>^2 + \lambda\sum_{l\in[L]} h_l\left( \<V_l^\dag H\> - \<H^\dag V_l\> \right)^2 \right] + \mathcal{O}\left( \frac{1}{N^2} \right)}
    \end{equation}
 The third term in the square bracket is non-positive, as shown below.
   \begin{align}
      \lambda\sum h_l\left( \<V_l^\dag H\> - \<H^\dag V_l\> \right)^2 = -4\lambda\sum h_l \left( \text{Im}\<V_l^\dag H\> \right)^2 \leq 0
   \end{align}
 Therefore, we obtain the following inequality
    \begin{align}
        &\max_{\rho^S\in \mathcal{D}(\mathcal{H}^S)} \sum_\sigma p_\sigma \left\lVert \left( \mathcal{U}_H - \mathcal{U}_\sigma \right)_{|0\>^A\rightarrow|0\>^A}  \left( \rho^S \right)\right\rVert_1 \\
        \leq & \frac{1}{\lambda^2}\max_{|\psi\>^S} \sqrt{\frac{4}{N}\<\psi|H^\dag H|\psi\>\left( \lambda^2 - \<\psi|H^\dag H|\psi\> \right) + \mathcal{O}\left( \frac{1}{N^2} \right)}
    \end{align}
 Equation~\eqref{eq: abs_H evaluation} states that the quantity $\<\psi|H^\dag H|\psi\>$ lies within the range $[0, \lambda^2]$. Using this bound, we obtain the following inequality which immediately concludes the proof:
    \begin{equation}
       ^\forall |\psi\>^S\quad 0\leq \<\psi|H^\dag H|\psi\>\left( \lambda^2 - \<\psi|H^\dag H|\psi\> \right) \leq \frac{\lambda^4}{4}
    \end{equation}
\end{proof}

\subsection{Proof of lemmas\label{sec: proof of lemmas}}
As defined in Sec.~\ref{sec: standard block-encoding definition}, let the original operator $H$ in the LCU form, the probability of sampling $\sigma$, and the sampled operator be:
\begin{equation}
   H = \sum_{l\in[L]}h_lV_l = \lambda\sum_{l\in[L]}p_lV_l,\quad p_\sigma = p_{\sigma_0}\times\cdots\times p_{\sigma_{N-1}},\quad H_\sigma = \frac{\lambda}{N}\sum_{i\in[N]}V_{\sigma_i}.
\end{equation}
Here, the sampling of $\sigma$ is multinomial and the probability of choosing $\sigma$ is denoted as $p_\sigma$. For this probability distribution, the following lemmas hold.
\begin{lemma}
   \label{lem: double H_sigma}
   Given an arbitrary linear space $V$ and a bilinear function $f: \mathcal{L}\left( \mathcal{H}^S \right)\times\mathcal{L}\left( \mathcal{H}^S \right)\rightarrow V$, the following equation holds:
   \begin{equation}
      \sum_\sigma p_\sigma f\left( H_\sigma, H_\sigma \right) = \left( 1-\frac{1}{N} \right)f\left( H, H \right) + \frac{\lambda}{N}\sum_{l\in[L]}h_l f\left( V_l, V_l \right).
      \label{eq: lemma double H_sigma}
   \end{equation}
\end{lemma}
\begin{proof}
   By definition, we have:
   \begin{equation}
      \sum_\sigma p_\sigma f\left( H_\sigma, H_\sigma \right) = \frac{\lambda^2}{N^2}\sum_\sigma p_{\sigma_0}\cdots p_{\sigma_{N-1}} \sum_{i, j\in[N]}f\left(V_{\sigma_i}, V_{\sigma_j} \right).
      \label{eq: double H_sigma proof 1}
   \end{equation}
   In the above summation, the indices of $V_{\sigma_i}$ depend on $\sigma$ and the sum is taken over $\sigma$. We instead calculate the coefficients for specific $f\left( V_k, V_l \right)$, where $k$ and $l$ are in $[L]$. In other words, the map $c: [L]\times[L]\rightarrow\mathbb{R}$ that satisfies
   \begin{equation}
      \sum_{k, l\in[L]}c(k, l)f(V_k, V_l) = \sum_\sigma p_{\sigma_0}\cdots p_{\sigma_{N-1}} \sum_{i, j\in[N]}f\left(V_{\sigma_i}, V_{\sigma_j} \right)
      \label{eq: c map}
   \end{equation}
   is calculated.

   For a given $\sigma_0,\cdots ,\sigma_{N-1}$ and the weights $p_0,\cdots ,p_{L-1}$, the indices $i$ and $j$ inside the inner double sum of the right-hand side of Eq.~\eqref{eq: c map} contribute to $c(k, l)$ only when
   \begin{equation}
      \sigma_i = k \text{ and } \sigma_j = l.
   \end{equation}
   Hence the coefficient function $c$ is expressed as,
   \begin{equation}
      c(k, l) = \sum_{i, j\in[N]} \sum_\sigma p_{\sigma_0}\cdots p_{\sigma_{N-1}} \delta_{\sigma_i, k}\delta_{\sigma_j, l}
   \end{equation}
   and its value is evaluated in the following two cases.
   \begin{itemize}
      \item When $k\ne l$, the two conditions $\sigma_i = k$ and $\sigma_j = l$ fix two different points in $\{\sigma_i\}_{i \in[N]}$. There are $N(N-1)$ different pairs $(i, j)\in[N]\times[N]$ to be fixed, but all the other $N-2$ indices are free. Thus,
      \begin{equation}
         c(k, l) = N(N-1)p_kp_l\left( \sum_{l'\in[L]}p_{l'} \right)^{N-2} = N(N-1)p_kp_l.
      \end{equation}
      \item When $k = l$, there are two subcases inside the double sum:
      \begin{itemize}
         \item $i = j$
         
         There are $N$ choices of the fixed index, each with factor $p_k$. The other $N-1$ indices can take any values. Thus, the contribution is $Np_k$.

         \item $i\ne j$

         $N(N-1)$ pairs of fixed indices contribute $p_k^2$. The other $N-2$ indices contribute $\sum_{l'}p_{l'} = 1$. Thus, $N(N-1)p_k^2$ in total.
        \end{itemize}
    \end{itemize}
   Finally, the transformed expression is
   \begin{equation}
      c(k, l) = N(N-1)p_kp_l + \delta_{k, l}Np_k.
   \end{equation}
   Thus, it follows from Eq.~\eqref{eq: double H_sigma proof 1} that
   \begin{align}
      \sum_\sigma p_\sigma f\left( H_\sigma, H_\sigma \right) &= \frac{\lambda^2}{N^2}\sum_{k, l\in[L]}\left[ N(N-1)p_kp_l + \delta_{kl}Np_k \right]f(V_k, V_l)\\
      &= \lambda^2\sum_{k, l\in[L]}\left( 1-\frac{1}{N} \right)p_kp_l f(V_k, V_l) + \sum_{k\in[L]}\frac{\lambda^2}{N}p_kf(V_k, V_k)\\
      &= \left( 1-\frac{1}{N} \right)f(H, H) + \frac{\lambda^2}{N}\sum_{k\in[L]}p_kf(V_k, V_k).
   \end{align}
\end{proof}

\begin{lemma}
    \label{lem: quadruple H_sigma}
   Given an arbitrary linear space $V$ and a multilinear function $f: \mathcal{L}\left( \mathcal{H}^S \right)\times\mathcal{L}\left( \mathcal{H}^S \right)\times\mathcal{L}\left( \mathcal{H}^S \right)\times\mathcal{L}\left( \mathcal{H}^S \right)\rightarrow V$, the following equation holds:
   \begin{align}
      &\sum_\sigma p_\sigma f\left( H_\sigma, H_\sigma, H_\sigma, H_\sigma \right) \nonumber\\
      = &f(H, H, H, H) + \frac{1}{N}\Big[ -6f(H, H, H, H) + \lambda\sum_{l\in[L]}h_l\big( f(V_l, V_l, H, H) + f(V_l, H, V_l, H)\nonumber \\
      &+ f(V_l, H, H, V_l) + f(H, V_l, V_l, H) + f(H, V_l, H, V_l) + f(H, H, V_l, V_l) \big) \Big] + \mathcal{O}\left( \frac{1}{N^2} \right).
      \label{eq: lemma quadruple H_sigma}
   \end{align}
\end{lemma}
\begin{proof}
   By definition, $\sum_\sigma p_\sigma f\left( H_\sigma, H_\sigma, H_\sigma, H_\sigma \right)$ is transformed into the following form:
   \begin{equation}
      \frac{\lambda^4}{N^4} \sum_{\sigma} p_{\sigma_0}\cdots p_{\sigma_{N-1}} \sum_{i,j,k,l \in [N]} f(V_{\sigma_i}, V_{\sigma_j}, V_{\sigma_k}, V_{\sigma_l})
   \end{equation}

   Similar to the proof of Lemma~\ref{lem: double H_sigma}, the coefficients for specific $f(V_a, V_b, V_c, V_d)$, where $a, b, c, d \in [L]$, are calculated and the result is:
   \begin{equation}
      \begin{split}
         &\frac{\lambda^4}{N^4} \sum_{a,b,c,d \in [L]}\Big[N(N-1)(N-2)(N-3) p_a p_b p_c p_d \\
         &\qquad\qquad + N (N-1)(N-2) \big( \delta_{ab} p_a p_c p_d + \delta_{ac} p_a p_b p_d + \delta_{ad} p_a p_b p_c + \delta_{bc} p_a p_b p_d + \delta_{bd} p_a p_b p_c + \delta_{cd} p_a p_b p_c \big) \nonumber\\
         &\qquad\qquad + N (N-1) \big( \delta_{ab}\delta_{bc}p_ap_d + \delta_{ab}\delta_{bd}p_ap_c + \delta_{ac}\delta_{cd}p_ap_b + \delta_{bc}\delta_{cd}p_ap_b +  \delta_{ab} \delta_{cd} p_ap_c \nonumber \\
         &\qquad\qquad + \delta_{ac} \delta_{bd} p_ap_d + \delta_{ad} \delta_{bc} p_ap_b \big) + N\delta_{ab}\delta_{bc}\delta_{cd}p_a\Big] f(V_a, V_b, V_c, V_d)
      \end{split}
   \end{equation}
   \begin{equation}
      \begin{split}
         = &\left(1 - \frac{1}{N} \right) \left( 1 - \frac{2}{N} \right) \left( 1 - \frac{3}{N} \right) \sum_{a,b,c,d} h_a h_b h_c h_d f(V_a, V_b, V_c, V_d)\nonumber\\
        %-------
        &+ \frac{\lambda}{N} \left( 1 - \frac{1}{N} \right)\left( 1 - \frac{2}{N} \right) \Big[\sum_{a,c, d} h_a h_c h_d f(V_a, V_a, V_c, V_d) + \sum_{a, b, d}h_a h_b h_df(V_a, V_b, V_a, V_d) \nonumber\\
        & \qquad + \sum_{a,b,c} h_a h_b h_c f(V_a, V_b, V_c, V_a) + \sum_{a,b,d} h_a h_b h_d f(V_a, V_b, V_b, V_d)\nonumber\\
        & \qquad + \sum_{a,b,c} h_a h_b h_c f(V_a, V_b, V_c, V_b) + \sum_{a,b,c} h_a h_b h_c f(V_a, V_b, V_c, V_c) \Big] \nonumber\\
        %-------
        &+ \frac{\lambda^2}{N^2} \left( 1 - \frac{1}{N} \right)  \Big[ \sum_{a,d} h_a h_d f(V_a, V_a, V_a, V_d) + \sum_{a, c}h_ah_c f(V_a, V_a, V_c, V_a) \nonumber\\
        & \qquad + \sum_{a,b}h_ah_bf(V_a, V_b, V_a, V_a) + \sum_{a,b}h_ah_b f(V_a, V_b, V_b, V_b)\nonumber\\
        & \qquad + \sum_{a,c}h_ah_cf(V_a, V_a, V_c, V_c) + \sum_{a, b}h_ah_bf(V_a, V_b, V_a, V_b) + \sum_{a, b}h_ah_bf(V_a, V_b, V_b, V_a) \Big]\nonumber\\
        %-------
        & + \frac{\lambda^3}{N^3} \sum_a h_a f(V_a, V_a, V_a, V_a)
      \end{split}
   \end{equation}
   \begin{equation}
      \begin{split}
         = &\left( 1 - \frac{1}{N} \right) \left( 1 - \frac{2}{N} \right) \left( 1 - \frac{3}{N} \right) f(H, H, H, H) \nonumber\\
         %-------
         & + \frac{\lambda}{N} \left( 1 - \frac{1}{N} \right)\left( 1 - \frac{2}{N} \right) \sum_a h_a \Big[ f(V_a, V_a, H, H) + f(V_a, H, V_a, H) + f(V_a, H, H, V_a) \nonumber\\
         & \qquad + f(H, V_a, V_a, H) + f(H, V_a, H, V_a) + f(H, H, V_a, V_a) \Big] \nonumber\\
         %-------
         & + \frac{\lambda^2}{N^2} \left( 1 - \frac{1}{N} \right) \Big\{ \sum_a h_a\big[ f(V_a, V_a, V_a, H) + f(V_a, V_a, H, V_a) + f(V_a, H, V_a, V_a) \nonumber\\
         & \qquad + f(H, V_a, V_a, V_a)\big] + \sum_{a, b}h_ah_b\big[f(V_a, V_a, V_b, V_b) + f(V_a, V_b, V_a, V_b) \nonumber\\
         & \qquad + f(V_a, V_b, V_b, V_a)\big] \Big\} \nonumber\\
         %-------
         & + \frac{\lambda^3}{N^3} \sum_a h_a f(V_a, V_a, V_a, V_a)
      \end{split}
   \end{equation}
    
 Taking the zeroth and first orders of $1/N$ in the above equation concludes the proof.
\end{proof}

The formula, Eq.~\eqref{eq: one-norm uu-vv}, used in the proof of Theorem~\ref{thm: RBE single-shot error} is proved in the following lemma.
\begin{lemma}
   \label{lem: one-norm uu-vv}
   Let $\mathcal{H}$ be a Hilbert space, and let $|u\>$ and $|v\>$ be vectors in $\mathcal{H}$ not necessarily normalized, i.e., $\<u|u\>$ and $\<v|v\>$ do not have to be unity. Then, the following equation holds:
   \begin{equation}
      \left\lVert |u\>\<u| - |v\>\<v| \right\rVert_1 = \sqrt{\left( \left\lVert |u\> \right\rVert^2 + \left\lVert |v\> \right\rVert^2 \right)^2 - 4\left| \<u|v\> \right|^2}.
    \end{equation}
\end{lemma}
\begin{proof}
 We first express the operator $|u\>\<u| - |v\>\<v|$ using an orthonormal basis. Let the normalized vectors $|e_1\>$ and $|\tilde{e}_2\>$ be defined as
    \begin{equation}
 |e_1\> := \frac{|u\>}{\left\lVert |u\> \right\rVert},\quad |\tilde{e}_2\> := \frac{|v\>}{\left\lVert |v\> \right\rVert}.
    \end{equation}
 If we define another unit vector $|e_2\>$ as
    \begin{equation}
 |e_2\> = \frac{\left( 1 - |e_1\>\<e_1| \right) |\tilde{e}_2\>}{\left\lVert \left( 1 - |e_1\>\<e_1| \right) |\tilde{e}_2\> \right\rVert},
    \end{equation}
    $\{|e_1\>, |e_2\>\}$ forms an orthonormal basis in the space spanned by $|u\>$ and $|v\>$. Using this basis, we can transform the operator as:
    \begin{align}
 |u\>\<u| - |v\>\<v| = &\left( \left\lVert |u\> \right\rVert^2 - \frac{1}{\left\lVert |u\> \right\rVert^2}\left| \<u|v\> \right|^2 \right)|e_1\>\<e_1| - \frac{\<u|v\>}{\left\lVert |u\> \right\rVert} \left\lVert |v\> - \frac{\<u|v\>}{\left\lVert |u\> \right\rVert^2}|u\> \right\rVert |e_1\>\<e_2|\\
        & -\frac{\<v|u\>}{\left\lVert |u\> \right\rVert} \left\lVert |v\> - \frac{\<u|v\>}{\left\lVert |u\> \right\rVert^2}|u\> \right\rVert|e_2\>\<e_1| - \left\lVert |v\>-\frac{\<u|v\>}{\left\lVert |u\> \right\rVert^2}|u\> \right\rVert^2 |e_2\>\<e_2| 
    \end{align}
 In the matrix form, the above equation can be expressed as:
    \begin{equation}
        \begin{pmatrix}
 \left\lVert |u\> \right\rVert^2 - \frac{1}{\left\lVert |u\> \right\rVert^2}\left| \<u|v\> \right|^2 & -\frac{\<u|v\>}{\left\lVert |u\> \right\rVert} \left\lVert |v\> - \frac{\<u|v\>}{\left\lVert |u\> \right\rVert^2}|u\> \right\rVert \\
 -\frac{\<v|u\>}{\left\lVert |u\> \right\rVert} \left\lVert |v\> - \frac{\<u|v\>}{\left\lVert |u\> \right\rVert^2}|u\> \right\rVert & -\left\lVert |v\>-\frac{\<u|v\>}{\left\lVert |u\> \right\rVert^2}|u\> \right\rVert^2
        \end{pmatrix}.
    \end{equation}
 The eigenvalues of this matrix are:
    \begin{equation}
        \lambda_\pm = \frac{1}{2}\left( \left\lVert |u\> \right\rVert^2 - \left\lVert |v\> \right\rVert^2 \pm \sqrt{\left( \left\lVert |u\> \right\rVert^2 + \left\lVert |v\> \right\rVert^2 \right)^2 - 4\left| \<u|v\> \right|^2} \right).
    \end{equation}
 The Cauchy--Schwarz inequality guarantees that the square root is larger than or equal to the sum of the first two terms. It follows that the singular values of this operator are $\lambda_+$ and $-\lambda_-$. Because the Schatten 1-norm is the sum of all singular values, we obtain:
    \begin{equation}
 \left\lVert |u\>\<u| - |v\>\<v| \right\rVert_1 = \lambda_+ - \lambda_- = \sqrt{\left( \left\lVert |u\> \right\rVert^2 + \left\lVert |v\> \right\rVert^2 \right)^2 - 4\left| \<u|v\> \right|^2}.
    \end{equation}
\end{proof}

\section{Analysis of the cost of RBE\label{sec: analysis of the cost of RBE supplemental}}
In this section, we provide the details of the cost analysis in Sec.~\ref{sec: Analysis of the cost of RBE} of the main text. We first give an example of the number of distinct terms, then discuss the physical origin of the exponentially and polynomially decaying coefficients, and finally prove the mean and variance of the RBE cost and their asymptotic scalings summarized in Table~\ref{tab: decay model comparison} of the main text.

\subsection{Example of the number of distinct terms and the probability distribution $\{p_\sigma\}$\label{sec: example of distinct number of terms}}
As the main text claims, the number of distinct terms $M_\sigma$ is a faithful proxy of the implementation cost of RBE. As an example, the sampling results $\sigma$, the sampling probability $p_\sigma$, the multiplicity $n_\sigma(l)$, and the number of distinct terms $M_\sigma$ are shown in Table~\ref{tab: multinomial sampling distinct terms example} for the probability distribution $p_0 = 0.6$, $p_1 = 0.3$, $p_2 = 0.1$ and the sample number $N = 2$. In this case, the expected number of distinct terms is $\mathbb{E}[M_\sigma] = 2\times(0.36 + 0.12 + 0.06) + 1\times(0.36+0.09 + 0.01) = 1.54$. Note that samplings that differ only in order, such as $(\sigma_0, \sigma_1) = (0, 1)$ and $(\sigma_0, \sigma_1) = (1, 0)$, give the same sampled operator $H_\sigma = (\lambda/2)\left(V_0 + V_1\right)$ and are thus treated as identical in the table.
        
\begin{table}[htb]
   \centering
   \caption{Example of multinomial sampling results with $p_0 = 0.6$, $p_1 = 0.3$, $p_2 = 0.1$, and $N = 2$.}
   \label{tab: multinomial sampling distinct terms example}
   \begin{tabular}{cccccc}
      \hline\hline
      $\sigma$ & $p_\sigma$ & $n_\sigma(0)$ & $n_\sigma(1)$ & $n_\sigma(2)$ & $M_\sigma$ \\
      \hline
      $\{0, 0\}$ & $0.6 \times 0.6 = 0.36$ & 2 & 0 & 0 & 1 \\
      $\{0, 1\}$ & $2 \times 0.6 \times 0.3 = 0.36$ & 1 & 1 & 0 & 2 \\
      $\{0, 2\}$ & $2 \times 0.6 \times 0.1 = 0.12$ & 1 & 0 & 1 & 2 \\
      $\{1, 1\}$ & $0.3 \times 0.3 = 0.09$ & 0 & 2 & 0 & 1 \\
      $\{1, 2\}$ & $2 \times 0.3 \times 0.1 = 0.06$ & 0 & 1 & 1 & 2 \\
      $\{2, 2\}$ & $0.1 \times 0.1 = 0.01$ & 0 & 0 & 2 & 1 \\
      \hline\hline
   \end{tabular}
\end{table}

\subsection{Coefficient distribution assumptions\label{sec: coef distribution supplemental}}
Exponential decay is the generic situation for electronic Hamiltonians of materials in a local basis. For atom-centered Gaussians, the coefficient distribution is determined by the two-electron integrals,
\begin{equation}
   \begin{split}
      &\int d\bm{r}_1d\bm{r}_2e^{-a\left| \bm{r}_1 - \bm{A} \right|^2}e^{-b\left| \bm{r}_1 - \bm{B} \right|^2} \frac{1}{\left| \bm{r}_1 - \bm{r}_2 \right|} e^{-c\left| \bm{r}_2 - \bm{C} \right|^2}e^{-d\left| \bm{r}_2 - \bm{D} \right|^2} \\
      =& \frac{2\pi^{5/2}}{(a+b)(c+d)\sqrt{a + b + c + d}}\exp\left( -\frac{\left| \bm{A} - \bm{B} \right|^2ab}{a+b} - \frac{\left| \bm{C} - \bm{D} \right|^2cd}{c + d} \right) F\left( \frac{\left| \bm{P} - \bm{Q} \right|^2(a+b)(c+d)}{a + b + c + d} \right).
   \end{split}
   \label{eq: Gaussian integral}
\end{equation}
Here, the Gaussian orbitals are centered at $\bm{A} = (A_x, A_y, A_z)$, $\bm{B} = (B_x, B_y, B_z)$, $\bm{C} = (C_x, C_y, C_z)$, and $\bm{D} = (D_x, D_y, D_z)$ with decay rates $a, b, c$, and $d$ respectively, and $F$ is defined by $F(z) = \frac{1}{\sqrt{z}}\int_0^{\sqrt{z}}e^{-u^2}du$. $\bm{P}$ and $\bm{Q}$ are defined as $\bm{P}:= \left(a\bm{A} + b\bm{B}\right)/(a+b)$ and $\bm{Q}:= \left( c\bm{C} + d\bm{D} \right)/(c + d)$ \cite{ElectronicWaveFunctions1950}. The magnitude is governed by the factor $\exp(-|\bm{A}-\bm{B}|^2ab/(a+b) - |\bm{C}-\bm{D}|^2cd/(c+d))$, which is exponential in the separation of the orbital centers, whereas the Boys-type factor $F$ decays only as an inverse distance, so that in the thermodynamic or continuum limit the exponential factor dictates the tail. The same conclusion follows more generally from the exponential localization of Wannier functions in insulators \cite{brouderExponentialLocalizationWannier2007}, which implies that matrix elements between localized orbitals fall off exponentially with orbital separation.

\begin{figure}[htb]
    \centering
    \includegraphics[scale = 1]{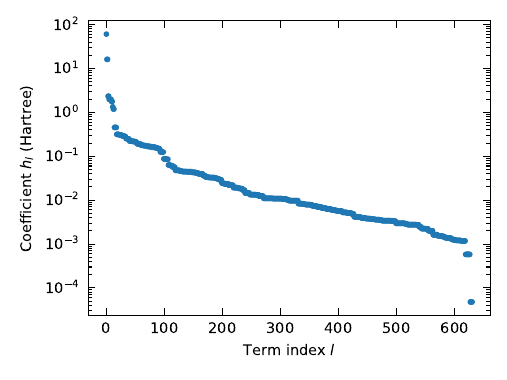}
    \caption{Distribution of the LCU coefficients for hydrogen fluoride, \ce{HF}. The STO-3G basis set is used. A restricted Hartree--Fock calculation and the Jordan--Wigner transformation are applied to obtain the LCU Hamiltonian. The coefficients are sorted in descending order.}
    \label{fig: coefficient distribution HF}
\end{figure}

Figure~\ref{fig: coefficient distribution HF} shows the coefficients of the hydrogen fluoride Hamiltonian, which is used in the numerical study of the observable estimation. The flow of the calculation of these coefficients is outlined in the caption of Fig.~\ref{fig: coefficient distribution HF}. In the tail, $\{\log(h_l)\}_{l\in[L]}$ decays linearly with the index $l$, suggesting the exponential decay $h_l \propto e^{-lr}$. Indeed, linear regression shows that the correlation coefficient between the index $\{l\}_{l\in[L]}$ and the logarithm of the coefficient, $\{\log h_l\}_{l\in[L]}$, is $-0.948$. Its absolute value is close to 1, which suggests the validity of the exponential decay assumption.

The polynomial decay assumption, defined in Eq.~\eqref{eq: polynomial decay coefficients}, is the typical coefficient law for power-law interacting systems that constitute much of current quantum-simulation hardware---trapped ions, Rydberg arrays, dipolar molecules and solid-state spin defects~\cite{defenuLongrangeInteractingQuantum2023, browaeysManybodyPhysicsIndividually2020}---whose Hamiltonians take the form $H=\sum_{i<j}J\,|\bm{r}_i-\bm{r}_j|^{-\alpha} \hat{O}_i\hat{O}_j$. Because the number of pairs within radius $R$ of a site is proportional to $R^d$ in $d$ spatial dimensions, the $l$-th largest coefficient obeys $h_l\propto l^{-\alpha/d}$, so that such a Hamiltonian realizes Eq.~\eqref{eq: polynomial decay coefficients} with $s = \alpha/d$.

\subsection{Proofs and propositions\label{sec: proofs and propositions supplemental}}
In this subsection, we prove Proposition~\ref{prop: general scaling laws of M_sigma}, which expresses the mean and variance of the RBE cost $M_\sigma$ in terms of the normalized coefficients $\{p_l\}_{l\in[L]}$ and the number of samples $N$, as given in Eqs.~\eqref{eq: expectated number of distinct terms}--\eqref{eq: upper bounds of var M_sigma} of the main text. We then evaluate these quantities for exponentially and polynomially decaying coefficients and obtain the asymptotic scalings in Propositions~\ref{prop: exp decay distinct number M expected number}, \ref{prop: exp decay distinct number M variance}, \ref{prop: poly decay distinct number M expected number}, and \ref{prop: poly decay distinct number M variance} and the results are summarized in Table~\ref{tab: decay model comparison} of the main text.

\begin{prop}[Mean and variance of the RBE implementation cost]
    \label{prop: general scaling laws of M_sigma}
    For the coefficient distribution $\{p_l\}_{l\in[L]}$ and for every $N\in\mathbb{N}$, the expected number of distinct terms and its variance are expressed as
    \begin{align}
        \label{eq: expectated number of distinct terms supplemental}
        &\mathbb{E}[M_\sigma] = \sum_{l \in[L]}\left[ 1 - \left( 1 - p_l \right)^N \right] \\
        \begin{split}
            &\mathrm{Var}[M_\sigma] = \sum_{l\in[L]}(1 - p_l)^N\left[ 1 - \left( 1 - p_l \right)^N \right] \\
            &+ \sum_{\substack{l,l'\in[L]\\ l\ne l'}}\left[ \left( 1 - p_l - p_{l'} \right)^N - (1 - p_l)^N(1 - p_{l'})^N \right]
            \label{eq: general equation for var M_sigma supplemental}
        \end{split}
    \end{align}
    Moreover, they satisfy the following relation:
    \begin{equation}
        \mathrm{Var}[M_\sigma]\leq \mathbb{E}[M_\sigma]\quad\text{and}\quad \mathrm{Var}[M_\sigma]\leq L - \mathbb{E}[M_\sigma]
        \label{eq: upper bounds of var M_sigma supplemental}
    \end{equation}
\end{prop}

\begin{proof}
    For $l\in[L]$, let $M_\sigma^{(l)}:= \mathbf{1}_{n_\sigma(l)\ne 0}$ be the indicator variable which records whether the index $l$ appears at least once among the $N$ draws. Then $M_\sigma = \sum_{l\in[L]}M_\sigma^{(l)}$.

    We first derive the expected number of distinct terms, $\mathbb{E}[M_\sigma]$, in Eq.~\eqref{eq: expectated number of distinct terms}. $\left( 1-p_l \right)^N$ is the probability that the $l$-th term is not sampled in $N$ multinomial draws ($M_\sigma^{(l)} = 0$), and $1 - \left( 1 - p_l \right)^N$ is the probability that $M_\sigma^{(l)} = 1$, which gives
    \begin{equation}
        \mathbb{E}[M_\sigma] = \sum_{l\in[L]}\mathbb{E}[M_\sigma^{(l)}] = \sum_{l \in[L]}\left[ 1 - \left( 1 - p_l \right)^N \right].
    \end{equation}
    
    Next, the formula for the variance of a sum of random variables gives
    \begin{equation}
        \mathrm{Var}\left[\sum_{l\in[L]}M_\sigma^{(l)}\right] = \sum_{l\in[L]}\mathrm{Var}\left[ M_\sigma^{(l)} \right] + \sum_{\substack{l,l'\in[L]\\ l\ne l'}}\mathrm{Cov}\left( M_\sigma^{(l)}, M_\sigma^{(l')} \right).
        \label{eq: decomposition of variance into var and cov}
    \end{equation}
    Given that $M_\sigma^{(l)}$ is a Bernoulli random variable with success probability $1-(1 - p_l)^N$, we have $\mathrm{Var}\left[ M_\sigma^{(l)} \right] = (1 - p_l)^N\left[ 1 - (1 - p_l)^N \right]$. Moreover, $M_\sigma^{(l)}M_\sigma^{(l')}$ becomes 1 if and only if $M_\sigma^{(l)} = M_\sigma^{(l')} = 1$. Thus, the inclusion-exclusion principle gives
    \begin{align}
        \mathbb{E}\left[ M_\sigma^{(l)}M_\sigma^{(l')} \right] &= 1 - \mathrm{Prob}\left[ M_\sigma^{(l)} = 0 \right] - \mathrm{Prob}\left[ M_\sigma^{(l')} = 0 \right] + \mathrm{Prob}\left[ M_\sigma^{(l)} = M_\sigma^{(l')} = 0 \right] \\
        &= 1 - \left(1 - p_l\right)^N - \left( 1 - p_{l'} \right)^N + \left( 1 - p_l - p_{l'} \right)^N
    \end{align}
    and the covariance between $M_\sigma^{(l)}$ and $M_\sigma^{(l')}$ becomes
    \begin{align}
      \mathrm{Cov}(M_\sigma^{(l)}, M_\sigma^{(l')}) &= \mathbb{E}\left[M_\sigma^{(l)}M_\sigma^{(l')}\right] - \mathbb{E}\left[ M_\sigma^{(l)} \right]\mathbb{E}\left[ M_\sigma^{(l')} \right] \\
      &= \left( 1 - p_l - p_{l'} \right)^N - (1 - p_l)^N(1 - p_{l'})^N.
    \end{align}
    Therefore, the variance of $M_\sigma$ is expressed as Eq.~\eqref{eq: general equation for var M_sigma}.

    Finally, we show that the variance of $M_\sigma$ is bounded by its mean value, Eq.~\eqref{eq: upper bounds of var M_sigma}. We first show that $\mathrm{Cov}(M_\sigma^{(l)}, M_\sigma^{(l')}) \leq 0$ for all $l \neq l'$. Intuitively, this is obvious because if the $l$-th term is sampled ($M_\sigma^{(l)} = 1$), the probability that the $l'$-th term is sampled ($M_\sigma^{(l')} = 1$) becomes smaller. Mathematically, this follows from
    \begin{equation}
      1 - p_l - p_{l'} \leq (1 - p_l)(1 -p_{l'}) = 1 - p_l - p_{l'} + p_lp_{l'}.
    \end{equation}
    Thus, given Eq.~\eqref{eq: decomposition of variance into var and cov}, we have
    \begin{align}
      \mathrm{Var}[M_\sigma] &\leq \sum_{l\in[L]}(1 - p_l)^N\left[ 1 - (1 - p_l)^N \right]\leq \sum_{l\in[L]}\left[ 1 - (1 - p_l)^N \right]= \mathbb{E}[M_\sigma] \label{eq: variance upper bound M_sigma}\\
      \mathrm{Var}[M_\sigma] &\leq\sum_{l\in[L]}(1 - p_l)^N\left[ 1 - (1 - p_l)^N \right]\leq \sum_{l\in[L]}(1 - p_l)^N = L - \mathbb{E}[M_\sigma].
    \end{align}
\end{proof}

\begin{prop}[Mean of the RBE cost, exponential decay]
    Let $L$ be a positive integer, $r>0$ the decay rate, $c=(1-e^{-r})/(1-e^{-Lr})$ the normalization constant, and $\lambda>0$ the one-norm. For the RBE of the LCU operator $H=\lambda\sum_{l\in[L]}c e^{-l r}V_l$, the expected number of distinct terms $M_\sigma$ satisfies
    \begin{equation}
        \mathbb{E}[M_\sigma] \leq 1 + \frac{1}{r}\left[ \log\left( Nc \right) + e^{-Nc}\log\left( 1 + \frac{1}{Nc} \right) + \gamma \right] + \frac{c}{r}\left( e^{-Lr-Nce^{-Lr}} - e^{-Nc} \right) + \frac{1}{Nr}\left( e^{-Nce^{-Lr}} - e^{-Nc} \right).
        \label{eq: distinct number of terms for exponential decay inequality SM}
    \end{equation}
    for a given sample number $N$. Consequently, assuming that the number of terms $L$ and the number of samples $N$ satisfy $L, N \gg1/r \geq 1$,
    \begin{equation}
       \mathbb{E}[M_\sigma] = \mathcal{O}\left( \frac{\log\left( Nr \right)}{r} \right).
       \label{eq: exponential asymptotic upper bound SM}
    \end{equation}
    \label{prop: exp decay distinct number M expected number}
\end{prop}

\begin{proof}
    The relationship between the expected number of distinct terms $\mathbb{E}[M_\sigma]$ and the number of samples $N$ is given by Eq.~\eqref{eq: expectated number of distinct terms} in the main text. To evaluate $\mathbb{E}[M_\sigma]$ for the exponentially decaying coefficient, we substitute $p_l$ in Eq.~\eqref{eq: expectated number of distinct terms} with $ce^{-rl}$ and obtain
    \begin{align}
       \mathbb{E}[M_\sigma]&=\sum_{l\in[L]}\left[ 1 - \left( 1 - ce^{-lr} \right)^N \right]\\
       &\leq 1 + \int^L_1 \left[ 1 - \left( 1 - ce^{-(x-1)r} \right)^N \right]dx \\
       % &\leq 1 + \int^L_0\left[ 1 - \left( 1 - ce^{-xr} \right)^N \right]dx \\
       &\leq 1 + \frac{1}{r}\int^{Lr}_0\left[ 1 - \left( 1 - ce^{-x} \right)^N \right]dx \\
       &= 1 + \frac{1}{r}\int^{Nc}_{Nce^{-Lr}}\frac{1 - \left( 1 - \frac{t}{N} \right)^N}{t}dt.
    \end{align}
    The first inequality follows from comparing the discrete sum with the area under a decreasing curve. Because $f(x) = 1-(1-ce^{-xr})^N$ is decreasing in $x\in[0, \infty)$, the rectangle of height $y = f(l)$ over the interval $[l,l+1]$ ($l\in[L]\setminus\{0\}$) lies below the graph of $y = f(x-1)$, and hence the sum of rectangles is bounded by the first term plus the integral. This is graphically shown in Fig.~\ref{fig: sum to int}. The last equality follows from the change of variable $t = Nce^{-x}$.
    
    \begin{figure}[htb]
    	\centering
    	\includegraphics[width=8cm]{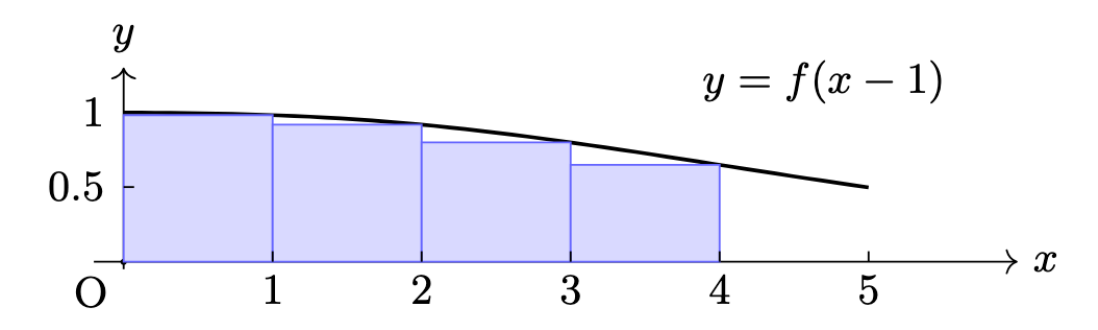}
    	\caption{Sum-integral comparison for $f(x)$. $r = 0.4$, $L = 100$, and $N = 10$ are used. Each rectangle has height $f(l)$ and spans $[l, l+1]$ for $l\in[L]$. Since $f$ is decreasing, the rectangles lie below the curve, yielding $\sum_{l\in[L]} f(l) \le f(0) + \int_1^L f(x-1)\,dx$.}
    	\label{fig: sum to int}
    \end{figure}
    
    For $t\in[-N, N]$, and thus for $t\in(0, Nc]$, the following inequality holds
    \begin{eqnarray}
        e^{-t}\left( 1 - \frac{t^2}{N} \right) \leq \left( 1 - \frac{t}{N} \right)^N.
       \label{eq: exp approx of (1-t/N)^N}
    \end{eqnarray}
    The inequality comes from $e^u\geq 1 + u$ that holds for $u\in\mathbb{R}$ and $(1 + u)^N\geq 1 + Nu$ that holds for $N\in\mathbb{N}$ and $u \geq -1$. Rearranging Eq.~\eqref{eq: exp approx of (1-t/N)^N} and dividing by $t>0$, we obtain
    \begin{equation}
        \frac{1-(1-t/N)^N}{t} \leq \frac{1-e^{-t}}{t}+\frac{te^{-t}}{N}.
    \end{equation}
    Substituting this inequality into the preceding integral bound yields    
    \begin{equation}
       \mathbb{E}[M_\sigma] \leq 1 + \frac{1}{r}\int^{Nc}_{Nce^{-Lr}}\frac{1 - e^{-t}}{t}dt + \frac{1}{r}\int^{Nc}_{Nce^{-Lr}}\frac{te^{-t}}{N}dt
    \end{equation}
    
    The last term of the above inequality integrates exactly by using $-\frac{d}{dt}\left[(t+1)e^{-t}\right] = te^{-t}$, and the second term is evaluated with the exponential integral $E_1$ and the complementary exponential integral $\text{Ein}$ defined as 
    \begin{align}
       E_1(z) &= \int^\infty_z \frac{e^{-t}}{t}dt, \label{eq: E1 function def}\\
       \text{Ein}(z) &= \int^z_0\frac{1-e^{-t}}{t}dt. \label{eq: Ein function def}
    \end{align}
    The relationship between these functions is
    \begin{equation}
       \text{Ein}(z) = E_1(z) + \log z + \gamma
    \end{equation}
     where $\gamma$ denotes Euler's constant
     % $\gamma\approx0.577\cdots$ 
    satisfying $0.577 \leq \gamma \leq 0.578$. For the $E_1$ function, the following inequality holds for $x>0$~\cite{alma990129884790107026}
    \begin{equation}
       E_1(x)\leq e^{-x}\log\left( 1+\frac{1}{x} \right).
       \label{eq: E1 function upper bound}
    \end{equation}
    With these special functions, the expected number of distinct terms is bounded as
    \begin{equation}
       \mathbb{E}[M_\sigma] \leq 1 + \frac{1}{r}\left[ \log\left( Nc \right) + e^{-Nc}\log\left( 1 + \frac{1}{Nc} \right) + \gamma \right] + \frac{c}{r}\left( e^{-Lr-Nce^{-Lr}} - e^{-Nc} \right) + \frac{1}{Nr}\left( e^{-Nce^{-Lr}} - e^{-Nc} \right).
    \end{equation}
    Moreover, when $L, N\gg 1/r$, $r\approx c$ holds and only the first term in the square bracket remains. This concludes the proof.
\end{proof}

\begin{prop}[Variance of the RBE cost, exponential decay]
    Under the assumptions of Proposition~\ref{prop: exp decay distinct number M expected number}, the variance of the number of distinct terms $M_\sigma$ satisfies 
    \begin{equation}
       \mathrm{Var}[M_\sigma] \leq \frac{\log 2}{r}+ \frac{1}{Nr} + \frac{1}{4}
       \label{eq: exponential asymptotic variance SM}
    \end{equation}
    for a given sample number $N$. Here, the number of terms $L$ and the number of samples $N$ are assumed to be $L, N \gg1/r \geq 1$. Consequently,
    \begin{equation}
         \mathrm{Var}[M_\sigma] = \mathcal{O}\left( \frac{1}{r} \right).
    \end{equation}
    \label{prop: exp decay distinct number M variance}
\end{prop}

\begin{proof}
   The proof of Proposition~\ref{prop: general scaling laws of M_sigma} shows that the variance satisfies
   \begin{equation}
      \mathrm{Var}[M_\sigma]\leq \sum_{l\in[L]}(1 - ce^{-rl})^N\left[ 1 - (1 - ce^{-rl})^N \right] =: \sum_{l\in[L]}f(l).
   \end{equation}
   The function $f(l): [0, \infty)\ni l\mapsto (1 - ce^{-rl})^N\left[ 1 - (1 - ce^{-rl})^N \right]$ is unimodal, meaning that it starts from $f(0) = (1 - c)^N\left[ 1 - (1 - c)^N \right] < 1/4$ on the grounds that $L, N\gg 1/r$, increases monotonically up to a maximum at $l^*\in[L]$ ($f(l^*) \leq 1/4$), and decreases monotonically thereafter. For a unimodal function, the sum can be bounded by the integral as
   \begin{equation}
      \sum_{l\in[L]}f(l) \leq \int_0^{L-1}f(l)\,dl + \frac{1}{4},
      \label{eq: variance proof upper bound sum to integral}
   \end{equation}
   as shown in Fig.~\ref{fig: sum to int unimodal}.
   \begin{figure}[htb]
      \centering
      \includegraphics[width=18cm]{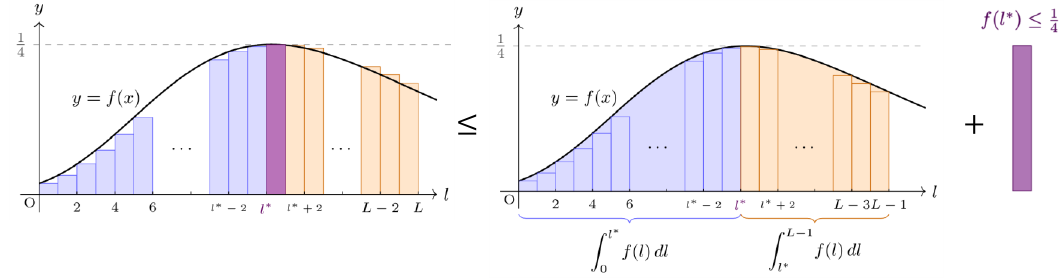}
      \caption{Sum--integral inequality used in the proof of Proposition~\ref{prop: exp decay distinct number M variance}. \textbf{Left-hand side:} the terms of $\sum_{l\in[L]}f(l)$ drawn as unit-width rectangles. Each rectangle is anchored to its left endpoint, carrying height $f(l)$ over $[l,l+1]$. \textbf{Right-hand side:} on the increasing branch, $l\in[l^*]$, each rectangle is anchored to its left endpoint (blue), whereas on the decreasing branch, $l\in\{l^*+1, \cdots, L-1\}$ it is anchored to its right endpoint, carrying height $f(l)$ over $[l-1,l]$ (orange). With this convention, every rectangle lies below the curve and the blue and orange rectangles are contained in the shaded regions $\int_{0}^{l^{\ast}}f(l)\,dl$ and $\int_{l^{\ast}}^{L-1}f(l)\,dl$. The single term $f(l^{\ast})$ (violet) is bounded separately by $\max_{l}f=1/4$. Summing the three contributions gives Eq.~\eqref{eq: variance proof upper bound sum to integral}.}
      \label{fig: sum to int unimodal}
   \end{figure}

   For the integral we change variables to $t=Nce^{-lr}$, so that $dl=-dt/(rt)$ and, since $ce^{-lr}=t/N$ identically, the integrand becomes:
   \begin{equation}
      \int_0^{L-1}f(l)dl\leq \int_0^\infty f(l)\,dl = \frac{1}{r}\int_0^{Nc}\frac{1}{t}\left( 1-\frac{t}{N} \right)^N\left[ 1 - \left( 1 - \frac{t}{N} \right)^N \right] dt
      \label{eq: variance exact substitution}
   \end{equation}
   where the integrand on the right-hand side is regular at $t=0$ because $1-\left(1 - t/N\right)^N = \mathcal{O}(t)$ there. To replace $u:= \left(1 - t/N\right)^N$ by $v:=e^{-t}$, we use the factorization
   \begin{equation}
      u(1-u)-v(1-v) = (u-v)\left( 1-u-v \right).
      \label{eq: factorization of u(1-u)-v(1-v)}
   \end{equation}
   Since $t/N\in(0,1)$, we have $u,v\in[0,1]$, which gives $|u(1-u)-v(1-v)|\leq|u-v|$. Inequality~\eqref{eq: exp approx of (1-t/N)^N} gives $|u-v|\leq t^2e^{-t}/N$, so that the cost of the replacement is bounded by
   \begin{equation}
      \frac{1}{r}\int_0^{Nc}\frac{\left| \left(1 - \frac{t}{N}\right)^N - e^{-t} \right|}{t} dt\leq \frac{1}{Nr}\int_0^{Nc}te^{-t}dt\leq \frac{1}{Nr}\int_0^{\infty}te^{-t}dt = \frac{1}{Nr}.
   \end{equation}
   Therefore, we have
   \begin{equation}
      \int_0^{L-1}f(l)dl\leq \frac{1}{r}\int_0^{Nc}\frac{e^{-t} - e^{-2t}}{t}dt + \frac{1}{Nr}.
   \end{equation}
   Using the exponential integral $E_1$ and the complementary exponential integral $\text{Ein}$ introduced in Eqs.~\eqref{eq: E1 function def} and \eqref{eq: Ein function def}, we have
   \begin{equation}
      \frac{1}{r}\int_0^{Nc}\frac{e^{-t} - e^{-2t}}{t}dt = \frac{1}{r}\left(\mathrm{Ein}(2Nc) - \mathrm{Ein}(Nc) \right) = \frac{1}{r}\left( E_1(2Nc) - E_1(Nc) + \log 2\right)\leq \frac{\log 2}{r}.
   \end{equation}
    For the last inequality, we used that $E_1$ is a decreasing function. Therefore, we have the following bound for the original summation.
   \begin{equation}
     \mathrm{Var}[M_\sigma]\leq \sum_{l\in[L]}f(l)\leq \int_0^{L-1}f(l)dl + \frac{1}{4} \leq \frac{\log 2}{r} + \frac{1}{Nr} + \frac{1}{4}.
   \end{equation}
   Combined with the condition $L, N\gg 1/r$, this concludes the proof.
\end{proof}

\begin{prop}[Mean of the RBE cost, polynomial decay]
   \label{prop: poly decay distinct number M expected number}
   Let $L$ be a positive integer, $s>1$ the fixed polynomial exponent, $b = 1/\left( \sum_{m = 1}^L m^{-s} \right)$ the normalization constant, and $\lambda>0$ the one-norm. For the RBE of the LCU operator $H=\lambda\sum_{m = 1}^L(b/m^s)V_m$, the expected number of distinct terms $M_\sigma$ satisfies, when $(bN)^{1/s} < L$,
   \begin{equation}
      \left( 1-  \frac{1}{e}\right)\left\lfloor{\left( bN \right)^{1/s}}\right\rfloor \leq \mathbb{E}[M_\sigma] \leq \frac{s}{s-1}\left( bN \right)^{1/s} + 1.
      \label{eq: number of distinct terms polynomial asymptotic upper bound SM}
   \end{equation}
   Consequently,
   \begin{equation}
      \mathbb{E}[M_\sigma] = \Theta\left( N^{1/s} \right).
      \label{eq: number of distinct terms polynomial asymptotic scaling SM}
   \end{equation}
\end{prop}

\begin{proof}
   We first show the upper bound. For all $m\in\{1, \cdots, L\}$, we have two inequalities: $1 - (1 - p_m)^N < 1$ and $1 - (1 - p_m)^N\leq Np_m$. We apply the first inequality to the first $K$ terms and the second inequality to the remaining $L-K$ terms, which gives
   \begin{equation}
      \mathbb{E}[M_\sigma] = \sum_{m=1}^{L}\left[ 1 - (1 - p_m)^N \right] \leq K + \sum_{m=K+1}^{L}\frac{Nb}{m^s} \leq K + Nb\int_K^L\frac{dx}{x^s} \leq K + \frac{Nb}{(s - 1)K^{s-1}}.
   \end{equation}
   The right-hand side is minimized at $K = (bN)^{1/s}$, and by choosing the admissible integer $K = \lceil (bN)^{1/s}\rceil$, we prove the upper bound
   \begin{equation}
      \mathbb{E}[M_\sigma] \leq \lceil (bN)^{1/s}\rceil + \frac{bN}{s - 1}\frac{1}{\lceil (bN)^{1/s}\rceil^{s-1}} \leq (bN)^{1/s} + 1 + \frac{bN}{s - 1}\frac{1}{(bN)^{(s-1)/s}} = \frac{s}{s-1}(bN)^{1/s} + 1.
   \end{equation}

   For the lower bound, we use the inequality $1 - (1 - p_m)^N \geq 1 - e^{-Np_m}$ and apply it to the first $\lfloor (bN)^{1/s} \rfloor$ terms, which gives
   \begin{equation}
      \mathbb{E}[M_\sigma] = \sum_{m=1}^{L}\left[ 1 - (1 - p_m)^N \right] \geq \sum_{m=1}^{\lfloor (bN)^{1/s} \rfloor}\left( 1 - e^{-bN/m^s} \right) \geq \sum_{m=1}^{\lfloor (bN)^{1/s} \rfloor}\left(1 - \frac{1}{e} \right) = \left( 1 - \frac{1}{e}\right)\left\lfloor{\left( bN \right)^{1/s}}\right\rfloor.
   \end{equation}

   For the asymptotic scaling, $b$ satisfies
   \begin{equation}
      1\leq \sum_{m = 1}^L\frac{1}{m^s}\leq 1 + \int_1^\infty\frac{dx}{x^s} = \frac{s}{s - 1}\quad \therefore\quad 1 - \frac{1}{s}\leq b \leq 1
      \label{eq: evaluation of b in terms of s}
   \end{equation}
   for every $L\ge 1$. Therefore, Eq.~\eqref{eq: number of distinct terms polynomial asymptotic upper bound SM} leads to
   \begin{equation}
       \left( 1 - \frac{1}{e} \right)\left\{ \left[ \left( 1 - \frac{1}{s} \right)N \right]^{1/s} - 1 \right\} \leq \mathbb{E}[M_\sigma]\leq \frac{s}{s - 1}N^{1/s} + 1.
   \end{equation}
   Since $s>1$ is fixed, this concludes the proof.
\end{proof}

\begin{prop}[Variance of the RBE cost, polynomial decay]
   Let $L$ be a positive integer, $s>1$ the fixed polynomial exponent, $b = 1/\left( \sum_{m = 1}^L m^{-s} \right)$ the normalization constant, and $\lambda>0$ the one-norm. For the RBE of the LCU operator $H=\lambda\sum_{m = 1}^L(b/m^s)V_m$, the variance of the number of distinct terms $M_\sigma$ satisfies
   \begin{equation}
      \mathrm{Var}[M_\sigma] \leq (bN)^{1/s}(2^{1/s} - 1)\Gamma\left(1 - \frac{1}{s}\right) + \frac{b^{1/s}}{sN^{1 - 1/s}} + \frac{1}{4},
      \label{eq: number of distinct terms variance polynomial inequality SM}
   \end{equation}
   where $\Gamma$ is the gamma function. Consequently, we have
   \begin{equation}
       \mathrm{Var}[M_\sigma] = \mathcal{O}\left( N^{1/s} \right).
       \label{eq: number of distinct terms variance polynomial asymptotic limit SM}
   \end{equation}
    \label{prop: poly decay distinct number M variance}
\end{prop}

\begin{proof}
    We first use the transformation in Eq.~\eqref{eq: variance upper bound M_sigma} and Fig.~\ref{fig: sum to int unimodal} to bound the variance as
    \begin{equation}
        \mathrm{Var}[M_\sigma] \leq \sum_{m=1}^{L}(1 - p_m)^N\left[ 1 - (1 - p_m)^N \right] \leq \int_1^{L}\left(1 - \frac{b}{x^s}\right)^N\left[ 1 - \left(1 - \frac{b}{x^s}\right)^N \right]dx + \frac{1}{4},
    \end{equation}
    To replace the integrand $(1 - b/x^s)^N$ by $e^{-bN/x^s}$, we use the same argument as around Eq.~\eqref{eq: factorization of u(1-u)-v(1-v)} and obtain
    \begin{equation}
        \begin{split}
            \mathrm{Var}[M_\sigma] &\leq \int_1^Le^{-bN/x^s}\left( 1 - e^{-bN/x^s} \right) dx + \int_1^L\left| \left( 1 - \frac{b}{x^s}\right)^N\left[ 1 - \left( 1 - \frac{b}{x^s}\right)^N \right]  - e^{-bN/x^s} \left( 1 - e^{-bN/x^s} \right) \right|dx + \frac{1}{4} \\
            &\leq \int_1^L\left(e^{-bN/x^s} - e^{-2bN/x^s}\right)dx + \int_1^L \left| \left(1 - \frac{b}{x^s}\right)^N - e^{-bN/x^s} \right|dx + \frac{1}{4}
        \end{split}
        \label{eq: variance polynomial decay upper bound after some transformation}
    \end{equation}
    For the first term of Eq.~\eqref{eq: variance polynomial decay upper bound after some transformation}, we change the variables to $y = bN/x^s$ and obtain
    \begin{equation}
        \begin{split}
            \int_1^L\left(e^{-bN/x^s} - e^{-2bN/x^s}\right)dx &= \frac{(bN)^{1/s}}{s}\int_{bN/L^s}^{bN} \frac{e^{-y} - e^{-2y}}{y^{1 + 1/s}}dy\leq \frac{(bN)^{1/s}}{s}\int_0^\infty \frac{e^{-y} - e^{-2y}}{y^{1 + 1/s}}dy\\
            &= \frac{(bN)^{1/s}}{s}\left( \left[ -sy^{-1/s}\left( e^{-y} - e^{-2y} \right) \right]_0^\infty + s\int^\infty_0 y^{-1/s}\left( 2e^{-2y} - e^{-y} \right)dy \right).
      \end{split}
      \label{eq: variance polynomial decay upper bound first term}
   \end{equation}
   For the last expression, the first term in the parenthesis vanishes and the second term is nothing but $\left(bN\right)^{1/s}\left( 2^{1/s} - 1 \right)\Gamma(1 - \frac{1}{s})$, where $\Gamma$ is the gamma function. For the second term of Eq.~\eqref{eq: variance polynomial decay upper bound after some transformation}, by substituting $t$ with $bN/x^s$, which satisfies $-N\leq t \leq N$, Eq.~\eqref{eq: exp approx of (1-t/N)^N} gives
   \begin{eqnarray}
       \frac{b^2N}{x^{2s}}e^{-bN/x^s}\geq e^{-bN/x^s} - \left( 1 - \frac{b}{x^s} \right)^N.
   \end{eqnarray}
   The right-hand side is equal to or greater than $0$. Thus, by changing the variable to $y = bN/x^s$, we have
   \begin{equation}
      \int_1^L \left| \left(1 - \frac{b}{x^s}\right)^N - e^{-bN/x^s} \right|dx\leq Nb^2 \int_1^L\frac{e^{-bN/x^s}}{x^{2s}}dx \leq \frac{b^{1/s}}{sN^{1 - 1/s}}\int_{bN/L^s}^\infty y^{1 - 1/s}e^{-y}dy\leq \frac{b^{1/s}}{sN^{1 - 1/s}}.
   \end{equation}
   In the last transformation, we use $\Gamma(2 - 1/s)\leq 1$ for $s>1$. Combining Eq.~\eqref{eq: variance polynomial decay upper bound after some transformation} with the evaluation of each term gives Eq.~\eqref{eq: number of distinct terms variance polynomial inequality SM}, and the asymptotic limit, Eq.~\eqref{eq: number of distinct terms variance polynomial asymptotic limit SM}, follows in the same way as the proof of Proposition~\ref{prop: poly decay distinct number M expected number}.
\end{proof}

\section{RBE applications\label{sec: RBE applications supplemental}}
This section gives the details of the two applications in Sec.~\ref{sec: RBE applications} of the main text. For observable estimation, we construct the Hadamard-test estimator and derive the sufficient sample number (Theorem~\ref{thm: cost of measurement with RBE}). For spectral estimation, we describe the randomized phase estimation and derive the corresponding sample number (Theorem~\ref{thm: query complexity for RBE phase estimation}). We then bound the cost of deterministic truncation for comparison.

\subsection{Observable estimation with RBE\label{sec: observable estimation supplemental}}
The first task, observable estimation, is important because the target value in Eq.~\eqref{eq: estimation of O for H rho H^dag} appears when, for example, we employ the Lanczos method on a quantum computer and diagonalize the Hamiltonian in a subspace to estimate its ground-state energy \cite{kirbyExactEfficientLanczos2023,lanczosIterationMethodSolution1950}. In the Lanczos method, the Krylov states are defined by powers of the Hamiltonian $|\psi_k\> := H^k|\psi_0\>$ for $k$ in $[D]$ with some reference state $|\psi_0\>$. $D$ is the dimension of $\text{span}\left\{|\psi_k\>\,\middle|\,k\in[D]\right\}$, which is called the Krylov subspace. The eigenvalue problem of the Hamiltonian is then reduced to the generalized eigenvalue problem within the Krylov subspace
\begin{equation}
   \textbf{H}\vec{v} = E\textbf{S}\vec{v}.
\end{equation}
$\bf{H}$ and $\bf{S}$ are the Hamiltonian and overlap matrices of the Krylov states, whose entries are
\begin{align}
   \textbf{H}_{ij} &= \<\psi_i|H|\psi_j\> = \<\psi_0|H^{\dag i}HH^j|\psi_0\>\\
   \textbf{S}_{ij} &= \<\psi_i|\psi_j\> = \<\psi_0|H^{\dag i}H^j|\psi_0\>
\end{align}
and can be obtained on a quantum computer. Since $H$ is in this case Hermitian, all the entries of $\textbf{H}$ and $\textbf{S}$ are reduced to the form $\<\psi_0|H^{\dag k}HH^k|\psi_0\>$ or $\<\psi_0|H^{\dag k}H^k|\psi_0\>$. In the former case, we can take $H$ in Eq.~\eqref{eq: estimation of O for H rho H^dag} as the $k$-th power of the Hamiltonian and $O$ as the Hamiltonian, and in the latter case $O$ as the identity.

In the rest of this subsection, we first construct an estimator of Eq.~\eqref{eq: estimation of O for H rho H^dag} based on the Hadamard test (Sec.~\ref{sec: hadamard test estimator}), then bound the sample number $N$ that makes its bias smaller than a prescribed $\epsilon$ (Theorem~\ref{thm: cost of measurement with RBE}), and finally convert $N$ into $\mathbb{E}[M_\sigma]$ for the two decay models (Corollaries~\ref{cor: observable exponential} and \ref{cor: observable polynomial}).

\subsubsection{Hadamard-test estimator\label{sec: hadamard test estimator}}
\begin{figure}[htb]
	\centering
	\includegraphics[width=18cm]{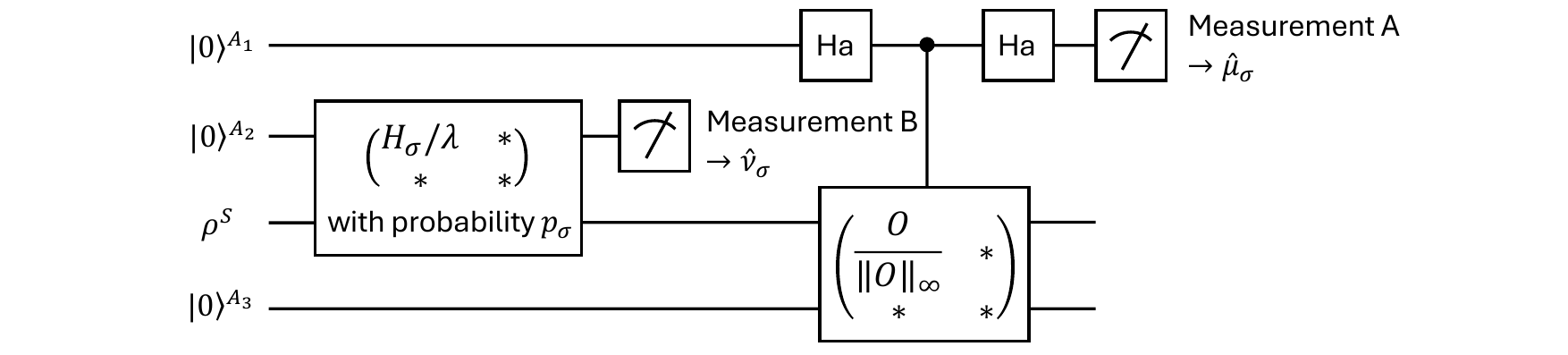}
	\caption{Quantum circuits to estimate $\Tr\left[ OH\rho H^\dag \right]$ using RBE. Ha refers to the Hadamard gate.}
	\label{fig: hadamard circuits}
\end{figure}

The quantity $\Tr\left[ OH\rho H^\dag \right]$ is estimated with the Hadamard test shown in Fig.~\ref{fig: hadamard circuits}. $\sigma$ is sampled classically for each measurement with probability $p_\sigma$ and the corresponding block-encoding of $H_\sigma$ is implemented. Besides the system register $S$, the circuit uses the ancilla $A_1$ for the Hadamard test, the ancilla $A_2$ for the block-encoding of RBE, and the ancilla $A_3$ for the block-encoding of the observable, $O/\norm{O}_\infty$.

Using this circuit, the estimator of $\Tr\left[OH\rho H^\dag\right]$ is constructed by the following procedure.
\begin{procedure}[RBE Hadamard test]
    \label{proc: RBE Hadamard test}
    Input: sample number $N$, state $\rho$, and the block-encoding of the observable $O/\norm{O}_\infty$.
    \begin{enumerate}
        \item Draw a sampling $\sigma$ of $N$ indices with probability $p_\sigma$.
        \item Run the circuit of Fig.~\ref{fig: hadamard circuits} on $\rho\otimes|0\>\<0|^{A_1}\otimes|0\>\<0|^{A_2}\otimes|0\>\<0|^{A_3}$ with the block-encoding $U_\sigma$ of $H_\sigma/\lambda$ on $A_2\otimes S$, followed by the projective measurement on $A_2$ and the Hadamard test on $A_1$ with the controlled block-encoding unitary of $O/\norm{O}_\infty$ on $A_3\otimes S$. Perform the measurement A on $A_1$ and the measurement B on $A_2$ in the computational basis, and set
        \begin{equation}
            \hat{\mu}_\sigma := \begin{cases} +1 & (\text{outcome of A} = 0)\\ -1 & (\text{outcome of A} = 1)\end{cases},\qquad
            \hat{\nu}_\sigma := \begin{cases} 1 & (\text{outcome of B} = 0)\\ 0 & (\text{outcome of B} \ne 0)\end{cases}.
        \end{equation}
        \item Output $\lambda^2\norm{O}_\infty\hat{\mu}_\sigma\hat{\nu}_\sigma$.
    \end{enumerate}
\end{procedure}

The output of Procedure~\ref{proc: RBE Hadamard test}, $\lambda^2\left\lVert O \right\rVert_\infty\hat{\mu}_\sigma\hat{\nu}_\sigma$, is an unbiased estimator of $\Tr\left[ O\sum_\sigma p_\sigma H_\sigma\rho H^\dag_\sigma \right]$, in the sense that
\begin{equation}
  \lambda^2 \left\lVert O \right\rVert_\infty \sum_\sigma p_\sigma \mathbb{E}\left[ \hat{\mu}_\sigma\hat{\nu}_\sigma \right] = \Tr\left[ O\sum_\sigma p_\sigma H_\sigma\rho H^\dag_\sigma \right],
  \label{eq: RBE Hadamard test is unbiased}
\end{equation}
where $\mathbb{E}$ represents the expectation value of the circuit output for each $\sigma$, not the expectation over the probability distribution $\{p_\sigma\}$. As Eq.~\eqref{eq: RBE Hadamard test is unbiased} suggests, $\lambda^2\norm{O}_\infty\hat{\mu}_\sigma\hat{\nu}_\sigma$ is an unbiased estimator of the expectation value with respect to the RBE channel, but actually a biased estimator of the target, $\Tr\left[ OH\rho H^\dag \right]$.

Equation~\eqref{eq: RBE Hadamard test is unbiased} is derived by following the state through the circuit of Fig.~\ref{fig: hadamard circuits}. In measurement B, the probability of obtaining $\hat{\nu}_\sigma = 1$ is $\Tr\left[ H_\sigma\rho^S H_\sigma^\dag \right]/\lambda^2$, and after obtaining $\hat{\nu}_\sigma = 1$ the overall quantum state becomes
\begin{equation}
  |0\>^{A_1}\<0|\otimes|0\>^{A_2}\<0|\otimes\frac{H_\sigma\rho^S H_\sigma^\dag}{\Tr\left[ H_\sigma\rho^S H_\sigma^\dag \right]}\otimes|0\>^{A_3}\<0|.
  \label{eq: quantum state measurement}
\end{equation}
The rest of the circuit before measurement A is a unitary operation,
\begin{equation}
  \left( \frac{1}{\sqrt{2}}\begin{pmatrix}
     1 & 1 \\
     1 & -1
  \end{pmatrix}\otimes 1^{A_2 + S + A_3} \right) \left( |0\>^{A_1}\<0|\otimes 1^{A_2 + S + A_3} + |1\>^{A_1}\<1|\otimes 1^{A_2} \otimes \begin{pmatrix}
     \frac{O}{\left\lVert O \right\rVert_\infty} & * \\
     * & *
  \end{pmatrix} \right)\left( \frac{1}{\sqrt{2}}\begin{pmatrix}
     1 & 1 \\
     1 & -1
  \end{pmatrix}\otimes 1^{A_2 + S + A_3} \right).
  \label{eq: quantum circuit measurement unitary}
\end{equation}
Since $\hat{\nu}_\sigma = 1$, the quantum state of $A_2$ is fixed to $|0\>^{A_2}$ and is thus omitted henceforth. Applying the unitary to the state Eq.~\eqref{eq: quantum state measurement} yields
\begin{equation}
  \begin{split}
     \frac{1}{4}\Bigg[ &|0\>^{A_1}\<0|\otimes \left( 1^{S + A_3} + \begin{pmatrix}
        \frac{O}{\left\lVert O \right\rVert_\infty} & * \\
        * & *
     \end{pmatrix} \right) \left( \frac{H_\sigma\rho^S H_\sigma^\dag}{\Tr\left[ H_\sigma\rho^S H_\sigma^\dag \right]}\otimes |0\>^{A_3}\<0| \right)\left( 1^{S + A_3} + \begin{pmatrix}
        \frac{O}{\left\lVert O \right\rVert_\infty} & * \\
        * & *
     \end{pmatrix}^\dag \right)\\ %!!!!!!!
     +&|0\>^{A_1}\<1|\otimes \left( 1^{S + A_3} + \begin{pmatrix}
        \frac{O}{\left\lVert O \right\rVert_\infty} & * \\
        * & *
     \end{pmatrix} \right) \left( \frac{H_\sigma\rho^S H_\sigma^\dag}{\Tr\left[ H_\sigma\rho^S H_\sigma^\dag \right]}\otimes |0\>^{A_3}\<0| \right)\left( 1^{S + A_3} - \begin{pmatrix}
        \frac{O}{\left\lVert O \right\rVert_\infty} & * \\
        * & *
     \end{pmatrix}^\dag \right) \\ %!!!!!!!
     +&|1\>^{A_1}\<0|\otimes \left( 1^{S + A_3} - \begin{pmatrix}
        \frac{O}{\left\lVert O \right\rVert_\infty} & * \\
        * & *
     \end{pmatrix} \right) \left( \frac{H_\sigma\rho^S H_\sigma^\dag}{\Tr\left[ H_\sigma\rho^S H_\sigma^\dag \right]}\otimes |0\>^{A_3}\<0| \right)\left( 1^{S + A_3} + \begin{pmatrix}
        \frac{O}{\left\lVert O \right\rVert_\infty} & * \\
        * & *
     \end{pmatrix}^\dag \right) \\ %!!!!!!!
     +&|1\>^{A_1}\<1|\otimes \left( 1^{S + A_3} - \begin{pmatrix}
        \frac{O}{\left\lVert O \right\rVert_\infty} & * \\
        * & *
     \end{pmatrix} \right) \left( \frac{H_\sigma\rho^S H_\sigma^\dag}{\Tr\left[ H_\sigma\rho^S H_\sigma^\dag \right]}\otimes |0\>^{A_3}\<0| \right)\left( 1^{S + A_3} - \begin{pmatrix}
        \frac{O}{\left\lVert O \right\rVert_\infty} & * \\
        * & *
     \end{pmatrix}^\dag \right) \Bigg]
  \end{split}
\end{equation}
Therefore, the expectation value of $\hat{\mu}_\sigma$ becomes
\begin{align}
  \begin{split}
     \mathbb{E}[\hat{\mu}_\sigma]=&\frac{1}{4}\Tr\left[ \left( 1^{S + A_3} + \begin{pmatrix}
        \frac{O}{\left\lVert O \right\rVert_\infty} & * \\
        * & *
     \end{pmatrix} \right) \left( \frac{H_\sigma\rho^S H_\sigma^\dag}{\Tr\left[ H_\sigma\rho^S H_\sigma^\dag \right]}\otimes |0\>^{A_3}\<0| \right)\left( 1^{S + A_3} + \begin{pmatrix}
        \frac{O}{\left\lVert O \right\rVert_\infty} & * \\
        * & *
     \end{pmatrix}^\dag \right) \right] \\
     &-\frac{1}{4}\Tr\left[ \left( 1^{S + A_3} - \begin{pmatrix}
        \frac{O}{\left\lVert O \right\rVert_\infty} & * \\
        * & *
     \end{pmatrix} \right) \left( \frac{H_\sigma\rho^S H_\sigma^\dag}{\Tr\left[ H_\sigma\rho^S H_\sigma^\dag \right]}\otimes |0\>^{A_3}\<0| \right)\left( 1^{S + A_3} - \begin{pmatrix}
        \frac{O}{\left\lVert O \right\rVert_\infty} & * \\
        * & *
     \end{pmatrix}^\dag \right) \right]
  \end{split}\\
  =& \frac{\Tr\left[ OH_\sigma \rho^S H_\sigma^\dag \right]}{\left\lVert O \right\rVert_\infty \Tr\left[ H_\sigma\rho^S H^\dag_\sigma \right]}
\end{align}
Since $\hat{\nu}_\sigma$ takes the value 1 with probability $\Tr\left[ H_\sigma\rho H_\sigma^\dag \right]/\lambda^2$ and 0 otherwise, Procedure~\ref{proc: RBE Hadamard test} gives an unbiased estimator.

We define the bias of Procedure~\ref{proc: RBE Hadamard test} as
\begin{equation}
   \epsilon_\mathrm{obs} := \max_{\rho\in \mathcal{D}(\mathcal{H})} \lambda^2 \left| \Tr\left[ O\left( \mathcal{U}_H-\Phi \right)_{|0\>^A\rightarrow|0\>^A}(\rho)\right] \right| = \max_{\rho\in \mathcal{D}(\mathcal{H})}\left| \Tr\left[ O\left( H\rho H^\dag - \sum_\sigma p_\sigma H_\sigma\rho H_\sigma^\dag \right) \right] \right|,
   \label{eq: epsilon measure definition supplementary}
\end{equation}
which is the same as Eq.~\eqref{eq: epsilon measure definition} in the main text.

\subsubsection{RBE cost for observable estimation}
We bound the number of samples $N$ required to approximate the RBE estimated value $\Tr\left[ O\sum_\sigma p_\sigma H_\sigma\rho H^\dag_\sigma \right]$ to $\Tr\left[ OH\rho H^\dag \right]$ within the bias $\epsilon_\mathrm{obs}$. We show this bound in Theorem~\ref{thm: cost of measurement with RBE}, followed by the number of distinct terms $M_\sigma$ for two specific coefficient distributions in Corollaries~\ref{cor: observable exponential} and \ref{cor: observable polynomial}.

\begin{thm}[RBE sample number for observable estimation]
    \label{thm: cost of measurement with RBE}
    Let $O\in\mathcal{L}\left( \mathcal{H}^S \right)$ be an observable that satisfies $O^\dag=O$, $H\in\mathcal{L}\left( \mathcal{H}^S \right)$ an operator with the LCU form Eq.~\eqref{eq: LCU Hamiltonian}, $\rho\in\mathcal{D}\left( \mathcal{H}^S \right)$ the quantum state, and $\epsilon>0$ the bias. If the sample number satisfies
    \begin{equation}
        N\geq\frac{\sqrt{2}\lambda^2\norm{O}_\infty}{\epsilon},
        \label{eq: sufficient sample number observable supplemental}
    \end{equation}
    the bias of the RBE estimator, Eq.~\eqref{eq: epsilon measure definition}, satisfies $\epsilon_\mathrm{obs}\leq\epsilon$. Consequently, the minimal sample number that achieves $\epsilon_\mathrm{obs}\leq\epsilon$ satisfies
    \begin{equation}
        \min\left\{ N\in\mathbb{N}\,\middle|\,\epsilon_\mathrm{obs}\leq\epsilon \right\}\leq \left\lceil \frac{\sqrt{2}\lambda^2\norm{O}_\infty}{\epsilon} \right\rceil.
        \label{eq: sample number observable}
    \end{equation}
\end{thm}
\begin{proof}
   Since $\left( \mathcal{U}_H-\Phi \right)_{|0\>^A\rightarrow|0\>^A}(\rho)$ is Hermitian, the maximization over observables gives the one-norm of $\left( \mathcal{U}_H-\Phi \right)_{|0\>^A\rightarrow|0\>^A}(\rho)$, and we have
   \begin{align}
      \epsilon_\mathrm{obs} &= \max_{\rho\in \mathcal{D}(\mathcal{H}^S)} \lambda^2 \left\lVert O \right\rVert_\infty \left| \Tr\left[ \frac{O}{\left\lVert O \right\rVert_\infty}\left( \mathcal{U}_H-\Phi \right)_{|0\>^A\rightarrow|0\>^A}(\rho) \right] \right| \\
      &\leq \lambda^2\left\lVert O \right\rVert_\infty \max_{\substack{\rho' \in \mathcal{L}(\mathcal{H}^S) \\ \left\lVert \rho' \right\rVert_1\leq 1,\;\rho'^\dag = \rho'}}
         \max_{\substack{
            O' \in \mathcal{L}(\mathcal{H}^S) \\
            \lVert O' \rVert_\infty \le 1,\; O'^\dagger = O'
         }}\left| \Tr\left[ O'\left( \mathcal{U}_H-\Phi \right)_{|0\>^A\rightarrow|0\>^A}(\rho')\right] \right|\label{rand1}\\
      &=\lambda^2\left\lVert O \right\rVert_\infty \max_{\substack{\rho' \in \mathcal{L}(\mathcal{H}^S) \\ \left\lVert \rho' \right\rVert_1\leq 1,\;\rho'^\dag = \rho'}}
      \left\lVert \left( \mathcal{U}_H-\Phi \right)_{|0\>^A\rightarrow|0\>^A}(\rho') \right\rVert_1 \label{rand2}\\
      &\leq \lambda^2\left\lVert O \right\rVert_\infty \max_{\substack{X\in\mathcal{L}\left( \mathcal{H}^{SR} \right) \\ \left\lVert X \right\rVert_1\leq1}}\left\lVert \left( \mathcal{U}_H-\Phi \right)_{|0\>^A\rightarrow|0\>^A}\otimes 1^R(X) \right\rVert_1 \\
      &= \lambda^2 \left\lVert O \right\rVert_\infty \left\lVert \left( \mathcal{U}_H-\Phi \right)_{|0\>^A\rightarrow|0\>^A} \right\rVert_\diamond \\
      &\leq \frac{\sqrt{2}\lambda^2 \left\lVert O \right\rVert_\infty}{N}.
   \end{align}
   We used Theorem~\ref{thm: averaged error bound} for the last transformation. Moreover, $R$ on the fourth line indicates an arbitrary auxiliary space that has the same dimension as the system.
   
   The last line is at most $\epsilon$ whenever Eq.~\eqref{eq: sufficient sample number observable supplemental} holds. Since $\left\lceil \sqrt{2}\lambda^2\norm{O}_\infty/\epsilon \right\rceil$ is an integer satisfying Eq.~\eqref{eq: sufficient sample number observable supplemental}, it belongs to the set $\left\{ N\in\mathbb{N}\,\middle|\,\epsilon_\mathrm{obs}\leq\epsilon \right\}$, which proves Eq.~\eqref{eq: sample number observable}.
\end{proof}

For the exponential and the polynomial decay, the cost $\mathbb{E}[M_\sigma]$ of observable estimation immediately follows from Theorem~\ref{thm: cost of measurement with RBE}, as stated in the following corollaries.
\begin{cor}[Observable estimation cost, exponential decay]
    \label{cor: observable exponential}
    Under the assumptions of Theorem~\ref{thm: cost of measurement with RBE}, let the coefficients decay exponentially as in Eq.~\eqref{eq: exponential decay coefficients}. RBE with the number of samples $N_*:= \left\lceil \sqrt{2}\lambda^2\norm{O}_\infty/\epsilon \right\rceil$ reaches $\epsilon_\mathrm{obs}\leq\epsilon$, and the number of distinct terms satisfies
    \begin{equation}
        \mathbb{E}[M_\sigma] \leq 1 + \frac{1}{r}\left[ \log\left( N_*c \right) + e^{-N_*c}\log\left( 1 + \frac{1}{N_*c} \right) + \gamma \right] + \frac{c}{r}\left( e^{-Lr-N_*ce^{-Lr}} - e^{-N_*c} \right) + \frac{1}{N_*r}\left( e^{-N_*ce^{-Lr}} - e^{-N_*c} \right).
        \label{eq: upper bounds for M est for RBE exp decay observable estimation}
    \end{equation}
    If, moreover, $L\gg1/r\geq1$ and $\lambda^2\norm{O}_\infty/\epsilon\gg1/r\geq1$, then
    \begin{equation}
        \mathbb{E}\left[ M_\sigma \right] = \mathcal{O}\left( \frac{1}{r}\log\left( \frac{r\lambda^2\norm{O}_\infty}{\epsilon_\mathrm{obs}} \right) \right).
        \label{eq: cost of observable estimation exponential decay}
    \end{equation}
\end{cor}

\begin{cor}[Observable estimation cost, polynomial decay]
    \label{cor: observable polynomial}
    Under the assumptions of Theorem~\ref{thm: cost of measurement with RBE}, let the coefficients decay polynomially as in Eq.~\eqref{eq: polynomial decay coefficients} with fixed exponent $s>1$ and the normalization factor $b$, and assume that $N_*:= \left\lceil \sqrt{2}\lambda^2\norm{O}_\infty/\epsilon \right\rceil < L^s/b$. Then RBE with the sample number $N_\ast$ achieves $\epsilon_\mathrm{obs}\leq\epsilon$, and
    \begin{equation}
      \left( 1 - \frac{1}{e} \right)\left\lfloor{\left( bN_* \right)^{1/s}}\right\rfloor \leq \mathbb{E}[M_\sigma](N_*) \leq \frac{s}{s-1}\left( bN_* \right)^{1/s} + 1.
      \label{eq: upper bounds for M est for RBE poly decay observable estimation}
    \end{equation}
    Consequently,
    \begin{equation}
        \mathbb{E}\left[M_\sigma\right](N_*) = \mathcal{O}\left( \left( \frac{\lambda^2\norm{O}_\infty}{\epsilon_\mathrm{obs}} \right)^{1/s} \right).
        \label{eq: cost of observable estimation polynomial decay}
    \end{equation}
\end{cor}

Note that $\Theta$ in Eq.~\eqref{eq: number of distinct terms polynomial asymptotic scaling SM} is replaced with $\mathcal{O}$ in this corollary because $N_*$ is the worst-case upper bound of the number of samples that achieves the bias $\epsilon_\mathrm{obs}$ and can be improved in practice. In other words, if $\epsilon_\mathrm{obs}$ in Eq.~\eqref{eq: cost of observable estimation polynomial decay} is replaced with $\epsilon$, $\mathcal{O}$ should be $\Theta$, but since we are estimating $\mathbb{E}[M_\sigma]$ that gives the observable bias $\epsilon_\mathrm{obs}$, it should be $\mathcal{O}$.

\subsection{Spectral estimation with RBE\label{sec: spectral estimation with RBE supplemental}}
In this section, we explain in detail how spectral estimation using RBE is performed. As outlined in the main text, we assume that each LCU operator $V_l\ (^\forall l\in[L])$ is self-inverse, i.e., $V_l = V_l^\dag$.

\subsubsection{Spectral estimation with walk operator\label{sec: spectral estimation with walk operator}}
Let the eigenvectors and eigenvalues of $H$ and $H_\sigma$ be
\begin{equation}
    H|k\> = E_k|k\>,\quad H_\sigma|k_\sigma\> = E_k^{(\sigma)}|k_\sigma\>.
    \label{eq: eigenvalue equations for H and H_sigma supplemental}
\end{equation}
Given the standard block-encoding oracles, Eq.~\eqref{eq: standard PREP oracle} and Eq.~\eqref{eq: standard SELECT oracle}, the walk operator is constructed as
\begin{equation}
    \mathcal{W} = \left( 2\text{PREP}|0\>\<0|\text{PREP}^\dag - 1 \right)\text{SELECT}.
    \label{eq: walk operator def}
\end{equation}
With this construction, the spectrum of the walk operator is related to the original Hamiltonian spectrum as $\text{spec}(\mathcal{W}) = \left\{e^{\pm i\arccos(E/\lambda)}\,\middle|\,E \in \text{spec}(H)\right\}$ \cite{babbushEncodingElectronicSpectra2018}.

Based on this approach, we can construct the randomized walk operator in a similar way. With the two primitives $\mathrm{PREP}_\sigma$ and $\mathrm{SELECT}_\sigma$ defined in the main text, the randomized walk operator is defined as
\begin{equation}
    \mathcal{W}_\sigma = \left( 2\text{PREP}_\sigma|0\>\<0|\text{PREP}_\sigma^\dag - 1 \right)\text{SELECT}_\sigma.
    \label{eq: randomized walk operator SM}
\end{equation}
Similarly, the spectrum of this randomized walk operator becomes $\text{spec}(\mathcal{W}_\sigma) = \left\{e^{\pm i\arccos(E/\lambda)}\,\middle|\,E \in \text{spec}(H_\sigma)\right\}$.

\begin{figure}[htb]
	\centering
	\includegraphics[width=18cm]{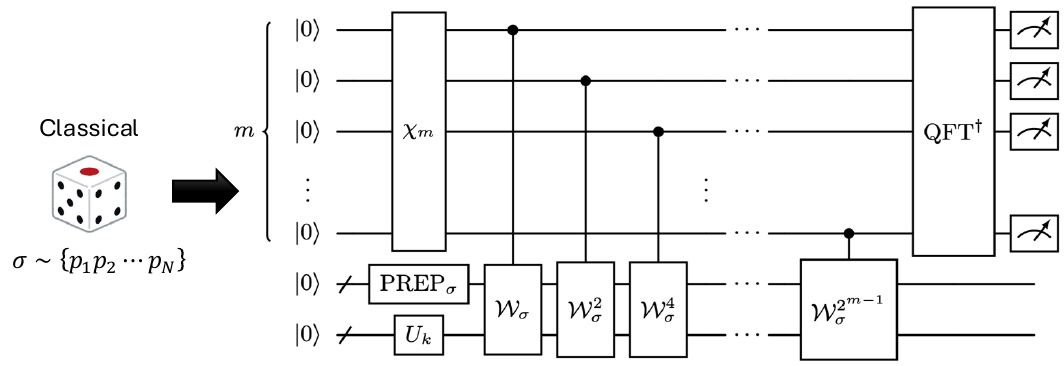}
	\caption{Phase estimation algorithm with the RBE walk operator $\mathcal{W}_\sigma$ defined in Eq.~\eqref{eq: randomized walk operator}. According to the sampling result $\sigma$, phase estimation is performed on $\mathcal{W}_\sigma$. $U_k$ is the eigenvector preparation unitary, $|k\> = U_k|0\>$, where $H|k\> = E_k|k\>$.}
	\label{fig: RBE phase estimation}
\end{figure}

The RBE phase estimation algorithm with the randomly sampled walk operator $\mathcal{W}_\sigma$ is shown in Fig.~\ref{fig: RBE phase estimation}. This circuit uses phase estimation to calculate the spectrum of $H$. To apply RBE to the spectral estimation, we replace $\mathcal{W}$ with the sampled walk operator $\mathcal{W}_\sigma$. We assume that we sample $\sigma$ once per circuit. In other words, $\mathcal{W}$ appears $2^{m} - 1$ times in the phase estimation circuit, where $m$ is the number of ancillas, but we only sample at the beginning and use the same $\mathcal{W}_\sigma$ throughout the circuit. This is required because the eigenvectors of the walk operators differ between different $\sigma$ and the overlap between eigenvectors of different $\sigma$ cannot be bounded.

In the circuit (Fig.~\ref{fig: RBE phase estimation}), the initial-state preparation unitary of the $m$ ancillas is denoted by $\chi_m$. Although Ref.~\cite{luisOptimumPhaseshiftEstimation1996} introduces $\chi_m$ that gives the optimal phase measurement, for the following discussion the standard protocol of the phase estimation suffices,
\begin{equation}
    \chi_m|0\>= \left(\frac{|0\> + |1\>}{\sqrt{2}}\right)^{\otimes m},
\end{equation}
because we focus mainly on the change of the spectrum due to the randomization and only mention the error and the success probability of phase estimation per se in Remark~\ref{rem: phase estimation error}. The initial state for the phase-estimated registers is prepared by $\mathrm{PREP}_\sigma$ and $U_k$. $U_k$ is a black-box unitary that prepares the eigenstate $|k\> = U_k|0\>$ of the original Hamiltonian $H$.

Given these settings, the estimator for the eigenvalue $E_k$ is obtained by the following procedure, which is specified by the sample number $N$ and the number of ancilla qubits $m$.
\begin{procedure}[RBE phase estimation]
    \label{proc: RBE phase estimation}
    Input: sample number $N$, number of ancilla qubits $m$, and $U_k$.
    \begin{enumerate}
        \item Draw $\sigma$ with sample number $N$.
        \item Perform phase estimation of $\mathcal{W}_\sigma$ (Fig.~\ref{fig: RBE phase estimation}) with $m$ ancilla qubits prepared by $\chi_m$ on the input state $\mathrm{PREP}_\sigma|0\>\otimes|k\>$, using the same $\sigma$ in all $2^m-1$ controlled-$\mathcal{W}_\sigma$, and obtain a phase estimator $\hat{\phi}$.
        \item Output $\hat{E} := \lambda\cos\hat{\phi}$.
    \end{enumerate}
\end{procedure}

As outlined in the main text, the total error $\left| \hat{E} - E_k \right|$ is decomposed into two parts:
\begin{equation}
    \left| \hat{E}  - E_k\right| \leq\left| E_k - E_{k'}^{(\sigma)} \right| +  \left| E_{k'}^{(\sigma)} - \hat{E} \right|
    \label{eq: RBE phase estimation error decomposition SM}
\end{equation}
The first term is the error due to the spectral bias of RBE and the second term is the error due to the phase estimation. Note that $E_{k'}^{(\sigma)}$ is the eigenvalue of $H_\sigma$ as introduced in Eq.~\eqref{eq: eigenvalue equations for H and H_sigma}. While the second term is controlled by $m$ in a standard way (Remark~\ref{rem: phase estimation error}, \cite{nielsenQuantumComputationQuantum2010}), the first term originates solely from RBE and can be controlled by $N$; we thus derive an upper bound of this error in terms of the sample number $N$.

The spectral bias arising from RBE, $E_k - E_{k'}^{(\sigma)}$, is determined by two factors: the RBE sampling $\sigma$, and the eigenspace $|k'_\sigma\>$ onto which the original eigenvector $|k\>$ is projected. For a specific draw $\sigma$, the spectral error $E_k - E_{k'}^{(\sigma)}$ exceeds some threshold $\epsilon_\mathrm{spec}$ if and only if $|k\>$ is projected to $|k'_\sigma\>$ such that $\left|E_k  - E_{k'}^{(\sigma)}\right| > \epsilon_\mathrm{spec}$. Moreover, for fixed $\sigma$, such a projection occurs with probability $|\<k|k'_\sigma\>|^2$. In other words, the RBE spectral error is within $\epsilon_\mathrm{spec}$ when the initial state
\begin{equation}
    \mathrm{PREP}_\sigma|0\>|k\>
    \label{eq: initial state of RBE phase estimation circuit}
\end{equation}
is projected into the state
\begin{equation}
    \mathrm{PREP}_\sigma|0\>|{k'}_\sigma\>
\end{equation}
and $E_k$, the energy we would like to estimate, and $E^{(\sigma)}_{k'}$ differ by no more than $\epsilon_\mathrm{spec}$. The overlap between the two states, $|\<k|k'_\sigma\>|^2$, can be understood as the probability that the eigenvalue $E_{k'}^{(\sigma)}$ is selected, as follows. Observe that the two vectors
\begin{equation}
    |w_{\sigma k'}^\pm\> := \frac{1}{\sqrt{2}}\left( \mathrm{PREP}_\sigma|0\>|k'_\sigma\> \pm i\frac{\left( \mathrm{SELECT}_\sigma - E_{k'}^{(\sigma)}/\lambda\right)\mathrm{PREP}_\sigma|0\>|k'_\sigma\>}{\sqrt{1 - \left(E_{k'}^{(\sigma)}/\lambda\right)^2}}\right)
\end{equation}
are the eigenvectors of $\mathcal{W}_\sigma$ with the eigenvalue $e^{\pm i\arccos(E_{k'}^{(\sigma)}/\lambda)}$ \cite{babbushEncodingElectronicSpectra2018}. By taking the cosine of the phase estimation result and multiplying it by $\lambda$, both vectors give the correct corresponding eigenvalue $E_{k'}^{(\sigma)} = \lambda\cos(\pm\arccos(E_{k'}^{(\sigma)}/\lambda))$. Therefore, their overlaps with the initial state, $|\<0|\mathrm{PREP}^\dag_\sigma\<k|w_{\sigma k'}^+\>|^2 + |\<0|\mathrm{PREP}^\dag_\sigma\<k|w_{\sigma k'}^-\>|^2$, represent the probability that the phase estimation selects the eigenvalue $E_{k'}^{(\sigma)}$. We can confirm that such probability is indeed the overlap between $|k\>$ and $|k'_\sigma\>$,
\begin{equation}
    |\<k|k'_\sigma\>|^2 = |\<0|\mathrm{PREP}^\dag_\sigma\<k|w_{\sigma k'}^+\>|^2 + |\<0|\mathrm{PREP}^\dag_\sigma\<k|w_{\sigma k'}^-\>|^2,
\end{equation}
by the following equations.
\begin{align}
    \begin{split}
        |\<k|k'_\sigma\>|^2 &= \left|\left(\<0|\mathrm{PREP}_\sigma^\dag\<k|\right) \left(\mathrm{PREP}_\sigma|0\>|k'_\sigma\>\right)\right|^2 \\
        &= \left| \<0|\mathrm{PREP}_\sigma^\dag\<k|\frac{|w_{\sigma k'}^+\> + |w_{\sigma k'}^-\>}{\sqrt{2}} \right|^2 \\
        &= \frac{1}{2}\left( |\<0|\mathrm{PREP}^\dag_\sigma\<k|w_{\sigma k'}^+\>|^2 + |\<0|\mathrm{PREP}^\dag_\sigma\<k|w_{\sigma k'}^-\>|^2 + 2\Re\left[\<0|\mathrm{PREP}^\dag_\sigma\<k|w_{\sigma k'}^+\>\<w_{\sigma k'}^-|\mathrm{PREP}_\sigma|0\>|k\>\right]\right),
    \end{split}
\end{align}
\begin{align}
    \begin{split}
        &2\Re\left[\<0|\mathrm{PREP}^\dag_\sigma\<k|w_{\sigma k'}^+\>\<w_{\sigma k'}^-|\mathrm{PREP}_\sigma|0\>|k\>\right] \\
        =& \left| \left( \<0|\mathrm{PREP}_\sigma^\dag\<k|\right)\left( \mathrm{PREP}_\sigma|0\>|k'_{\sigma}\> \right) \right|^2 - \frac{1}{1 - (E_{k'}^{(\sigma)}/\lambda)^2}\left| \<0|\mathrm{PREP}_\sigma^\dag \<k|\left( \mathrm{SELECT}_\sigma - \frac{E_{k'}^{(\sigma)}}{\lambda}\right)\mathrm{PREP}_\sigma|0\>|k'_\sigma\> \right|^2 \\
        =& |\<k|k'_\sigma\>|^2.
    \end{split}
\end{align}

Procedure~\ref{proc: RBE phase estimation} involves two sources of randomness besides the readout of the phase register. The first is the classical sample $\sigma$, drawn with probability $p_\sigma$. The second is the index $k'$ of the eigenvector of $H_\sigma$ selected by the phase estimation, which, conditioned on $\sigma$, occurs with probability $\left|\<k|k'_\sigma\>\right|^2$. The pair $(\sigma, k')$ is therefore distributed as
\begin{equation}
    \mathrm{Prob}\left[ \sigma, k' \right] = p_\sigma\left|\<k|k'_\sigma\>\right|^2 .
    \label{eq: joint distribution sigma k}
\end{equation}
Thus, in the analysis of spectral estimation, we write $\mathbb{E}_\sigma$ for the expectation over $\sigma$, $\mathbb{E}_{k'|\sigma}$ for the expectation over $k'$ at fixed $\sigma$, and $\mathbb{E}_{\sigma k'} = \mathbb{E}_\sigma\mathbb{E}_{k'|\sigma}$. The same subscripts are used for the probability measure, Prob.

By these considerations, the RBE spectral error $\epsilon_\mathrm{spec}$ and the success probability $1-\delta_\mathrm{spec}$ of the RBE phase estimation satisfy the following inequality
\begin{equation}
    \text{Prob}_{\sigma k'}\left[ \left| E_k - E_{k'}^{(\sigma)} \right| \geq \epsilon_\mathrm{spec} \right] = \sum_\sigma p_\sigma\sum_{k':\left|E_k - E_{k'}^{(\sigma)}\right| \geq \epsilon_\mathrm{spec}} |\<k|k'_\sigma\>|^2 \leq \delta_\mathrm{spec}.
    \label{eq: RBE spectrum error and success probability SM}
\end{equation}

\subsubsection{RBE cost for spectral estimation}
We bound the sample number $N$ for which the RBE spectral error is within $\epsilon_\mathrm{spec}$ with probability at least $1-\delta_\mathrm{spec}$ (Theorem~\ref{thm: query complexity for RBE phase estimation}), and convert $N$ into $\mathbb{E}[M_\sigma]$ for the two decay models (Corollaries~\ref{cor: spectral exponential} and \ref{cor: spectral polynomial}).

\begin{thm}[RBE sample number for spectral estimation]
    \label{thm: query complexity for RBE phase estimation}
    Let $H = \sum_{l\in[L]}h_lV_l$ be the LCU decomposition of a Hermitian operator $H$ with each $V_l$ both unitary and Hermitian, i.e., $V_l = V^\dag_l$ and $V_l^2 = 1$ for all $l\in[L]$, and let $E_k, E_{k'}^{(\sigma)}, |k\>, |k'_\sigma\>$ be the eigenvalues and eigenvectors of $H$ and the RBE sampled operator $H_\sigma$ as defined in Eq.~\eqref{eq: eigenvalue equations for H and H_sigma}. For the error $\epsilon_\mathrm{spec}>0$ and the success probability $1-\delta_\mathrm{spec}\in(0, 1)$, running the RBE phase estimation (Procedure~\ref{proc: RBE phase estimation}) with the sample number
    \begin{equation}
        N \geq\frac{\lambda^2 - E_k^2}{\delta_\mathrm{spec}\epsilon_\mathrm{spec}^2}
        \label{eq: sample number for RBE phase estimation SM}
    \end{equation}
    guarantees that the following inequality (Eq.~\eqref{eq: RBE spectrum error and success probability}) is satisfied,
    \begin{equation}
        \mathrm{Prob}_{\sigma k'}\left[ \left| E_k - E_{k'}^{(\sigma)} \right| \geq \epsilon_\mathrm{spec} \right] \leq \delta_\mathrm{spec}.
        \label{eq: theorem RBE spectrum error and success probability}
    \end{equation}
    In particular, $N = \mathcal{O}\left( \lambda^2/(\delta_\mathrm{spec}\epsilon_\mathrm{spec}^2)\right)$ suffices.
\end{thm}

\begin{proof}
    For a fixed $\sigma$, the following relation holds:
    \begin{equation}
        \mathbb{E}_{k'|\sigma}\left[ \left( E_k - E_{k'}^{(\sigma)} \right)^2 \right] = \sum_{k'}\left( E_k - E_{k'}^{(\sigma)} \right)^2\left| \<k|k'_\sigma\> \right|^2 = \left\<k\left|\left[ \sum_{k'}\left( E_k - E_{k'}^{(\sigma)} \right)^2|k'_\sigma\>\<k'_\sigma|\right]\right| k \right\> = \left\<k\left|\left(H - H_\sigma\right)^2\right|k\right\>.
    \end{equation}
    Thus, Markov's inequality applied to the nonnegative variable $\left(E_k - E_{k'}^{(\sigma)}\right)^2$ gives
    \begin{equation}
        \mathrm{Prob}_{k'|\sigma}\left[ \left|E_k - E_{k'}^{(\sigma)}\right| \geq\epsilon_\mathrm{spec} \right] \leq \frac{\left\<k\left|\left(H - H_\sigma\right)^2\right|k\right\>}{\epsilon_\mathrm{spec}^2}.
    \end{equation}
    Taking the expectation over $\sigma$ gives
    \begin{equation}
        \mathrm{Prob}_{\sigma k'}\left[ \left|E_k - E_{k'}^{(\sigma)}\right| \geq \epsilon_\mathrm{spec} \right] \leq \frac{\left\<k\left| \mathbb{E}_\sigma\left[\left(H - H_\sigma\right)^2\right] \right|k\right\>}{\epsilon^2_\mathrm{spec}} = \frac{\left\< k \left| \left( \lambda^2 - H^2 \right) \right| k \right\>}{\epsilon^2_\mathrm{spec}N} = \frac{\lambda^2 - E_k^2}{\epsilon_\mathrm{spec}^2 N}.
    \end{equation}
    For the middle equality, we use Lemma~\ref{lem: double H_sigma}. For the rightmost expression to be smaller than $\delta_\mathrm{spec}$, it suffices that $N$ takes any value larger than $(\lambda^2 - E_k^2)/\left( \delta_\mathrm{spec}\epsilon_\mathrm{spec}^2 \right)$, and this concludes the proof.
\end{proof}

\begin{remark}
    \label{rem: phase estimation error}
    Theorem~\ref{thm: query complexity for RBE phase estimation} gives a sufficient sample number $N$ to bound the RBE spectral error, and Proposition~\ref{prop: general scaling laws of M_sigma} gives the number of distinct terms $\mathbb{E}_\sigma[M_\sigma]$ for such $N$. Although $\mathbb{E}_\sigma[M_\sigma]$ is an appropriate proxy for the cost of implementing each RBE, it does not fully determine the overall cost of the phase estimation circuit, Fig.~\ref{fig: RBE phase estimation}. The cost of phase estimation itself, which depends on its error and failure probability, also enters, and it is the subject of this remark.

    An appropriate indicator to measure the cost of RBE phase estimation, Fig.~\ref{fig: RBE phase estimation}, is the total controlled-$V$ count, denoted by $C_V$. It is the total number of controlled-$V_l$ gates, summed over $l\in[L]$, that the algorithm executes. One use of the exact block-encoding contributes $L$ to $C_V$, because $\text{SELECT}$ in Eq.~\eqref{eq: standard SELECT oracle} contains one controlled-$V_l$ for every $l\in[L]$, whereas a single use of $U_\sigma$ contributes only $M_\sigma$, because $\text{SELECT}_\sigma$ (Sec.~\ref{sec: RBE definition}) acts as the identity on the branches with $n_\sigma(l)=0$. If we use the same $\sigma$, say, $n$ times in the circuit, the controlled-$V$ count becomes $C_V = nM_\sigma$. Since the gate cost of the $\text{PREP}$ oracles is also linear in the number of loaded branches, $C_V$ is a faithful proxy for the gate cost.

    Without a special structure in the coefficients, such as a small number of distinct coefficient values \cite{babbushEncodingElectronicSpectra2018}, phase estimation of $\mathcal{W}$ has the controlled-$V$ count $C_V = \mathcal{O}\left( L(\lambda/\epsilon)\log(1/\delta) \right)$, where $\epsilon$ is the additive error of the estimated eigenvalue and $\delta$ is the failure probability. The factor $L$ originates from the controlled-$\text{SELECT}$ oracle, which contains $L$ controlled-$V$ gates \cite{babbushEncodingElectronicSpectra2018,lowOptimalHamiltonianSimulation2017,georgesQuantumSimulationsChemistry2025}, and $(\lambda/\epsilon)\log(1/\delta)$ is the Heisenberg-limited number of walk-operator applications. With RBE, one controlled-$\mathcal{W}_\sigma$ contains only $M_\sigma$ controlled-$V_l$ gates. Therefore, the total controlled-$V$ count, which now depends on $\sigma$ and can only be analyzed by taking the expectation value, becomes $\mathbb{E}_\sigma[C_V] = \mathcal{O}\left( \mathbb{E}_\sigma[M_\sigma](\lambda/\epsilon)\log(1/\delta) \right)$.
    
    A more rigorous bound of $\mathbb{E}_\sigma[C_V]$ is derived as follows. The total error consists of the RBE spectral bias $\left| E_k - E_{k'}^{(\sigma)}\right|$ and the phase estimation error $\left| E_{k'}^{(\sigma)} - \hat{E} \right|$,
    \begin{eqnarray}
        \left| E_k - \hat{E} \right| \leq \left| E_k - E_{k'}^{(\sigma)}\right| +\left| E_{k'}^{(\sigma)} - \hat{E} \right|.
    \end{eqnarray}
    Given a total error tolerance $\epsilon$, we allocate the error budget equally between the two contributions. Specifically, we require the RBE spectral bias to be at most $\epsilon/2$, and impose the same requirement on the phase estimation error. For the RBE spectral bias, choosing $N$ by Eq.~\eqref{eq: sample number for RBE phase estimation} with $(\epsilon_\mathrm{spec}, \delta_\mathrm{spec})\rightarrow(\epsilon/2, 1/8)$, i.e.,
    \begin{equation}
        N \geq\frac{32\left( \lambda^2 - E_k^2 \right)}{\epsilon^2},
    \end{equation}
    is sufficient. The expected number of distinct terms $\mathbb{E}_\sigma[M_\sigma]$ is obtained by this expression and Eq.~\eqref{eq: expectated number of distinct terms}. For the phase estimation cost, $m = \lceil\log_2(4\pi\lambda/\epsilon)\rceil + 3$ ancilla qubits return an estimate $\hat{E}$ that is $\epsilon/2$-close to the selected eigenvalue $E_{k'}^{(\sigma)}$ with probability at least $7/8$ \cite{nielsenQuantumComputationQuantum2010}.
    
    Combining the two contributions by the union bound, a single trial with a freshly sampled $\sigma$ returns an $\epsilon$-close estimate, $|\hat{E} - E_k| \leq \epsilon$, with probability at least $1 - 1/8 - 1/8 = 3/4$. We then apply the median trick: we repeat the circuit $R$ times, each time with an independently sampled $\sigma$, and output the median of the $R$ estimates. The median fails only if at least $R/2$ runs fail, and Hoeffding's inequality gives
    \begin{equation}
        \mathrm{Prob}\left[ \frac{\text{Number of failures}}{R} - \frac{1}{4}
        \geq \frac{1}{2} - \frac{1}{4} = \frac{1}{4} \right]
        \leq e^{-2R\left(1/4\right)^2} = e^{-R/8}.
    \end{equation}
    Demanding that the right-hand side be at most $\delta$ shows that $R = \lceil 8\log(1/\delta) \rceil$ suffices. Since each trial applies the controlled-$\mathcal{W}_\sigma$ $2^m -1 \leq 64\pi\lambda/\epsilon$ times, and each controlled-$\mathcal{W}_\sigma$ contains $\mathbb{E}_\sigma[M_\sigma]$ controlled-$V$ gates on average, the expected total controlled-$V$ count becomes
    \begin{equation}
        \mathbb{E}_\sigma[C_V] = R(2^m - 1)\mathbb{E}_\sigma[M_\sigma] < 64\pi\left[ 8\log\left( \frac{1}{\delta} \right) + 1\right]\frac{\lambda}{\epsilon}\mathbb{E}_\sigma[M_\sigma].
    \end{equation}

    This derivation shows that $\delta_\mathrm{spec}$ can be fixed to a constant independent of the target failure probability $\delta$. The only requirement is that the per-trial failure probability, $\delta_\mathrm{spec} + 1/8$, stays strictly below $1/2$. This decoupling matters for the cost. The sample number in Eq.~\eqref{eq: sample number for RBE phase estimation} grows polynomially in $1/\delta_\mathrm{spec}$, so suppressing the failure probability through $\delta_\mathrm{spec}\to\delta$ would inflate $N$, and hence $\mathbb{E}_\sigma[M_\sigma]$, polynomially in $1/\delta$. The median trick avoids this, and $\delta$ enters the total cost only through the factor $\log(1/\delta)$ in $R$. It works because $\delta_\mathrm{spec}$ is a failure probability of a single circuit: it is the probability that the initial state $|k\>$ is projected onto an eigenstate $|k'_\sigma\>$ of the sampled RBE whose eigenvalue deviates from $E_k$ by more than $\epsilon_\mathrm{spec}$. Each repetition draws a fresh $\sigma$, so these failures are independent across runs, and the median suppresses them exponentially in $R$ together with the phase-estimation failures.
\end{remark}

The cost of a single walk operator, $\mathbb{E}_\sigma[M_\sigma]$, is estimated in the following corollaries that immediately follow from Theorem~\ref{thm: query complexity for RBE phase estimation}, Proposition~\ref{prop: exp decay distinct number M expected number}, and Proposition~\ref{prop: poly decay distinct number M expected number}.

\begin{cor}[Spectral estimation cost, exponential decay]
    \label{cor: spectral exponential}
    Under the assumptions of Theorem~\ref{thm: query complexity for RBE phase estimation}, let the coefficients decay exponentially as in Eq.~\eqref{eq: exponential decay coefficients}. RBE with the number of samples 
    \begin{equation}
        N_* = \left\lceil\frac{\lambda^2 - E_k^2}{\delta\epsilon^2}\right\rceil
        \label{eq: N_* number of samples}
    \end{equation}
    ensures that the spectral bias satisfies $\epsilon_\mathrm{spec}\leq \epsilon$ and the failure probability satisfies $\delta_\mathrm{spec}\leq\delta$. For such a number of samples, the number of distinct terms satisfies
    \begin{equation}
        \mathbb{E}_\sigma[M_\sigma] \leq 1 + \frac{1}{r}\left[ \log\left( N_*c \right) + e^{-N_*c}\log\left( 1 + \frac{1}{N_*c} \right) + \gamma \right] + \frac{c}{r}\left( e^{-Lr-N_*ce^{-Lr}} - e^{-N_*c} \right) + \frac{1}{N_*r}\left( e^{-N_*ce^{-Lr}} - e^{-N_*c} \right).
    \end{equation}
    If $L\gg1/r\geq1$ and $\lambda^2/(\delta_\mathrm{spec}\epsilon_\mathrm{spec}^2)\gg1/r\geq1$, the asymptotic scaling becomes
    \begin{equation}
        \mathbb{E}_\sigma\left[ M_\sigma \right] = \mathcal{O}\left( \frac{1}{r}\log\left( \frac{r\lambda^2}{\delta_\mathrm{spec}\epsilon_\mathrm{spec}^2}\right) \right).
        \label{eq: cost of spectral estimation exponential decay}
    \end{equation}
\end{cor}

\begin{cor}[Spectral estimation cost, polynomial decay]
    \label{cor: spectral polynomial}
    Under the assumptions of Theorem~\ref{thm: query complexity for RBE phase estimation}, let the coefficients decay polynomially as in Eq.~\eqref{eq: polynomial decay coefficients} with fixed exponent $s>1$ and the normalization factor $b$, and assume that
    \begin{equation}
        N_* = \left\lceil\frac{\lambda^2 - E_k^2}{\delta\epsilon^2}\right\rceil < \frac{L^s}{b}.
    \end{equation}
    Then RBE with the sample number $N_\ast$ ensures $\epsilon_\mathrm{spec}\leq\epsilon$ and $\delta_\mathrm{spec}\leq \delta$, and
   \begin{equation}
      \left( 1 - \frac{1}{e} \right)\left\lfloor{\left( bN_* \right)^{1/s}}\right\rfloor \leq \mathbb{E}_\sigma[M_\sigma](N_*) \leq \frac{s}{s-1}\left( bN_* \right)^{1/s} + 1.
      \label{eq: spectrum polynomial distinct terms}
   \end{equation}
   Consequently,
    \begin{equation}
        \mathbb{E}_\sigma\left[M_\sigma\right] = \mathcal{O}\left( \left( \frac{\lambda^2}{\delta_\mathrm{spec}\epsilon_\mathrm{spec}^2} \right)^{1/s} \right).
        \label{eq: cost of spectral estimation polynomial decay}
    \end{equation}
\end{cor}
In Eq.~\eqref{eq: cost of spectral estimation polynomial decay}, $\mathcal{O}$ is used instead of $\Theta$ for the same reason as in Corollary~\ref{cor: observable polynomial}.

\subsection{Deterministic truncation\label{sec: deterministic truncation supplemental}}
Besides RBE, another way to reduce the cost arising from the large number of terms $L$ is to deterministically truncate the terms with small coefficients. Specifically, for sorted coefficients in descending order, $h_0\geq \cdots\geq h_{L-1}$, the deterministic truncation retains the $M$ largest terms and discards the rest. We define the deterministically truncated operator as
\begin{eqnarray}
    H^\mathrm{det}_M := \sum_{j\in[M]}h_jV_j.
\end{eqnarray}
A single use of the deterministically truncated block-encoding always incurs a cost of $M$, measured as the number of distinct terms. For the deterministic truncation, we estimate the cost of observable estimation and spectral estimation and theoretically show the advantage of RBE.

For the deterministic truncation, we define the oracles similarly:
\begin{eqnarray}
    \mathrm{PREP}^\mathrm{det}_M := \sum_{j\in[M]}\sqrt{\frac{h_j}{\lambda_M}}|j\>,\quad \mathrm{SELECT}^\mathrm{det}_M := \sum_{j\in[M]}|j\>\<j|\otimes V_j.
\end{eqnarray}
and $\left(\mathrm{PREP}^{\mathrm{det}\dag}_M\otimes1\right)\left(\mathrm{SELECT}^\mathrm{det}_M\right)\left(\mathrm{PREP}^\mathrm{det}_M\otimes 1\right)$ becomes the block-encoding of $H^\mathrm{det}_M/\lambda_M$, denoted by $U_M^\mathrm{det}$. Here, we define the one-norm of $H_M^\mathrm{det}$ as
\begin{eqnarray}
    \lambda_M := \sum_{j\in[M]}h_j.
\end{eqnarray}
In particular, the exponential decay assumption, Eq.~\eqref{eq: exponential decay coefficients}, leads to the simplified expression for $\lambda_M$
\begin{equation}
    \lambda_M = \sum_{j\in[M]}\lambda c e^{-rj} = \lambda\frac{1 - e^{-rM}}{1 - e^{-rL}}.
    \label{eq: lambda_M for exponential decay}
\end{equation}
For the polynomial decay assumption, Eq.~\eqref{eq: polynomial decay coefficients}, we give the upper bound of the tail using the integral
\begin{equation}
    \lambda - \lambda_M= \sum_{m = M+1}^L\frac{\lambda b}{m^s}\leq \int_M^\infty\frac{\lambda b}{x^s}dx = \frac{\lambda bM^{-s+1}}{s - 1}.
    \label{eq: tail mass deterministic truncation poly decay}
\end{equation}

We estimate the cost of deterministic truncation, measured by the truncation order $M$, for the two tasks above: the observable estimation and the spectral estimation, whose costs have already been considered for RBE. In the analysis, the truncation error is mainly controlled by the tail mass, $\lambda - \lambda_M$, which upper-bounds the difference between $H$ and $H_M^\mathrm{det}$ in operator norm:
\begin{eqnarray}
    \norm{H - H_M^\mathrm{det}}_\infty = \norm{ \sum_{j = M}^{L - 1}h_jV_j }_\infty \leq \sum_{j = M}^{L - 1}h_j\norm{V_j}_\infty = \lambda - \lambda_M.
\end{eqnarray}

Roughly, the tail mass scales as $\lambda - \lambda_M = \mathcal{O}\left(\int_M^\infty e^{-rx}dx\right) = \mathcal{O}(e^{-rM})$ for the exponential decay and $\lambda - \lambda_M = \mathcal{O}\left( M^{-s+1} \right)$ for the polynomial decay. Therefore, when the distance between $H$ and $H_M^\mathrm{det}$ is linearly proportional to the error, as in the case of observable estimation shown in the following subsection, the cost scales as $\mathcal{O}\left( (1/r)\log(1/\epsilon) \right)$ for the exponential decay, which is the same as the asymptotic cost scaling of RBE, Eq.~\eqref{eq: cost of observable estimation exponential decay}, and $\mathcal{O}\left( \left( 1/\epsilon \right)^{1/(s - 1)} \right)$ for the polynomial decay, manifestly worse than the RBE scaling, Eq.~\eqref{eq: cost of observable estimation polynomial decay}. As this rough estimate suggests, RBE particularly outperforms deterministic truncation when the tail becomes heavier, meaning that the convergence of the coefficients becomes slower. We bound the cost of the observable estimation and the spectral estimation using deterministic truncation more rigorously below.

\subsubsection{Observable estimation}
For observable estimation, Procedure~\ref{proc: RBE Hadamard test} is run with step 1 omitted, with $U_M^\mathrm{det}$ in place of $U_\sigma$, and with the output $\lambda_M^2\norm{O}_\infty\hat{\mu}\hat{\nu}$, which is an unbiased estimator of $\Tr[OH^\mathrm{det}_M\rho H^{\mathrm{det}\dag}_M]$. Analogously to the bias of RBE defined in Eq.~\eqref{eq: epsilon measure definition}, we define the bias of the deterministic truncation as
\begin{equation}
    \epsilon^\mathrm{det}_\mathrm{obs} := \max_{\rho\in\mathcal{D}(\mathcal{H})}\left|\Tr\left[O\left(H\rho H^\dag - H^\mathrm{det}_M\rho H^{\mathrm{det}\dag}_M\right)\right]\right|.
   \label{eq: deterministic observable bias definition}
\end{equation}
For convenience, we drop the superscript $^\mathrm{det}$ in $\epsilon_\mathrm{obs}^\mathrm{det}$ and $H_M^\mathrm{det}$ hereafter in this section. Under these settings, the upper bound of the cost is obtained as follows.

\begin{prop}[Observable estimation cost for deterministic truncation, exponential decay]
    \label{prop: observable exponential deterministic}
    Under the assumptions of Theorem~\ref{thm: cost of measurement with RBE}, let the coefficients decay exponentially as in Eq.~\eqref{eq: exponential decay coefficients}. For a target bias $\epsilon>0$, the bias of the deterministic truncation satisfies $\epsilon_\mathrm{obs}\leq\epsilon$ if the truncation order (the number of distinct terms) is
    \begin{equation}
        M = \left\lceil \frac{1}{r}\log\left\{ 1/\left[1 - \left(1 - e^{-rL}\right)\sqrt{1 - \frac{\epsilon}{\lambda^2\norm{O}_\infty}}\right] \right\} \right\rceil.
        \label{eq: upper bound of M, obsevable estimation, exp decay, det truncation}
    \end{equation}
    Consequently, when $L\gg1/r$ and $\lambda^2\norm{O}_\infty/\epsilon_\mathrm{obs} \gg 1$, $M$ scales as
    \begin{eqnarray}
        M = \mathcal{O}\left( \frac{1}{r}\log\left( \frac{\lambda^2\norm{O}_\infty}{\epsilon_\mathrm{obs}} \right) \right).
    \end{eqnarray}
\end{prop}
\begin{proof}
    The bias $\epsilon_\mathrm{obs}$ can be bounded by the tail mass, $\lambda - \lambda_M$, in the following way.
    \begin{equation}
        \begin{split}
            \epsilon_\mathrm{obs} &\leq\norm{O}_\infty \max_{\rho\in\mathcal{D}(\mathcal{H})}\norm{\left(H\rho H^\dag - H_M\rho H_M^\dag\right)}_1 \\
            &= \norm{O}_\infty\max_{\rho\in\mathcal{D}(\mathcal{H})}\norm{\left[ (H - H_M)\rho H^\dag + H_M\rho(H - H_M)^\dag \right]}_1 \\
            &\leq\norm{O}_\infty\norm{H - H_M}_\infty\norm{\rho}_1\left( \norm{H}_\infty + \norm{H_M}_\infty \right)\\
            &\leq \norm{O}_\infty\left( \lambda^2 - \lambda_M^2 \right)
        \end{split}
    \end{equation}
    The first inequality follows from H\"older's inequality.

    Therefore, $\epsilon_\mathrm{obs}\leq\epsilon$ holds whenever
    \begin{equation}
        \norm{O}_\infty\left( \lambda^2 - \lambda^2_M \right)\leq\epsilon.
    \end{equation}
    Solving this inequality for $M$ using the expression for $\lambda_M$ under exponential decay, Eq.~\eqref{eq: lambda_M for exponential decay}, it suffices to require that
    \begin{equation}
        M\geq \frac{1}{r}\log\left\{ 1/\left[1 - \left(1 - e^{-rL}\right)\sqrt{1 - \frac{\epsilon}{\lambda^2\norm{O}_\infty}}\right] \right\}.
    \end{equation}
    Since Eq.~\eqref{eq: upper bound of M, obsevable estimation, exp decay, det truncation} satisfies this condition, the proof is complete.
\end{proof}

\begin{prop}[Observable estimation cost for deterministic truncation, polynomial decay]
    \label{prop: observable polynomial deterministic}
    Under the assumptions of Theorem~\ref{thm: cost of measurement with RBE}, let the coefficients decay polynomially as in Eq.~\eqref{eq: polynomial decay coefficients} with fixed exponent $s>1$. For a target bias $\epsilon>0$, the bias of the deterministic truncation satisfies $\epsilon_\mathrm{obs}\leq\epsilon$ if the truncation order (the number of distinct terms) is
    \begin{equation}
        M = \left\lceil \left( \frac{2b\lambda^2\norm{O}_\infty}{(s - 1)\epsilon} \right)^{1/(s-1)} \right\rceil.
        \label{eq: upper bound of M, obsevable estimation, poly decay, det truncation}
    \end{equation}
    Consequently, $M$ scales as
    \begin{eqnarray}
        M = \mathcal{O}\left( \left( \frac{\lambda^2\norm{O}_\infty}{\epsilon_\mathrm{obs}} \right)^{1/(s-1)}\right).
    \end{eqnarray}
\end{prop}
\begin{proof}
    As shown in the proof of Proposition~\ref{prop: observable exponential deterministic}, the observable bias is bounded as $\epsilon_\mathrm{obs}\leq\norm{O}_\infty\left( \lambda^2 - \lambda_M^2 \right)$. Since $\lambda_M\leq\lambda$, the upper bound of the tail mass for the polynomial decay, Eq.~\eqref{eq: tail mass deterministic truncation poly decay}, gives
    \begin{equation}
        \norm{O}_\infty\left( \lambda^2 - \lambda_M^2 \right) \leq 2\lambda\norm{O}_\infty\left( \lambda - \lambda_M \right) \leq \frac{2b\lambda^2\norm{O}_\infty}{(s - 1)M^{s-1}}.
    \end{equation}
    Therefore, $\epsilon_\mathrm{obs}\leq\epsilon$ holds whenever
    \begin{equation}
        \frac{2b\lambda^2\norm{O}_\infty}{(s - 1)M^{s-1}}\leq\epsilon.
    \end{equation}
    Solving this inequality in terms of $M$, it suffices to require that
    \begin{equation}
        M\geq \left( \frac{2b\lambda^2\norm{O}_\infty}{(s - 1)\epsilon} \right)^{1/(s-1)}.
    \end{equation}
    Since Eq.~\eqref{eq: upper bound of M, obsevable estimation, poly decay, det truncation} satisfies this condition, and since $b\leq1$ and $s>1$ is fixed, this concludes the proof.
\end{proof}

\subsubsection{Spectral estimation}
For spectral estimation, Procedure~\ref{proc: RBE phase estimation} is run with step 1 omitted, with the walk operator of the truncated operator
\begin{equation}
    \mathcal{W}_M := \left( 2\mathrm{PREP}^\mathrm{det}_M|0\>\<0|\left(\mathrm{PREP}^\mathrm{det}_M\right)^\dag - 1 \right)\mathrm{SELECT}^\mathrm{det}_M
    \label{eq: deterministic walk operator}
\end{equation}
in place of $\mathcal{W}_\sigma$ and with the input state $\mathrm{PREP}^\mathrm{det}_M|0\>\otimes|k\>$. The spectrum of this walk operator is $\text{spec}(\mathcal{W}_M) = \left\{e^{\pm i\arccos(E/\lambda_M)}\,\middle|\,E \in \text{spec}(H_M^\mathrm{det})\right\}$. Let the eigenvectors and eigenvalues of $H_M^\mathrm{det}$ be $H_M^\mathrm{det}|k'_M\> = E_{k'}^{(M)}|k'_M\>$. By the same argument as in Sec.~\ref{sec: spectral estimation with walk operator}, the phase estimation selects the eigenvalue $E_{k'}^{(M)}$ with probability $|\<k|k'_M\>|^2$. Therefore, analogously to Eq.~\eqref{eq: RBE spectrum error and success probability}, the spectral error $\epsilon_\mathrm{spec}^\mathrm{det}$ and the success probability $1-\delta_\mathrm{spec}^\mathrm{det}$ of the deterministic truncation satisfy
\begin{equation}
    \text{Prob}\left[ \left| E_k - E_{k'}^{(M)} \right| \geq \epsilon_\mathrm{spec}^\mathrm{det} \right] = \sum_{k':\left|E_k - E_{k'}^{(M)}\right| \geq \epsilon_\mathrm{spec}^\mathrm{det}} |\<k|k'_M\>|^2 \leq \delta_\mathrm{spec}^\mathrm{det},
    \label{eq: deterministic spectrum error and success probability}
\end{equation}
where the probability is taken only over the projection of $|k\>$ to $|k'_M\>$.
Under these settings, the upper bound of the cost is obtained as follows. For convenience, we drop the superscript $^\mathrm{det}$ in $\epsilon_\mathrm{spec}^\mathrm{det}$, $\delta_\mathrm{spec}^\mathrm{det}$, and $H_M^\mathrm{det}$ hereafter in this section.

\begin{prop}[Spectral estimation cost for deterministic truncation, exponential decay]
    \label{prop: spectral exponential deterministic}
    Under the assumptions of Theorem~\ref{thm: query complexity for RBE phase estimation}, let the coefficients decay exponentially as in Eq.~\eqref{eq: exponential decay coefficients}. For a target spectral error $\epsilon_\mathrm{spec}>0$ and failure probability $\delta_\mathrm{spec}\in(0,1)$, Eq.~\eqref{eq: deterministic spectrum error and success probability} holds if the truncation order (the number of distinct terms) is
    \begin{equation}
        M = \left\lceil \frac{1}{r}\log\left\{ 1/\left[e^{-rL} + \left( 1 - e^{-rL} \right) \frac{\sqrt{\delta_\mathrm{spec}}\epsilon_\mathrm{spec}}{\lambda}\right] \right\} \right\rceil.
        \label{eq: upper bound of M, spectral estimation, exp decay, det truncation}
    \end{equation}
    Consequently, when $L \gg 1/r$ and $L\gg(1/r)\log\left( \lambda/(\sqrt{\delta_\mathrm{spec}}\epsilon_\mathrm{spec}) \right)$, $M$ scales as
    \begin{eqnarray}
        M = \mathcal{O}\left( \frac{1}{r}\log\left( \frac{\lambda}{\sqrt{\delta_\mathrm{spec}}\,\epsilon_\mathrm{spec}} \right) \right).
        \label{eq: spectrum bound exp decay deterministic truncation}
    \end{eqnarray}
\end{prop}
\begin{proof}
    The failure probability in Eq.~\eqref{eq: deterministic spectrum error and success probability} can be bounded by the tail mass, $\lambda - \lambda_M$.
    To estimate the left-hand side of Eq.~\eqref{eq: deterministic spectrum error and success probability}, we employ the Davis--Kahan $\sin\theta$ theorem \cite{davisRotationEigenvectorsPerturbation1970,bhatiaMatrixAnalysis1997}. The theorem gives the upper bound of the overlap between the original vector $|k\>$ and the perturbed vectors $|k'_M\>$ whose eigenvalues differ from $E_k$ by more than $\epsilon_\mathrm{spec}$. In particular, for the operator norm, the Davis--Kahan $\sin\theta$ theorem becomes
    \begin{equation}
        \norm{|k\>\<k|\sum_{k':\ \left| E_{k'}^{(M)} - E_k \right| \geq \epsilon_\mathrm{spec}}|k'_M\>\<k'_M|}_\infty \leq \frac{1}{\epsilon_\mathrm{spec}}\norm{H - H_M}_\infty,
        \label{eq: Davis-Kahan sin theta theorem}
    \end{equation}
    which follows from the commutation $\left[ H_M, \sum_{k': \left| E_{k'}^{(M)} - E_k \right| \geq \epsilon_\mathrm{spec}}|k'_M\>\<k'_M| \right] = 0$ and
    \begin{equation}
        \begin{split}
            \epsilon_\mathrm{spec}\norm{|k\>\<k|\sum_{k':\ \left| E_{k'}^{(M)} - E_k \right| \geq \epsilon_\mathrm{spec}}|k'_M\>\<k'_M|}_\infty &\leq \norm{(H_M - E_k)\sum_{k': \left| E_{k'}^{(M)} - E_k \right| \geq \epsilon_\mathrm{spec}}|k'_M\>\<k'_M|k\>}_\infty \\
            &= \norm{\sum_{k': \left| E_{k'}^{(M)} - E_k \right| \geq \epsilon_\mathrm{spec}}|k'_M\>\<k'_M|\left(H_M - H\right)|k\>}_\infty \leq \norm{H - H_M}_\infty.
        \end{split}
    \end{equation}
    The Davis--Kahan $\sin\theta$ theorem gives
    \begin{equation}
        \sum_{k':\left|E_k - E_{k'}^{(M)}\right| \geq \epsilon_\mathrm{spec}} |\<k|k'_M\>|^2 \leq \frac{\norm{H - H_M}_\infty^2}{\epsilon_\mathrm{spec}^2} \leq \frac{\left( \lambda - \lambda_M \right)^2}{\epsilon_\mathrm{spec}^2}.
    \end{equation}
    Therefore, the failure probability, given by the leftmost expression above, is at most $\delta_\mathrm{spec}$ whenever
    \begin{equation}
        \lambda - \lambda_M\leq\sqrt{\delta_\mathrm{spec}}\,\epsilon_\mathrm{spec}.
        \label{eq: sufficient condition, spectral estimation, det truncation}
    \end{equation}
    Solving this inequality in terms of $M$ with Eq.~\eqref{eq: lambda_M for exponential decay}, it suffices to require that
    \begin{equation}
        M\geq \frac{1}{r}\log\left\{ 1/\left[e^{-rL} + \left( 1 - e^{-rL} \right) \frac{\sqrt{\delta_\mathrm{spec}}\epsilon_\mathrm{spec}}{\lambda}\right] \right\},
    \end{equation}
    which leads to Eq.~\eqref{eq: upper bound of M, spectral estimation, exp decay, det truncation}. The asymptotic scaling follows from two relations: $e^{-rL}\ll1$, which comes from $L\gg1/r$, and $e^{-rL}\ll\sqrt{\delta_\mathrm{spec}}\epsilon_\mathrm{spec}/\lambda$, which comes from $L\gg(1/r)\log\left( \lambda/(\sqrt{\delta_\mathrm{spec}}\epsilon_\mathrm{spec}) \right)$.
\end{proof}

\begin{prop}[Spectral estimation cost for deterministic truncation, polynomial decay]
    \label{prop: spectral polynomial deterministic}
    Under the assumptions of Theorem~\ref{thm: query complexity for RBE phase estimation}, let the coefficients decay polynomially as in Eq.~\eqref{eq: polynomial decay coefficients} with fixed exponent $s>1$. For a target spectral error $\epsilon_\mathrm{spec}>0$ and failure probability $\delta_\mathrm{spec}\in(0,1)$, Eq.~\eqref{eq: deterministic spectrum error and success probability} holds if the truncation order (the number of distinct terms) is
    \begin{equation}
        M = \left\lceil \left( \frac{b\lambda}{(s - 1)\sqrt{\delta_\mathrm{spec}}\,\epsilon_\mathrm{spec}} \right)^{1/(s-1)} \right\rceil.
        \label{eq: upper bound of M, spectral estimation, poly decay, det truncation}
    \end{equation}
    In the asymptotic regime, $M$ scales as
    \begin{eqnarray}
        M = \mathcal{O}\left( \left( \frac{\lambda}{\sqrt{\delta_\mathrm{spec}}\,\epsilon_\mathrm{spec}} \right)^{1/(s-1)} \right).
        \label{eq: spectrum bound poly decay deterministic truncation}
    \end{eqnarray}
\end{prop}
\begin{proof}
    As shown in the proof of Proposition~\ref{prop: spectral exponential deterministic}, Eq.~\eqref{eq: sufficient condition, spectral estimation, det truncation} is sufficient for Eq.~\eqref{eq: deterministic spectrum error and success probability}. Using the upper bound of the tail mass for the polynomial decay, Eq.~\eqref{eq: tail mass deterministic truncation poly decay}, this condition is satisfied when
    \begin{equation}
        \frac{b\lambda}{(s - 1)M^{s-1}}\leq\sqrt{\delta_\mathrm{spec}}\,\epsilon_\mathrm{spec}.
    \end{equation}
    Solving this inequality in terms of $M$, it is sufficient to choose $M$ such that
    \begin{equation}
        M\geq \left( \frac{b\lambda}{(s - 1)\sqrt{\delta_\mathrm{spec}}\,\epsilon_\mathrm{spec}} \right)^{1/(s-1)}.
    \end{equation}
    Equation~\eqref{eq: upper bound of M, spectral estimation, poly decay, det truncation} satisfies this condition. For the asymptotic limit, $b$ is bounded by the exponent $s$ (Eq.~\eqref{eq: evaluation of b in terms of s}). Thus, the factors in terms of $b$ and $s$ are removed.
\end{proof}
\subsection{Worst-case lower bound for spectral estimation\label{sec: worst case deterministic truncation supplemental}}
Throughout this subsection, we assume the limit of $L\rightarrow\infty$. The upper bounds of $M$ in the above propositions, Eq.~\eqref{eq: spectrum bound exp decay deterministic truncation} for the exponential decay and Eq.~\eqref{eq: spectrum bound poly decay deterministic truncation} for the polynomial decay, are tight in terms of $\epsilon_\mathrm{spec}$ and $\lambda$. Therefore, in terms of the two parameters, $M$ scales as $M = \Theta\left( \log(\lambda/\epsilon_\mathrm{spec}) \right)$ for the exponential decay and $M = \Theta\left( (\lambda/\epsilon_\mathrm{spec})^{1/(s-1)} \right)$ for the polynomial decay. The lower bound comes from the worst case, where the LCU unitaries $V_l$ mutually commute, i.e., $l\ne l'\Rightarrow[V_l, V_{l'}] = 0$. This happens, for example, when each $V_l$ is a distinct nontrivial tensor product of Pauli-$Z$ and identity operators, such as $Z_0\otimes Z_2\otimes Z_3\otimes\cdots$. We analyze this Pauli-$Z$ worst case below, although the extension to a general commuting set of unitary operators is trivial. The limit of $L\rightarrow\infty$ is possible when we increase the number of qubits to infinity, since $L$ needs to satisfy $L\leq 2^{\text{Number of Qubits}} - 1$. The computational basis state $|0\cdots0\>$ then satisfies $V_l|0\cdots0\> = |0\cdots0\>$ for all $l$, so that $H|0\cdots0\> = \lambda|0\cdots0\>$ and $H_M|0\cdots0\> = \lambda_M|0\cdots0\>$. When we provide $|0\cdots0\>$ as the initial state, the phase estimation with $H_M$ returns $\lambda_M$ with probability one. The truncation therefore succeeds with all $\delta_\mathrm{spec}\in[0, 1)$ if and only if $\lambda - \lambda_M < \epsilon_\mathrm{spec}$. 
    
For the exponential decay, we have $\int^L_M \lambda ce^{-rx}dx \leq\lambda - \lambda_M< \epsilon_\mathrm{spec}$ and therefore, in the limit of $L\rightarrow \infty$, the necessary condition for $M$ becomes
\begin{equation}
    M>\frac{1}{r}\log\left( \frac{c\lambda}{r\epsilon_\mathrm{spec}} \right).
    \label{eq: worst case bound spectral estimation exp decay}
\end{equation}
Similarly, $\int^{L+1}_{M+1} \lambda b/x^sdx \leq\lambda - \lambda_M< \epsilon_\mathrm{spec}$ holds for the polynomial decay and thus
\begin{equation}
    M>\left( \frac{\lambda b}{(s-1)\epsilon_\mathrm{spec}} \right)^{1/(s-1)} - 1
    \label{eq: worst case bound spectral estimation poly decay}
\end{equation}
becomes the necessary condition. Thus, Eqs.~\eqref{eq: worst case bound spectral estimation exp decay} and \eqref{eq: worst case bound spectral estimation poly decay} are worst-case bounds, attained when the terms are mutually commuting, so that $H$ is frustration-free and its ground state is stabilized by every $V_l$ simultaneously.

\section{Numerical simulation\label{sec: numerical simulation supplemental}}
This section explains how the costs in Sec.~\ref{sec: RBE numerical simulation} of the main text are computed and presents additional numerical results for the two tasks.

\subsection{Observable estimation\label{sec: numerical observable estimation supplemental}}
\begin{figure*}[htb]
    % \noindent
    \hspace*{-5.5cm}\raisebox{-\height}{\includegraphics[width=5.5cm]{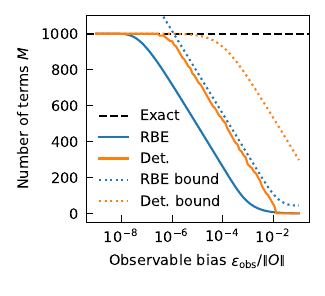}}\hspace*{-5.5cm}\rlap{\raisebox{-\height}{\textbf{(a)}}}\hspace*{5.5cm}
    \raisebox{-\height}{\includegraphics[width=5.5cm]{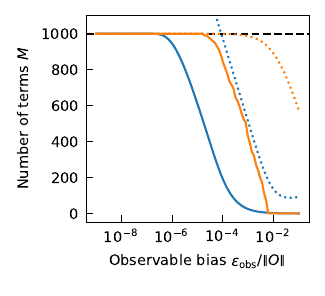}}\hspace*{-5.5cm}\rlap{\raisebox{-\height}{\textbf{(b)}}}\hspace*{5.5cm}
    \raisebox{-\height}{\includegraphics[width=5.5cm]{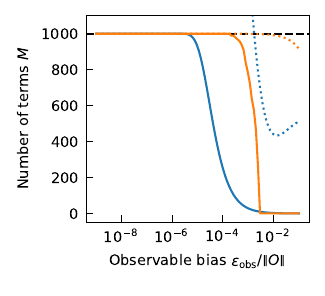}}\hspace*{-5.5cm}\rlap{\raisebox{-\height}{\textbf{(c)}}}\hspace*{5.5cm}\\
    \raisebox{-\height}{\includegraphics[width=5.5cm]{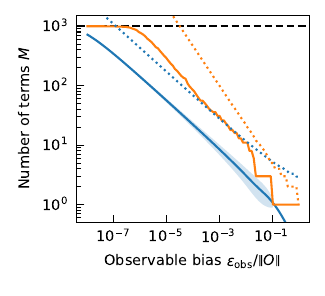}}\hspace*{-5.5cm}\rlap{\raisebox{-\height}{\textbf{(d)}}}\hspace*{5.5cm}
    \raisebox{-\height}{\includegraphics[width=5.5cm]{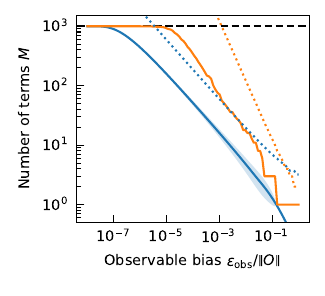}}\hspace*{-5.5cm}\rlap{\raisebox{-\height}{\textbf{(e)}}}\hspace*{5.5cm}
    \raisebox{-\height}{\includegraphics[width=5.5cm]{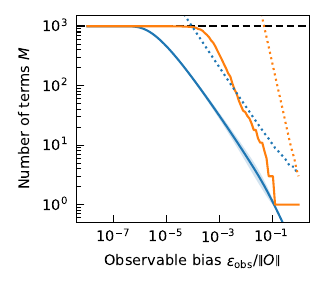}}\hspace*{-5.5cm}\rlap{\raisebox{-\height}{\textbf{(f)}}}\hspace*{5.5cm}
    \caption{\textbf{Costs of RBE ($\mathbb{E}[M_\sigma]$) and the deterministic truncation ($M$) for observable estimation with random 4-local Hamiltonians} ($n=6$, $L=1000$). Blue and orange solid lines show the numerical results for RBE and the deterministic truncation, respectively, and dotted lines of the same colors show their theoretical upper bounds. The standard deviation of $M_\sigma$ is plotted as pale shadows but is too small to be seen in the upper row.
    \textbf{(a)--(c)} The bias $\epsilon_\mathrm{obs}$ versus the cost $M$ for exponentially decaying coefficients with (a) $r = 0.01$, (b) $r = 0.005$, and (c) $r = 0.001$. The upper bounds are given by Eqs.~\eqref{eq: upper bounds for M est for RBE exp decay observable estimation} and \eqref{eq: upper bound of M, obsevable estimation, exp decay, det truncation}.
    \textbf{(d)--(f)} The same for polynomially decaying coefficients with (d) $s = 2.5$, (e) $s = 2.0$, and (f) $s = 1.5$. The upper bounds are given by Eqs.~\eqref{eq: upper bounds for M est for RBE poly decay observable estimation} and \eqref{eq: upper bound of M, obsevable estimation, poly decay, det truncation}.}
        \label{fig: obs est artificial Hamiltonians}
\end{figure*}

In the observable estimation, we numerically calculate the cost $M$ ($M_\sigma$) of the deterministic truncation (RBE) against other parameters such as the bias $\epsilon_\mathrm{obs}$, exponential decay rate $r$, exponent $s$, and the number of terms $L$. The relationship between $M$ ($M_\sigma$) and $\epsilon_\mathrm{obs}$ is first obtained in the following way, and $M$ versus other parameters follows from that.

For a specific coefficient distribution $\{h_l\}$, $\lambda$ is fixed so that the only variable that changes $M$ ($M_\sigma$) is the bias tolerance $\epsilon_\mathrm{obs}$. For RBE, the relationship between $N$ and $\mathbb{E}[M_\sigma]$ is shown in Eq.~\eqref{eq: expectated number of distinct terms} and the variance is obtained by Eq.~\eqref{eq: general equation for var M_sigma}. Moreover, $N$ and $\epsilon_\mathrm{obs}$ have the following relationship:
\begin{equation}
    \begin{split}
        \epsilon_\mathrm{obs} &= \max_{\rho\in\mathcal{D}(\mathcal{H})}\left| \Tr\left[ O\left( H\rho H^\dag - \sum_\sigma p_\sigma H_\sigma \rho H_\sigma^\dag \right) \right] \right| \\
        &= \max_{|\psi\>}\left| \Tr\left[ O\left[ H|\psi\>\<\psi|H^\dag - \left( 1 - \frac{1}{N} \right)H|\psi\>\<\psi|H^\dag - \frac{\lambda}{N}\sum_{l\in[L]}h_lV_l|\psi\>\<\psi|V_l^\dag \right] \right] \right| \\
        &= \frac{1}{N}\max_{|\psi\>}\left| \<\psi|\left(H^\dag OH - \lambda\sum_{l\in[L]}h_lV_l^\dag OV_l \right)|\psi\> \right| \\
        &= \frac{1}{N}\norm{H^\dag OH - \lambda\sum_{l\in[L]}h_lV_l^\dag OV_l}_\infty
    \end{split}
    \label{eq: epsilon_obs transformation supplemental}
\end{equation}
In the second equality, the convexity of $\rho\mapsto |\Tr\left[\rho A\right]|$, where $A$ is some Hermitian operator, and Lemma~\ref{lem: double H_sigma} are used. The maximum is taken over all normalized pure states $|\psi\>$. To obtain the last line, the Hermiticity of the operator is used. These relationships allow us to connect $M_\sigma$ and $\epsilon_\mathrm{obs}$ through the sample number $N$.

For the deterministic truncation, the bias $\epsilon_\mathrm{obs}$ defined in Eq.~\eqref{eq: deterministic observable bias definition} is directly controlled by the number of terms $M$. Similar to Eq.~\eqref{eq: epsilon_obs transformation supplemental}, we have
\begin{equation}
    \epsilon_\mathrm{obs}(M) = \norm{H^\dag OH - H_M^\dag OH_M}_\infty.
\end{equation}
However, this function is affected by the unitaries in each term and need not decrease monotonically as $M$ increases. We instead plot the cost of deterministic truncation as the smallest $M$ beyond which the bias is guaranteed to stay below $\epsilon$:
\begin{equation}
    M(\epsilon) := \min\left\{ M\in\{1, \cdots, L\} \,\middle|\, ^\forall M'\in\{1, \cdots, L\}\ M'\geq M\Rightarrow \epsilon_\mathrm{obs}(M')\leq \epsilon\right\}.
    \label{eq: observable estimation number of distinct terms det truncation}
\end{equation}

The random $k$-local Hamiltonians $H=\sum_{l\in[L]}h_l\,\mathrm{sign}_l\,P_l$ used in Sec.~\ref{sec: numerics observable} are generated as follows. Each $P_l$ acts non-trivially on $k$ of the $n$ qubits, selected uniformly at random, and on each of these $k$ qubits an operator is drawn independently and uniformly from $\{X,Y,Z\}$; the resulting $L$ strings $\{P_l\}_{l\in[L]}$ are constrained to be pairwise distinct, which requires $L \le {}_nC_k3^k$. The signs $\mathrm{sign}_l\in\{-1,+1\}$ are drawn independently and uniformly, and the coefficients $h_l$ follow Eq.~\eqref{eq: exponential decay coefficients} or Eq.~\eqref{eq: polynomial decay coefficients} with $\lambda=1$. The observable $O$ is a Pauli string drawn uniformly at random from the $4^n-1$ non-identity Pauli strings on $n$ qubits, so that $\norm{O}_\infty = 1$. It is drawn once and kept fixed.

Figure~\ref{fig: obs est artificial Hamiltonians} shows that the numerically obtained numbers of distinct terms and their analytical bounds agree well, especially in terms of the scaling in $1/\epsilon_\mathrm{obs}$. In particular, at a bias as low as $\epsilon_\mathrm{obs} = 0.001$, the term count ratio $r_\mathrm{RBE}=\mathbb{E}[M_\sigma]/L$ is $6.3\%$, $2.5\%$, and $2.9\%$ for the exponential decay with $r =$ 0.01, 0.005, and 0.001, respectively, and 0.85\%, 1.6\%, and 3.1\% for the polynomial decay with $s =$ 2.5, 2.0, and 1.5, respectively. In all cases, RBE requires fewer terms than the deterministic truncation.

\subsection{Spectral estimation\label{sec: spectral estimation numerics supplemental}}
\subsubsection{Model and setting}
For the block-encoded operator, we use the long-range transverse-field Ising model with three-body interactions, Eq.~\eqref{eq: def long-range Ising Hamiltonian}, on an open chain of $n$ sites. Its LCU decomposition is
\begin{equation}
    H = h_0 + \sum_{i<j}\frac{J_{ij}}{2}\left( -Z_iZ_j \right) + \sum_{i<j<k}\frac{K_{ijk}}{2}\left( -Z_iZ_jZ_k \right) + \sum_{i\in[n]}g\left( -X_i \right),
    \label{eq: LCU long-range Ising Hamiltonian}
\end{equation}
with $h_0 = \frac{1}{2}\left( \sum_{i<j}J_{ij} + \sum_{i<j<k}K_{ijk} \right)$, so that all coefficients are positive and all unitaries are Hermitian. The number of terms is $L = 1 + \binom{n}{2} + \binom{n}{3}$ at $g = 0$ and $L = 1 + \binom{n}{2} + \binom{n}{3} + n$ at $g\neq0$, and the one-norm is $\lambda = 2h_0 + ng$. Note that $\lambda$ is not fixed. Moreover, the coupling distribution $\{J_{ij}\}\cup\{K_{ijk}\}$ is not the same as the LCU coefficient distribution $\{h_l\}$, since even at $g = 0$ we have the constant term $h_0 I$, which carries half of the one-norm, $h_0 = \lambda/2$. At $g = 0$, the ground state is $|0\> = |0\cdots0\>$ with $E_0 = 0$.

We fix the single-trial failure probability at $\delta_\mathrm{spec} = 1/8$, because the median trick can lower the overall failure probability exponentially as long as the single-trial success probability is more than $1/2$ (Remark~\ref{rem: phase estimation error}). Additionally, we always choose the ground-state energy $E_0$ as the estimation target. Under this setting, Eqs.~\eqref{eq: RBE spectrum error and success probability} and \eqref{eq: deterministic spectrum error and success probability} require the sample number $N$ for RBE and the number of terms $M$ for the deterministic truncation to satisfy
\begin{equation}
    \begin{split}
        \sum_\sigma p_\sigma\sum_{k':\left| E_0 - E_{k'}^{(\sigma)} \right|\geq\epsilon_\mathrm{spec}} \left|\<0|k'_\sigma\>\right|^2&\leq \frac{1}{8}, \\
        \sum_{k':\left| E_0 - E_{k'}^{(M)} \right|\geq\epsilon_\mathrm{spec}} \left|\<0|k'_M\>\right|^2&\leq \frac{1}{8},
    \end{split}
    \label{eq: numerical estimation error versus M first spectral estimation}
\end{equation}
where $|0\>$ represents the ground state of $H$, $H|0\> = E_0|0\>$.
\begin{figure*}[htb]
    % \noindent
    \hspace*{-6cm}\raisebox{-\height}{\includegraphics[width=6cm]{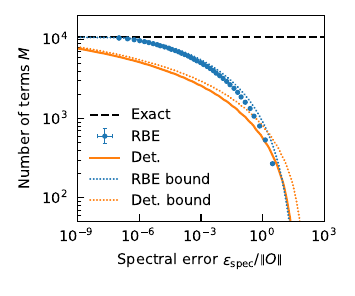}}\hspace*{-6cm}\rlap{\raisebox{-\height}{\textbf{(a)}}}\hspace*{6cm}
    \raisebox{-\height}{\includegraphics[width=6cm]{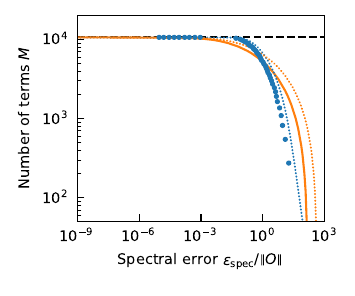}}\hspace*{-6cm}\rlap{\raisebox{-\height}{\textbf{(b)}}}\hspace*{6cm}
    \raisebox{-\height}{\includegraphics[width=6cm]{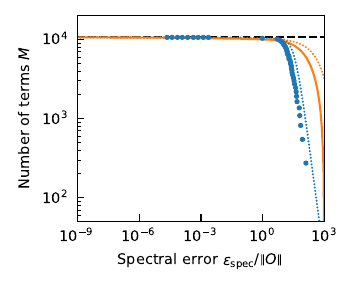}}\hspace*{-6cm}\rlap{\raisebox{-\height}{\textbf{(c)}}}\hspace*{6cm}\\
    \raisebox{-\height}{\includegraphics[width=6cm]{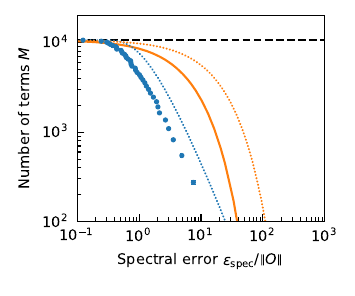}}\hspace*{-6cm}\rlap{\raisebox{-\height}{\textbf{(d)}}}\hspace*{6cm}
    \raisebox{-\height}{\includegraphics[width=6cm]{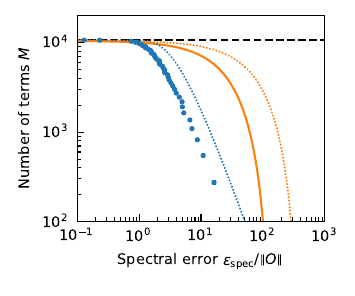}}\hspace*{-6cm}\rlap{\raisebox{-\height}{\textbf{(e)}}}\hspace*{6cm}
    \raisebox{-\height}{\includegraphics[width=6cm]{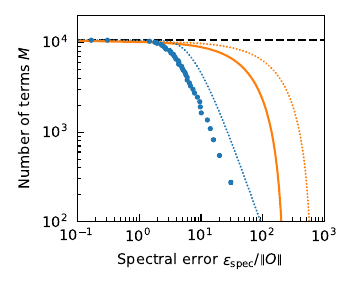}}\hspace*{-6cm}\rlap{\raisebox{-\height}{\textbf{(f)}}}\hspace*{6cm}
    \caption{\textbf{Costs of RBE ($\mathbb{E}[M_\sigma]$) and the deterministic truncation ($M$) for spectral estimation of the long-range Ising model}, Eq.~\eqref{eq: def long-range Ising Hamiltonian}, with $n = 40$ and $g = 0$, at the single-trial failure probability $\delta_\mathrm{spec} = 1/8$. The notation follows that of Fig.~\ref{fig: spec est main fig}, except that the RBE results are plotted as dots with error bars, which are too small to be seen. \textbf{(a)--(c)} The spectral error $\epsilon_\mathrm{spec}$ versus the cost $M$ for exponentially decaying couplings with $r_2 = 0.5$ and (a) $r_3 = 1$, (b) $r_3 = 0.316$, and (c) $r_3 = 0.1$. \textbf{(d)--(f)} The same for polynomially decaying couplings with $s_2 = 2$ and (d) $s_3 = 2$, (e) $s_3 = 1.5$, and (f) $s_3 = 1.2$.}
    \label{fig: spectral estimation ZZZ M versus epsilon klocal supplemental}
\end{figure*}

\subsubsection{Numerical simulation methods}
For both methods, we compute the smallest $\epsilon_\mathrm{spec}$ compatible with $\delta_\mathrm{spec}$ as a function of the parameter that controls the cost: the sample number $N$ for RBE and the truncation order $M$ for the deterministic truncation. For RBE, the spectral error at sample number $N$ is
\begin{equation}
    \epsilon_\mathrm{spec}(N) = \inf\left\{ \epsilon \,\middle|\, \sum_\sigma p_\sigma \sum_{k':\left| E_0 - E_{k'}^{(\sigma)} \right|\geq\epsilon} \left|\langle 0|k'_\sigma\rangle\right|^2 \leq \delta_\mathrm{spec} \right\}.
    \label{eq: numerical spectral error RBE}
\end{equation}
For the relationship between $N$ and the cost $\mathbb{E}[M_\sigma]$ and its variance $\mathrm{Var}[M_\sigma]$, we use Proposition~\ref{prop: general scaling laws of M_sigma}. For the deterministic truncation, the spectral error at truncation order $M$ is
\begin{equation}
    \epsilon_\mathrm{spec}(M) = \inf\left\{ \epsilon \,\middle|\, \sum_{k':\left| E_0 - E_{k'}^{(M)} \right|\geq\epsilon} \left|\langle 0|k'_M\rangle\right|^2 \leq \delta_\mathrm{spec} \right\}.
    \label{eq: numerical spectral error det truncation}
\end{equation}
Since $\epsilon_\mathrm{spec}(M)$ need not decrease monotonically with $M$, we report the smallest truncation order beyond which the error stays below the target, as in Eq.~\eqref{eq: observable estimation number of distinct terms det truncation} for the observable estimation.
\begin{figure*}[htb]
    % \noindent
    \hspace*{-6cm}\raisebox{-\height}{\includegraphics[width=6cm]{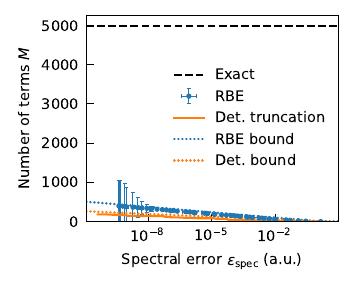}}\hspace*{-6cm}\rlap{\raisebox{-\height}{\textbf{(a)}}}\hspace*{6cm}
    \raisebox{-\height}{\includegraphics[width=6cm]{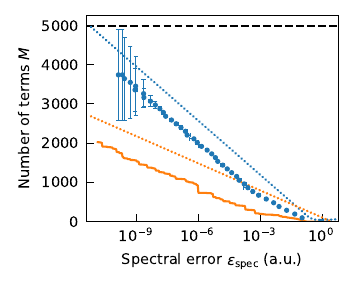}}\hspace*{-6cm}\rlap{\raisebox{-\height}{\textbf{(b)}}}\hspace*{6cm}
    \raisebox{-\height}{\includegraphics[width=6cm]{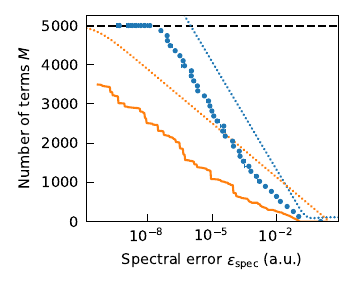}}\hspace*{-6cm}\rlap{\raisebox{-\height}{\textbf{(c)}}}\hspace*{6cm}\\
    \raisebox{-\height}{\includegraphics[width=6cm]{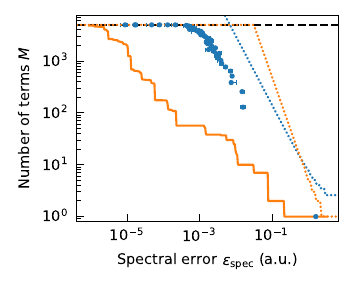}}\hspace*{-6cm}\rlap{\raisebox{-\height}{\textbf{(d)}}}\hspace*{6cm}
    \raisebox{-\height}{\includegraphics[width=6cm]{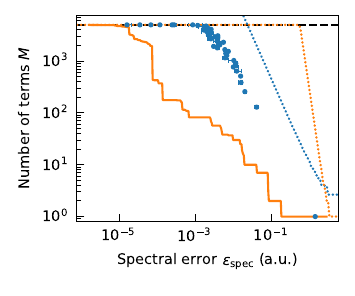}}\hspace*{-6cm}\rlap{\raisebox{-\height}{\textbf{(e)}}}\hspace*{6cm}
    \raisebox{-\height}{\includegraphics[width=6cm]{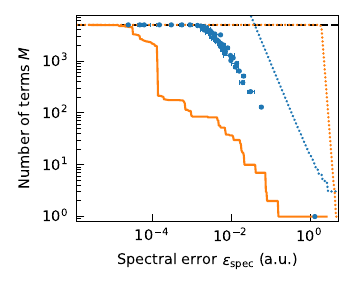}}\hspace*{-6cm}\rlap{\raisebox{-\height}{\textbf{(f)}}}\hspace*{6cm}
    \caption{\textbf{Costs of RBE ($\mathbb{E}[M_\sigma]$) and the deterministic truncation ($M$) for spectral estimation of random 5-local Hamiltonians} ($L = 5000$), at the single-trial failure probability $\delta_\mathrm{spec} = 1/8$. The notation follows that of Fig.~\ref{fig: spectral estimation ZZZ M versus epsilon klocal supplemental}. \textbf{(a)--(c)} The spectral error $\epsilon_\mathrm{spec}$ versus the cost $M$ for exponentially decaying coefficients with (a) $r = 0.1$, (b) $r = 0.01$, and (c) $r = 0.005$. The upper bounds are given by Corollary~\ref{cor: spectral exponential} and Proposition~\ref{prop: spectral exponential deterministic}. \textbf{(d)--(f)} The same for polynomially decaying coefficients with (d) $s = 1.5$, (e) $s = 1.2$, and (f) $s = 1.1$. The upper bounds are given by Corollary~\ref{cor: spectral polynomial} and Proposition~\ref{prop: spectral polynomial deterministic}.}
    \label{fig: spectral estimation artificial Hamiltonians M versus epsilon klocal supplemental}
\end{figure*}

At $g = 0$, all terms are diagonal in the computational basis and $|0\>$ is a common eigenstate of every $H_\sigma$ and $H_M$, so that both errors are obtained exactly. On $|0\>$, the identity term contributes $+1$ and all other unitaries contribute $-1$, and the identity term is sampled with probability $h_0/\lambda = 1/2$. Hence $E_0^{(\sigma)} = \lambda(2B - N)/N$ with $B\sim\mathrm{Binomial}(N, 1/2)$, and $\epsilon_\mathrm{spec}(N)$ in Eq.~\eqref{eq: numerical spectral error RBE} is the $(1 - \delta_\mathrm{spec})$-quantile of $\left| E_0^{(\sigma)} \right|$. Since the identity term has the largest coefficient, it is always kept by the deterministic truncation, and Eq.~\eqref{eq: numerical spectral error det truncation} reduces to $\epsilon_\mathrm{spec}(M) = \lambda - \lambda_M$.

At $g \neq 0$, we estimate $\epsilon_\mathrm{spec}(N)$ by Monte Carlo sampling: we draw $\sigma$ independently (100 draws per $N$), compute the weights $\left|\<0|k'_\sigma\>\right|^2$ of $|0\>$ on the eigenstates of $H_\sigma$ by the Krylov subspace method with the subspace dimension 200, and replace the average over $\sigma$ by the sample mean over the draws. The horizontal error bars of RBE show the standard deviation of $\epsilon_\mathrm{spec}(N)$ over the sampling of $\sigma$, and the vertical error bars show $\sqrt{\mathrm{Var}[M_\sigma]}$. For the deterministic truncation at $g \neq 0$, the weights $\left|\<0|k'_M\>\right|^2$ are computed in the same way for $H_M$.

\subsubsection{Hamiltonian with commuting terms\label{sec: spec Hamiltonian with commuting terms supplemental}}
In the main text, we numerically show the advantage of RBE over deterministic methods for the long-range transverse-field Ising model with polynomially decaying coefficients in Fig.~\ref{fig: spec est main fig} ($n = 40$, $s_2 = s_3 = 2$). We further show the costs for different parameters in Fig.~\ref{fig: spectral estimation ZZZ M versus epsilon klocal supplemental}. The upper row ((a)--(c)) shows the costs for exponentially decaying coefficients ($J_{ij} = e^{-\left|i  -j\right|/2}$, $K_{ijk} = e^{-r_3\left|i - k\right|}$), and the lower row ((d)--(f)) shows the costs for polynomially decaying coefficients ($J_{ij} = \left|i  -j\right|^{-2}$, $K_{ijk} = \left|i - k\right|^{-s_3}$). In both cases, we can observe that RBE outperforms the deterministic truncation as the coefficients become more uniform, and this trend is more evident for the exponentially decaying coefficients. When the decay is sufficiently slow, as in panels (c) and (f), the RBE cost is clearly smaller than those of the other methods.

\subsubsection{Hamiltonian with non-commuting terms\label{sec: spec Hamiltonian with non-commuting supplemental}}
For the random $k$-local Hamiltonian used in the numerical test of observable estimation (Sec.~\ref{sec: numerics observable}), the advantage of RBE over the deterministic truncation is not observed. The analysis in Sec.~\ref{sec: RBE applications} suggests that RBE becomes more and more advantageous when the tail of the coefficient distribution becomes heavier, and especially for the polynomial decay the RBE cost scaling in terms of $1/\epsilon_\mathrm{spec}$ is more efficient than the deterministic truncation cost scaling when $1 < s < 2$. However, our numerical results, represented by Fig.~\ref{fig: spectral estimation artificial Hamiltonians M versus epsilon klocal supplemental} {\bf(d), (e)}, and {\bf(f)}, suggest that such a trend does not appear. In particular, comparing the deterministic truncation costs represented by orange solid lines and the theoretical bound shown in orange dotted lines, a significant gap exists and the gap widens as $s$ becomes smaller. The theoretical bounds suggest that the deterministic truncation is more costly in all of the subplots, {\bf(d)--(f)}, but because its actual cost is much lower than the bound, the deterministic truncation is always better than RBE.

However, as discussed in Sec.~\ref{sec: worst case deterministic truncation supplemental}, the theoretical upper bound for the deterministic truncation is tight in the worst case. In particular, in the limit of $L\rightarrow\infty$, $M$ is required to scale as $\Theta\left( (\lambda/\epsilon_\mathrm{spec})^{1/(s-1)} \right)$ for the polynomial decay in the worst case. The apparent discrepancy between this theoretical scaling and the numerical scaling, as can be seen in Fig.~\ref{fig: spectral estimation artificial Hamiltonians M versus epsilon klocal supplemental} (d)--(f), suggests that our case is far from those worst cases and thus the deterministic truncation outperforms RBE. In the random $k$-local Hamiltonian, the Pauli strings do not commute in general, so that the ground state is not an eigenstate of each term and the energy shift caused by the discarded terms is much smaller than the worst-case value $\lambda - \lambda_M$. The same mechanism explains the crossover observed for the long-range Ising model when the transverse field is introduced (Fig.~\ref{fig: spec est transverse field}).

\end{document}